%% file: main.tex
\documentclass[11pt]{article}
\usepackage[utf8]{inputenc}
\usepackage[T1]{fontenc}
\usepackage{lmodern}
\usepackage[letterpaper,margin=1in]{geometry}
\usepackage{amsmath,amssymb,amsthm,mathtools,bm}
\usepackage{graphicx,booktabs,array,enumitem}
\usepackage[dvipsnames]{xcolor}
\usepackage[round,authoryear]{natbib}
\usepackage[colorlinks=true,linkcolor=blue!50!black,citecolor=blue!50!black,urlcolor=blue!50!black]{hyperref}
\usepackage[nameinlink,capitalise]{cleveref}
\usepackage{setspace}
\setlist{itemsep=2pt,topsep=4pt}
\newtheorem{theorem}{Theorem}
\newtheorem{proposition}{Proposition}
\newtheorem{lemma}{Lemma}
\newtheorem{corollary}{Corollary}
\newtheorem{conjecture}{Conjecture}
\crefname{conjecture}{Conjecture}{Conjectures}
\Crefname{conjecture}{Conjecture}{Conjectures}
\theoremstyle{definition}
\newtheorem{definition}{Definition}

\theoremstyle{remark}
\newtheorem{remark}{Remark}
\crefname{assumption}{Assumption}{Assumptions}

\newcommand{\R}{\mathbb{R}}
\newcommand{\E}{\mathbb{E}}
\newcommand{\Prob}{\mathbb{P}}
\newcommand{\one}{\mathbf{1}}
\newcommand{\diag}{\operatorname{diag}}
\newcommand{\Gh}{\hat G}
\newcommand{\Gs}{\hat G^{\mathrm{s}}}
\newcommand{\Ga}{\hat G^{\mathrm{a}}}
\newcommand{\Zs}{\mathcal{Z}}
\newcommand{\Proj}{\Pi}
\newcommand{\Deff}{\Delta_{\mathrm{eff}}}
\newcommand{\beff}{\beta_{\mathrm{eff}}}
\newcommand{\simplex}{\Delta}
\newcommand{\ip}[2]{\langle #1,#2\rangle}
\newcommand{\T}{\mathcal{T}}

\title{Competing for Communities:\\ Strategic Seeding of Rival Contagions\\ on Block-Structured Random Networks}
\author{Anirban Karmakar\thanks{3SC Solutions. ORCID: 0009-0003-0332-9696. Email: \href{mailto:anirban.karmakar82@gmail.com}{anirban.karmakar82@gmail.com}.}}
\date{December 2026}
\begin{document}
\maketitle
\thispagestyle{empty}
\begin{abstract}
\noindent Political parties, public-health agencies and firms often allocate outreach across communities rather than across individuals. We study two rivals who split seeding budgets across the communities of a sparse stochastic block model, after which their messages spread as competing independent cascades. A rival's expected reach is its number of seeds in each community times the territory of a seed placed there, so the game is a multi-market Cournot game in which territories play the role of prices. We derive territories exactly in the large-network limit. Competition distorts targeting. Relative to a single campaign controlling all seeds, rivals over-target the communities where a seed reaches most people, and a smaller rival concentrates there while a larger one diversifies. We prove these comparisons near ties for any number of communities, and for two communities at small budgets and at any budget when the communities are weakly linked. Above the epidemic threshold the game becomes a lottery for the giant component, and rivals may target a different community from the single campaign. On 69 Indian village networks, community-level parameters predict simulated best responses with payoff regret below 0.3\%, while knowing individual connections would raise reach by 10--33\%.
\end{abstract}


\newpage

\input{s1_intro}
\input{s2_model}

\input{s3_territory}
\input{s4_small}

\input{s5_local}
\input{s6_numerics}
\input{s6b_viral}
\input{s7b_share}
\input{s7_villages}
\input{s8_discussion}

\bibliographystyle{plainnat}
\bibliography{refs}

\clearpage
\appendix
\setcounter{section}{0}
\renewcommand{\thesection}{EC.\arabic{section}}
\setcounter{equation}{0}
\renewcommand{\theequation}{EC.\arabic{equation}}
\begin{center}{\Large\bfseries Appendix (Electronic Companion)}\end{center}
\input{ec_proofs}
\input{a1_local}

\end{document}

%% file: s1_intro.tex
\section{Introduction}\label{sec:intro}

Political parties, public-health agencies and firms often campaign in societies divided into communities: castes, religions, ethnic groups, neighbourhoods. Such a campaign rarely knows who talks to whom. It can, however, learn how large each community is and how densely its members connect with each other and with outsiders; household surveys and aggregated relational data provide exactly this information \citep{Breza_2020}. With a limited number of campaign workers or first contacts, the campaign decides how many to place in each community, and its message then spreads by word of mouth. When a rival campaign does the same, the two messages compete for the same people. Each campaign therefore faces an allocation problem whose answer depends on what the rival does.

The single-campaign version of this problem is well understood. \citet{Sadler_2025} shows that a planner with community-level information should compute, for each community, the expected number of people that one seed placed there eventually reaches, its \emph{seed multiplier}, and seed the community with the highest multiplier. We ask how competition changes the answer. Two forces are new. The rival's message competes for the same people, so a seed's reach depends on where the rival seeds; and a campaign's own seeds compete with each other. We call both effects \emph{crowding}.

We model two rivals who split fixed budgets of seeds across the communities of a sparse stochastic block model. Messages spread as competing independent cascades: each new adopter has one chance to pass the message to each neighbour, and a person reached by both messages at the same time adopts the message of one informer chosen at random. Each rival maximises the expected number of people who adopt its message. Rivals know only community sizes, link densities and the transmission probability, so a seed placed in a community is a uniformly random member of it.

\paragraph{Main results.} The paper has three parts: a structural reduction, comparative statics for the allocation, and a test of accuracy on real networks.

\emph{Structure.} A rival's expected reach equals its number of seeds in each community times the expected \emph{territory} of a seed placed there, the number of people whose adopted message traces back to that seed. Territories depend only on the combined seeding of both rivals. The game is therefore a multi-market Cournot game in which communities are markets, seeds are quantities and territories are prices; with one community it is a Tullock contest. This identity holds on every finite network. We derive the territories exactly in the large-network limit, as a closed-form series, and prove convergence of payoffs, at rate one over the network size when spread is local. With few seeds the rival is irrelevant and every seed goes to the community with the highest multiplier, whatever rule breaks ties between simultaneous messages.

\emph{How competition distorts the allocation.} Once budgets are a positive share of the population, crowding shapes the game. Relative to a single campaign controlling all seeds, which we use as a benchmark, rivals \emph{over-target} the communities where a seed reaches most people. A smaller rival concentrates there while a larger one diversifies, for a Cournot reason: a large rival's marginal seed mostly crowds its own seeds. We prove these comparisons, together with uniqueness of equilibrium and strategic substitutability, when the multipliers of the communities are close and budgets are small, for any number of communities. For two communities we prove them at small budgets in both regimes, and at every budget when the communities are weakly linked; at moderate budgets with strong cross links they rest on a monotonicity property of territories that holds in all our computations. Under a vote-share objective over-targeting is stronger but rivals of all sizes use the same shares, so size-driven differentiation is specific to objectives that value reach. Above the epidemic threshold, when cascades can reach a positive share of the population, the game becomes, to first order, a lottery for the giant component in which each seed counts with the long-run growth rate of its community. Rivals then seed the fastest-growing community, whereas the single campaign would seed where failed cascades reach most people, so the two may target different communities.

\emph{Accuracy on real networks.} On 69 village networks from Karnataka \citep{Banerjee_2013}, we fit the block model to caste blocs and compare its predictions with best responses simulated on the real graphs. Against every rival allocation, the predicted best response loses on average 0.03--0.25\% of the best attainable reach, against 0.2--1.9\% for seeding in proportion to bloc size. The model's block restriction is real, though: a rival who can target the best-connected individuals gains 10--33\% over block-level play, more with smaller budgets. With 30 seeds, combining the model's split across blocs with targeting by connections within each bloc beats targeting by connections alone significantly in 37 of 92 cases and loses in 12. Block-level allocation is therefore best read as the first stage of a campaign's targeting problem, and the model as an accurate description of that stage.

\paragraph{Contribution.} For operations research, the paper offers a tractable model of competitive seeding under limited network information, with an exact payoff formula, an equilibrium characterisation with comparative statics, a linearly convergent algorithm for the local game, and an empirical accuracy test with released code. The modelling insight is that competitive seeding across communities is a Cournot game in territories, so oligopoly theory organises the results: over-targeting is the familiar excess of oligopoly output in the most profitable market, and the size effect is the familiar tendency of large firms to internalise their own price effects. The results on the viral regime above the first order, including the behaviour of the exact game with small budgets, are developed by \citet{Karmakar_2026B}.

\paragraph{Organisation.} \Cref{sec:model} sets out the model and \cref{sec:territory} the territory decomposition and the payoff formula. \Cref{sec:small} treats small budgets and the tie rule. \Cref{sec:local} studies competition through crowding: the local game near ties and the exact two-community game. \Cref{sec:numerics} reports numerical results, \cref{sec:viral} the viral regime, \cref{sec:share} the vote-share objective and \cref{sec:villages} the village networks. \Cref{sec:discussion} concludes. Proofs, numerical methods and the local game away from ties are in the electronic companion. Every numerical statement is labelled as such.

\subsection{Related literature}\label{sec:lit}

\paragraph{Competitive seeding.} Following \citet{Kempe_2003}, a large literature studies seeding competing cascades on a \emph{known} graph: a follower's best response \citep{Bharathi,Carnes_2007}, existence and complexity of equilibria \citep{Alon_2010,Tzoumas_2012,Small_2013,Etesami_2016}, quality versus seeding \citep{Fazeli_2017,Mei_2017}, and scalable or community-based algorithms \citep{Lin_2015,Xie_2021,Zhang_2025}. Closest in spirit are \citet{Goyal_2019}, on budgets and the price of anarchy, and \citet{Bimpikis_2016}, who find over-investment in competitive targeted advertising. Strategic influencers in opinion dynamics \citep{Grabisch_2018,Vohra_2025,LiTan_2026} differentiate through differences in impact or bias, and laboratory subjects avoid nodes their opponent targets \citep{Comola_2026}. Our parties do not observe the graph, the contagion is multi-step, and the equilibrium objects are allocations across communities; crowding gives a contagion-based reason for avoidance, and budget size a reason for differentiation.

\paragraph{Seeding with limited network information.} \citet{Sadler_2025} introduces seed multipliers for type-level seeding of a simple contagion; our game is its competitive analogue, and his multipliers are our small-budget prices. \citet{Akbarpour_2025} show that in the viral regime a few extra random seeds match optimal seeding; \cref{sec:discussion} explains why competition changes the value of community information. Related single-seeder work studies costly network information \citep{Eckles_2022}, stochastic seeding \citep{Chin_2022}, block-model and community-level seeding \citep{Schoenebeck_2022,Nguyen_2019}, homophily \citep{ARAL_2013}, and interventions with block-level or graphon information \citep{Galeotti_2020,Parise_2023,Sadler_2023}. On the probability side, competing epidemics and competing first-passage percolation describe how a giant component is split between rival infections \citep{Karrer_2011,Antunovi__2016,Deijfen_2016,Ahlberg_2019}, without a seeding game; we build on the inhomogeneous random graphs of \citet{Bollob_s_2007}.

\paragraph{Political competition for groups.} Classic models ask which groups parties target with transfers \citep{Cox_1986,Dixit_1996,Myerson_1993}; others add voter-to-voter communication \citep{Galeotti_2011}, Blotto-type budget competition \citep{Boyer_2017,Jiao_2020} or contests over communities \citep{Chen_2024}. Ethnic and caste head counts shape party strategy in India and elsewhere \citep{Chandra_2004,DUNNING_2013,Horowitz_2015}. In these models influence is a reduced-form function of effort; here it is the outcome of a contagion on a random network.

\paragraph{Multi-market oligopoly and contests.} \citet{Bulow_1985} show how a firm's action in one market changes its rivals' behaviour in another when markets are linked; crowding is a demand-side link, since seeds in one community lower the ``price'', the territory, of seeds in the others. The game is aggregative in the sense of \citet{Acemoglu_2013}, but their comparative statics assume a one-dimensional aggregate, which here holds only with one community. With one community, or above the threshold, the game is a lottery contest whose prize grows with total seeding (\cref{cor:tullock,cor:lottery}); \citet{Chung_1996} shows that such a prize leads to excessive effort. With fixed budgets the distortion is instead in where parties seed (\cref{cor:rent}).

\paragraph{Gap.} To our knowledge, no existing paper combines block-level information, two strategic competitors, a choice of how to split seeds across communities, and multi-step contagion. 

%% file: s2_model.tex
\section{Model}\label{sec:model}

\subsection{Society and network}
A society has $n$ people divided into $K\ge 1$ communities; community $k$ has $n_k=w_k n$ members (rounded to an integer), with $w_k>0$ and $\sum_k w_k=1$. The social network $G_n$ is a sparse stochastic block model: a member of $k$ and a member of $l$ are linked independently with probability $\min(c_{kl}/n,1)$, where $C=(c_{kl})$ is a symmetric non-negative matrix. We assume $C$ is irreducible (for example, all $c_{kl}>0$). A member of $k$ then has on average $c_{kl}w_l$ contacts in community $l$. The scaling $c_{kl}/n$ keeps the expected number of contacts bounded as $n$ grows, as in real social networks, and it is the regime in which a message travels many steps before dying out. We write $W=\diag(w)$.

\subsection{Spread}
Messages spread in discrete rounds as \emph{competing independent cascades}. At round 0 each seed adopts its party's message. A person who adopts at round $t$ gets one chance, at round $t+1$, to pass the message to each neighbour who has not yet adopted; each attempt succeeds independently with probability $p\in(0,1]$. A person who receives one or more successful attempts at round $t+1$ adopts at $t+1$. Adoption is permanent.

\paragraph{Tie rule.} If a person receives successful attempts from several informers in the same round, she adopts the message of one of them chosen uniformly at random. We call this the \emph{per-informer} rule: each informer is equally persuasive. An alternative is a fair coin between the \emph{parties} present. The per-informer rule makes the decomposition of \cref{lem:decomp} exact, and it is the rule used in all our simulations; on the village networks the two rules give party shares within 0.2 percentage points of each other.

\paragraph{Offspring matrix and multipliers.} Define
\[
M=p\,C\,W,\qquad M_{kl}=p\,c_{kl}\,w_l .
\]
$M_{kl}$ is the expected number of neighbours in community $l$ to whom a member of $k$ successfully passes the message. Let $\rho=\rho(M)$ be its spectral radius. When $\rho<1$ spread is local (\emph{non-viral}); when $\rho>1$ a single seed reaches a positive share of the population with positive probability (\emph{viral}). In the non-viral regime the \emph{seed multipliers} are
\[
\beta=(I-M)^{-1}\one ,
\]
the expected number of people a lone seed in each community reaches (\cref{sec:territory}). These are \citeauthor{Sadler_2025}'s (\citeyear{Sadler_2025}) multipliers specialised to the SBM.

\begin{remark}[Only $pC$ matters]\label{rem:p}
All results depend on $p$ and $C$ only through $M=pCW$. One could set $p=1$ and absorb it into $C$, as is usual for SBMs; we keep $p$ because it has a separate empirical meaning (the probability that a contact passes the message on) and because the village calibration varies it.
\end{remark}

\subsection{Parties, information and payoffs}
Two parties, $A$ and $B$, have budgets of $S_A=\sigma_A n$ and $S_B=\sigma_B n$ seeds. Party $A$ chooses how many seeds $A_k$ to place in each community, with $\sum_k A_k=S_A$; similarly $B_k$ for $B$. We work mostly with \emph{densities} $a_k=A_k/n$ and $b_k=B_k/n$, so that $a\in\simplex(\sigma_A)=\{a\in\R^K_+:\one^\top a=\sigma_A\}$. Write $N=a+b$ for total seeding, $T=\sigma_A+\sigma_B$, and $q_k=N_k/w_k$ for the share of community $k$ that are seeds.

\paragraph{Information.} Parties know $(w,C,p)$ but not the realised network. Accordingly, within each community the $A_k+B_k$ seeds are a uniformly random set of members (we require $A_k+B_k\le n_k$; we assume $T<\min_kw_k$, so this constraint never binds and the two strategy sets do not depend on each other), and $A$'s seeds are a uniformly random $A_k$ of them. This is the information structure of \citet{Sadler_2025}.

\paragraph{Payoffs.} Party $A$'s payoff $U_A(a,b)$ is the expected number of people who adopt $A$'s message, and similarly for $B$. Parties move simultaneously and use pure strategies. The benchmark is a \emph{planner} who controls both budgets and maximises total reach $R=U_A+U_B$ over $N\in\simplex(T)$. We use the planner mainly as a positive benchmark: it is the allocation of a single campaign that controls all seeds (a monopoly, or two allied parties), so the comparison with the equilibrium says how competition changes where seeds go, as the comparison of duopoly and monopoly output does in Cournot. The comparison has a normative reading only when total reach is itself valuable, as for a public-health message that both campaigns promote in different forms, or for turnout and registration drives.

\begin{remark}[The game is not constant-sum]\label{rem:constsum}
Total reach $U_A+U_B$ depends on where seeds are placed: seeds in a dense community overlap more and reach fewer people in total. So the game is not constant-sum, and a party's gain is not simply the rival's loss. This is what makes the comparison with the planner meaningful. A vote-share objective $U_A/(U_A+U_B)$ is constant-sum; \cref{sec:share} solves the game under it.
\end{remark}

\paragraph{Tullock contests.} For efforts $x,y\ge 0$, not both zero, the \emph{Tullock contest success function} with exponent $r>0$ gives the first contestant the share $x^r/(x^r+y^r)$ of a prize \citep{Tullock_1980,Skaperdas_1996}. We use only $r=1$, the \emph{lottery} form $x/(x+y)$. \Cref{cor:tullock} shows that with one community our game is exactly a lottery contest whose prize, total reach, depends on total effort.

\Cref{tab:notation} collects the notation and gives an interpretation of each parameter.

\begin{table}[p]
\centering\footnotesize\linespread{1}\selectfont
\caption{Notation. Symbols used only inside one proof are defined there.}\label{tab:notation}
\begin{tabular}{>{\raggedright\arraybackslash}p{3.1cm}>{\raggedright\arraybackslash}p{11.3cm}}
\toprule
Symbol & Meaning \\
\midrule
\multicolumn{2}{l}{\emph{Network and spread}}\\
$n$, $K$, $n_k=w_kn$ & population, number of communities, size of community $k$\\
$w_k$, $W=\diag(w)$ & share of the population in community $k$\\
$C=(c_{kl})$ & link intensities: a member of $k$ has on average $c_{kl}w_l$ contacts in $l$\\
$p$ & probability that a contact passes the message on\\
$M=pCW$ & offspring matrix: $M_{kl}$ is the expected number of people in $l$ a member of $k$ passes the message to\\
$\rho$ & spectral radius of $M$. $\rho<1$: non-viral; $\rho>1$: viral\\
$\T_k$ & multi-type Poisson Galton--Watson tree with root of type $k$ (the local limit of the network)\\
\addlinespace
\multicolumn{2}{l}{\emph{Seeds, payoffs and territories}}\\
$A_k,B_k$ & numbers of seeds of $A$ and $B$ in community $k$\\
$a,b,N=a+b$ & seed densities of $A$, $B$ and in total (seeds per head of population)\\
$\sigma_A,\sigma_B$, $T$ & budgets as shares of the population; $T=\sigma_A+\sigma_B$\\
$\simplex(\sigma)$ & allocations $\{a\ge0:\one^\top a=\sigma\}$\\
$q_k=N_k/w_k$ & share of community $k$ that are seeds\\
$U_A,U_B$; $u_A,u_B$ & expected adopters of each party; their per-head large-network limits\\
$v^n_k(N)$, $v_k(N)$ & expected territory of a seed in community $k$: finite network, large-network limit (\cref{def:v})\\
$H^n_k=N_kv^n_k$ & people held by all seeds in community $k$\\
$R(N)$ & total reach per head, $\sum_kN_kv_k(N)$; the planner's objective\\
$\pi(q)$ & probability that the tree $\T_l$ contains a seed (least fixed point in \cref{prop:total})\\
$\mathcal A(t)$, $g_t(m)$ & ingredients of the territory series: reach probability from below by time $t$; keep factor at depth $m$\\
\addlinespace
\multicolumn{2}{l}{\emph{Below the threshold}}\\
$\beta=(I-M)^{-1}\one$ & seed multipliers: expected reach of a lone seed in each community\\
$\Gh$; $\Gs,\Ga$ & crowding matrix, $v=\beta-\Gh N+O(|N|^2)$; its symmetric and antisymmetric parts\\
$\Zs$, $\Proj$ & reallocations $\{z:\one^\top z=0\}$; orthogonal projection onto $\Zs$\\
$\beff$, $\nu$ & effective multipliers $\beta-2\Ga N^E$; crowding-neutral profile (\cref{thm:K})\\
$H_k$ & Hessian of $v_k$ at $N=0$ (\cref{prop:second})\\
\addlinespace
\multicolumn{2}{l}{\emph{Two communities}}\\
$x=a_0$, $y=b_0$, $z=x+y$ & seed densities of $A$, $B$ and in total in community 0\\
$\delta=\beta_0-\beta_1$ & multiplier gap\\
$\Gamma$ & net own-crowding $\Gh_{00}+\Gh_{11}-\Gh_{01}-\Gh_{10}$; the curvature of local-game payoffs\\
$\Deff$ & effective multiplier gap, $\delta-(\Gh_{01}-\Gh_{10})T$\\
$\Lambda(z)$ & territory gap $v_0-v_1$ along the segment $N=(z,T-z)$; $\Lambda'<0$ is the law of demand\\
\addlinespace
\multicolumn{2}{l}{\emph{Above the threshold}}\\
$\psi$, $\ell$ & right and left Perron vectors of $M$, $\ell^\top\psi=1$; $\psi_k$ is community $k$'s growth weight\\
$\zeta_l$, $\xi=\sum_lw_l\zeta_l$ & survival probability of $\T_l$; share of the population in the giant component\\
$\varpi$ & periphery: expected reach of a seed whose cascade dies out\\
$\varepsilon=\one^\top N$ & total seed density in the small-budget results\\
$X=\psi^\top a$, $Y=\psi^\top b$ & growth-weighted seeding of $A$ and $B$\\
\addlinespace
\multicolumn{2}{l}{\emph{Protection sets}}\\
$\mathcal U(u)$, $\omega(u)$ & protection set of vertex $u$ (\cref{lem:protect}); probability it holds no seed\\
$\eta=W^{-1}z/(\one-q)$ & weight per vertex type in the pair counts of \cref{lem:Rcurv,lem:TCpair}\\
\bottomrule
\end{tabular}
\end{table}

\paragraph{Standing assumptions.} Throughout:
\begin{enumerate}[label=(S\arabic*)]
\item\label{S1} $C$ is symmetric, non-negative and irreducible, and $w_k>0$ for every $k$;
\item\label{S2} total seeding is below the smallest community, $T<\min_kw_k$, so every $q_k<1$ and the two strategy sets do not depend on each other.
\end{enumerate}
In the viral regime (\cref{sec:viral}) we also assume
\begin{enumerate}[label=(S\arabic*),resume]
\item\label{S3} $M$ is primitive, which holds under \ref{S1} when some $c_{kk}>0$.
\end{enumerate}
Results that need more (assortativity, $\rho<1$, a spectral condition) say so in their statements.

%% file: s3_territory.tex
\section{Territories and the structure of the game}\label{sec:territory}

\subsection{The territory decomposition}
Give every seed its own identity and let each new adopter copy the identity of the informer whose message she adopts. The \emph{territory} of a seed is the set of people who end up holding its identity, the seed included. Every adopter lies in exactly one territory. For a seed vector $N$ (in counts), let $v^n_k(N)$ be the expected size of the territory of a seed placed in community $k$.

\begin{lemma}[Territory decomposition]\label{lem:decomp}
Under the per-informer tie rule, for every $n$ and every allocation,
\[
U_A=\sum_k A_k\,v^n_k(A+B),\qquad U_B=\sum_k B_k\,v^n_k(A+B).
\]
The identity holds on any random graph whose law is invariant under permutations of people within communities, including a fixed graph with seeds placed uniformly at random within communities.
\end{lemma}

\begin{corollary}[Cournot structure]\label{cor:cournot}
The seeding game is an aggregative multi-market Cournot game: communities are markets, seeds are quantities, and the price of market $k$ is $v_k(N)$, which depends only on total quantities. The planner's problem, $\max_N \sum_k N_k v_k(N)$ subject to $\one^\top N=T$, is the corresponding monopoly problem.
\end{corollary}

\begin{corollary}[One community: a lottery contest]\label{cor:tullock}
If $K=1$, then $U_A=\dfrac{S_A}{S_A+S_B}\,R(S_A+S_B)$, where $R(S)$ is the expected total reach of $S$ seeds. The game is a Tullock lottery contest for a prize that depends on total effort.
\end{corollary}

\begin{proof}
With $K=1$, $R(S)=S\,v^n(S)$ because every adopter lies in exactly one territory; apply \cref{lem:decomp}.
\end{proof}

\paragraph{The tie rule.} The per-informer rule is the tie rule of the \emph{wave propagation model} of \citet[Section~3.2]{Carnes_2007}, in which a node copies the technology of a uniformly random neighbour among those closest to the initial adopters along active edges; their \emph{distance-based model} instead weights each technology by its number of seeds at the shortest distance. \citet{Carnes_2007} study a follower's best response on a known graph and prove monotonicity and submodularity of its objective. \Cref{lem:decomp} adds the observation that, under this rule and block-level information, every seed in a community has the same expected territory, so that the two-party game is a Cournot game in seeds. The identity is specific to rules that treat informers alike. It fails, for example, for a fair coin between the \emph{parties} present. \Cref{prop:tierule} in \cref{sec:small} bounds the error from using the per-informer rule when the true rule is different.

\Cref{lem:decomp} reduces the strategic problem to one function, $v_k(N)$. The next subsection computes it.

\subsection{Exact large-network territories}

\begin{definition}[Territory function]\label{def:v}
For $q\in[0,1]^K$ define $\mathcal A(-1)=0$, $\mathcal A(0)=q$ and
\[
\mathcal A(t)=\one-(\one-q)\circ\exp\bigl(-M \mathcal A(t-1)\bigr),\qquad t\ge 1,
\]
with $\circ$ and $\exp$ acting entrywise. For $m\ge 1$ let $a(m)=M\mathcal A(m-2)$, $s(m)=M\mathcal A(m-1)$,
\[
\phi(a,s)=\int_0^1 e^{-[(1-u)a+us]}\,du=\frac{e^{-a}-e^{-s}}{s-a}\quad(=e^{-a}\text{ if }s=a),
\]
$g_t(m)=(1-q_t)\,\phi\bigl(a_t(m),s_t(m)\bigr)$ and $G_m=\diag(g(m))$. The \emph{territory function} is
\[
v(q)=\one+\sum_{d\ge 1}(MG_1)(MG_2)\cdots(MG_d)\,\one .
\]
For a density vector $N$ we write $v(N)$ for $v(W^{-1}N)$ when no confusion arises.
\end{definition}

The definition has a direct reading on the tree that approximates the network locally. $\mathcal A_l(t)$ is the probability that a person in community $l$ is reached within $t$ rounds by a message coming from \emph{other} seeds in her own subtree. Our seed's message reaches a person at distance $m$ along a path at round $m$. It keeps her if three things hold: she is not herself a seed (factor $1-q_t$); no rival message reaches her before round $m$ through her other branches (factor $e^{-a_t(m)}$); and she picks our informer among those arriving at round $m$, which has probability $\E[1/(1+J)]=(1-e^{-\lambda})/\lambda$ with $J\sim\text{Poisson}(\lambda)$, $\lambda=s_t(m)-a_t(m)$. The product of these factors is $g_t(m)$, and $\phi$ is the average survival $e^{-x}$ over the window $[a,s]$ of rival arrival intensities. Without other seeds ($q=0$) every $g_t(m)=1$ and $v=\sum_d M^d\one=\beta$.

\begin{theorem}[Large-network territories]\label{thm:L}
Fix $K$, $w$, an irreducible symmetric $C$ and $p$.
\begin{enumerate}[label=(\alph*)]
\item If $\rho(M)<1$, the series converges, $v$ is continuous on $[0,1]^K$, and
\[
\sup_{N}\ \max_{k:\,N_k\ge 1}\ \bigl|v^n_k(N)-v_k(q)\bigr|\longrightarrow 0,\qquad q_l=N_l/n_l,
\]
where the supremum is over all seed vectors.
\item For any $\rho(M)$: if $N^{(n)}_l/n_l\to q_l$ for every $l$, with $q\in[0,1)^K$ and $q\ne0$, then the series converges, $v$ is continuous at $q$, and
\begin{gather*}
N^{(n)}_k\,v^n_k(N^{(n)})/n\longrightarrow w_kq_k\,v_k(q)\quad\text{for every }k,\\
v^n_k(N^{(n)})\to v_k(q)\quad\text{for every }k\text{ with }q_k>0 .
\end{gather*}
\end{enumerate}
\end{theorem}

The proof, given in \cref{ec:sec:territory}, runs as follows. With a live-edge reduction, adoption times equal distances to the seed set. On a tree, we characterise exactly which vertices a seed keeps (\cref{lem:path}). The Mecke formula for Poisson processes turns the expected number of kept vertices into the series. A local coupling of the network with a multi-type Poisson Galton--Watson tree, together with uniform integrability from domination by a subcritical tree, gives part (a). In the viral case, a lower bound from the local coupling is matched by an identity for total reach, proved with the mass-transport principle on unimodular trees \citep{Aldous_2007} and the giant-component theorems of \citet{Bollob_s_2007}.

Below the threshold the convergence has an explicit rate.

\begin{proposition}[Rate below the threshold]\label{prop:rate}
If $\rho(M)<1$, there is $C$, depending only on $M$ and $w$, such that $\sup_N\max_{k:N_k\ge1}|v^n_k(N)-v_k(q)|\le C/n$.
\end{proposition}

Total reach, $R(N)=\sum_kN_kv_k(N)$ per head in the limit, has a simple form. Its proof also completes the proof of \cref{thm:L}(b).

\begin{proposition}[Total reach]\label{prop:total}
Let $\pi(q)$ be the least fixed point in $[0,1]^K$ of $\pi=\one-(\one-q)\circ\exp(-M\pi)$. If $\rho<1$, or if $q\neq 0$ and $q_l<1$ for every $l$, then
\[
R(N)=\sum_k w_k q_k v_k(q)=\sum_k w_k\pi_k(q).
\]
\end{proposition}

$\pi_k$ is the probability that the local tree around a member of $k$ contains a seed, so $\sum_k w_k\pi_k$ is the share of the population reached. The identity says that territories exactly partition the reached population, also in the limit.

\begin{corollary}[Payoffs and equilibria]\label{cor:payoffs}
Let per-head payoffs be $u_A(a,b)=\sum_k a_k v_k(a+b)$ and $u_B(a,b)=\sum_k b_k v_k(a+b)$. Assume $T<\min_kw_k$. For any $\rho$, $U_A/n\to u_A$ uniformly over all allocations (with $a=A/n$, $b=B/n$), and $u_A$ is continuous. Hence, if $(a,b)$ is an equilibrium of the limit game and $(A^{(n)},B^{(n)})$ are integer allocations with $A^{(n)}/n\to a$ and $B^{(n)}/n\to b$ (for example, the roundings of $na$ and $nb$ that preserve the budgets), then $(A^{(n)},B^{(n)})$ is an $\varepsilon_n n$-equilibrium of the $n$-person game with $\varepsilon_n\to 0$. That is, no party can gain more than $\varepsilon_n$ per head, an absolute gain of $o(n)$ adopters. And every limit point of $n$-person equilibria is an equilibrium of the limit game.
\end{corollary}

\begin{remark}
For a community with $q_k=0$ in the viral regime, part (b) shows that the seeds there hold a vanishing share of the population, which is all that payoffs need (\cref{cor:payoffs}); for the territory of an individual seed there, only $\liminf_n v^n_k\ge v_k$ is proved. Simulation supports equality. Take a network with $\rho=1.26$, $q_1=0.01$, and a single seed in community~0. The ratio of its mean territory to $v_0(q)$ at $q_0=0$ is $0.85\pm0.06$ at $n=2{,}000$, $1.06\pm0.08$ at $n=8{,}000$ and $1.03\pm0.07$ at $n=32{,}000$ (800 networks each).
\end{remark}

\paragraph{Existence of equilibrium.} Since $T>0$, every profile has $q\ne0$. There the series converges with a geometric tail that is locally uniform in $q$ (proof of \cref{thm:L}(b)), so $v$, and hence $u_A$ and $u_B$, are continuous on the compact strategy sets, below and above the threshold. A mixed-strategy equilibrium therefore always exists \citep{Glicksberg_1952}. We prove existence of a \emph{pure} equilibrium only where we prove own-payoff concavity: for the local game (\cref{thm:K}), for the exact game near ties (\cref{thm:near}), for two communities at small budgets and with weak cross links (\cref{prop:exist2,prop:weak}), and for small budgets above the threshold (\cref{cor:Vexact}). Elsewhere, statements about ``every equilibrium'' concern pure equilibria and say nothing about whether one exists. The exception is \cref{cor:viralseed}: it rests on strict dominance, uniformly over the rival's allocation, so it holds for mixed equilibria too.

From now on we study the limit game with payoffs $u_A,u_B$ and planner objective $R(N)$.

Crowding holds on every graph, not only in the limit. Fix a realisation of the live-edge graph and a seed set $S$, and let $t(y)=\operatorname{dist}(y,S)$. For $\Sigma\subseteq S$, let $h_S(y;\Sigma)$ be the probability, over the tie coins, that $y$ ends up holding the identity of a seed in $\Sigma$. By \cref{lem:liveedge}, a non-seed $y$ with $t(y)<\infty$ copies a uniformly random member of its informer set $I_S(y)=\{u\text{ live neighbour of }y:t(u)=t(y)-1\}$, so
\begin{equation}\label{eq:hrec}
h_S(y;\Sigma)=\frac1{|I_S(y)|}\sum_{u\in I_S(y)}h_S(u;\Sigma),
\end{equation}
with $h_S(y;\Sigma)=\one\{y\in\Sigma\}$ for $y\in S$ and $h_S(y;\Sigma)=0$ if $t(y)=\infty$.

Part (b) of the next lemma is the analogue, for seed sets inside one party, of the monotonicity of the follower's objective in the wave propagation model \citep[Lemma~2]{Carnes_2007}.

\begin{lemma}[Adding seeds shrinks territories on every graph]\label{lem:finitemono}
Let $S\subseteq S'$ and $\Sigma\subseteq S$. For every vertex $y$:
\begin{enumerate}[label=(\alph*)]
\item $h_{S'}(y;\Sigma)\le h_S(y;\Sigma)$: seeds added to the rival pool shrink what $\Sigma$ holds;
\item $h_{S'}(y;\Sigma\cup(S'\setminus S))\ge h_S(y;\Sigma)$: seeds added to $\Sigma$'s own pool enlarge what it holds.
\end{enumerate}
\end{lemma}

\begin{proposition}[Territories shrink with seeding]\label{prop:mono}
For every $n$, $v^n_k(N)$ is non-increasing in every $N_l$. The expected number of people held by all seeds in community $k$, $H^n_k(N)=N_kv^n_k(N)$, is non-decreasing in $N_k$ and non-increasing in $N_l$, $l\ne k$. In the limit, $v_k(q)$ is non-increasing in every $q_l$ on $[0,1]^K$ if $\rho<1$, and for any $\rho$ on $[0,1)^K\setminus\{0\}$, where $v$ is continuous. If $\rho<1$, $1\le v_k\le\beta_k$.
\end{proposition}

So more seeding anywhere---own or rival---weakly reduces every seed's territory. This is crowding, and the rest of the paper is about how strong it is.

%% file: s4_small.tex
\section{Small budgets and the crowding matrix}\label{sec:small}

Throughout this section and the next, $\rho<1$.

\begin{proposition}[First-order expansion]\label{prop:expansion}
$v$ is real-analytic near $N=0$, and
\[
v(N)=\beta-\Gh N+O(|N|^2),\qquad \Gh=L\,W^{-1},\qquad
L=\sum_{m\ge 1}\Bigl[\sum_{r=0}^{m-1}M^m D M^r+\tfrac12 M^m D M^m\Bigr],
\]
with $D=\diag(\beta)$.
\end{proposition}

\paragraph{Reading the crowding matrix.} $\Gh_{kl}$ is the territory a seed in $k$ loses per unit of extra seed density in $l$. The formula counts pairs: a rival seed at tree distance $d=m+r$ from our seed, with $m>r$, takes everything hanging off the part of the path closer to it, and a rival at even distance $2m$ splits the midpoint and what hangs off it with us. The diagonal factor $D$ counts the subtree hanging off each contested vertex. To first order in $p$, $\Gh\approx pC$: crowding is just the density of links.

\paragraph{Crowding grows faster than reach near the threshold.} With one community, $\beta=1/(1-\rho)$ and
\[
\Gh=\frac{\rho(2-\rho)}{2(1-\rho)^3}.
\]
The ratio of crowding to multiplier grows like $(1-\rho)^{-2}$, so competition matters most just below the epidemic threshold, where cascades are long and overlap a lot. Above the threshold, cascades merge into a giant component and the game changes character (\cref{sec:viral}).

\begin{proposition}[Small budgets: seed the best community]\label{prop:small}
Suppose $\beta$ has a unique largest entry $\beta_{k^*}$. There is $\bar\sigma>0$ such that, whenever $\sigma_A,\sigma_B\le\bar\sigma$, putting all of $A$'s seeds in community $k^*$ is a strictly dominant strategy for $A$, whatever $B$ does; the same holds for $B$. The planner also seeds only $k^*$.
\end{proposition}

\Cref{prop:small} says that competition is a \emph{positive-density} phenomenon. A game in which each party has one seed, or a number of seeds that is small relative to the population, has no strategic content in a large sparse network: the rival's choice does not affect the best reply. The village simulations in \cref{sec:villages} show the same on real networks with one seed each: the best reply is ``seed the community whose members have more contacts'', and the rival's choice moves a party's incentive by under 6\% of its payoff. The rest of the paper therefore studies budgets that are a positive share of the population.

\subsection{Robustness to the tie rule}\label{sec:tierule}
\Cref{lem:decomp}, and with it the Cournot structure, is exact only under the per-informer rule (\cref{sec:territory}). The next result bounds the error when the true tie rule is different.

\begin{proposition}[Robustness to the tie rule]\label{prop:tierule}
Call a tie rule \emph{informer-based} if a person reached in some round adopts the message of one of her informers in that round; the per-informer rule and a fair coin between the parties present are examples. Fix a live-edge graph and seed sets $S_A,S_B$, and let
\[
\mathcal T=\bigl\{y:\operatorname{dist}(y,S_A)=\operatorname{dist}(y,S_B)<\infty\bigr\}
\]
be the \emph{tie set}.
\begin{enumerate}[label=(\alph*)]
\item Every person outside $\mathcal T$ adopts the same message under every informer-based rule, whatever the coins. Hence, for any two informer-based rules $r,r'$, $|U_A^{r}-U_A^{r'}|\le\E|\mathcal T|$.
\item If $\rho<1$, there are $C$ and $n_0$, depending only on $M$ and $w$, such that
\[
\E|\mathcal T|\le C\,n\,\max_k(a_k/w_k)\max_l(b_l/w_l)\quad\text{for }n\ge n_0 .
\]
 So the two rules' per-head payoffs differ by $O(\sigma_A\sigma_B)$, while each party's payoff is of order its own budget.
\item If $\rho<1$ and $\beta$ has a unique largest entry $\beta_{k^*}$, there are $c,\bar\sigma>0$ such that, under any informer-based rule and for $\sigma_A\le\bar\sigma$, $\sigma_B\le\bar\sigma$ and $n\ge n_0$, every best reply of $A$ puts at most a share $c\,(\sigma_B+1/n)$ of its seeds outside $k^*$.
\end{enumerate}
\end{proposition}

Below the threshold the bound is informative. In the composite village of \cref{sec:villages} at $p=0.08$, the limit of $\E|\mathcal T|/n$, computed on the local tree by a two-party version of the recursion of \cref{def:v}, is 0.2--0.4\% of a party's payoff at 0.5\% seeding per party and 2--3.6\% at 10\%. Above the threshold the tie set is a large part of the giant component (about a fifth of a party's payoff at $p=0.2$), so (a) alone does not settle robustness there, and we rely on simulation. On SBM networks with $n=4{,}000$ and the composite village's parameters, we ran the two rules on the same graphs, seeds and coins (100 runs per profile, four profiles with 2--5\% seeding per party, including profiles in which the parties seed different communities). At $p=0.2$ the coin rule changes a party's payoff by $+0.03\%$ to $+0.06\%$ of that payoff, within one Monte Carlo standard error in every profile. At $p=0.08$ the change is below $10^{-5}$ per head. A heuristic reason: where the two giant cascades meet, the numbers of informers from each party have the same law, so the two rules split contested people in nearly the same proportions on average. We have no proof of robustness above the threshold.

%% file: s5_local.tex
\section{Competition through crowding: the local game}\label{sec:local}

\subsection{The local game}
Replacing $v$ by its first-order expansion (\cref{prop:expansion}) gives the \emph{local game}
\[
u_A(a,b)=a^\top\bigl(\beta-\Gh(a+b)\bigr),\qquad u_B(a,b)=b^\top\bigl(\beta-\Gh(a+b)\bigr),\qquad a\in\simplex(\sigma_A),\ b\in\simplex(\sigma_B),
\]
with planner objective $R(N)=N^\top(\beta-\Gh N)$ on $\simplex(T)$. The local game is the rigorous small-budget limit of the exact game when multipliers are nearly tied (\cref{thm:near}); that is its role in this paper. With two communities, \cref{sec:exact2} proves the comparisons for the exact game directly.

\paragraph{Status of the local game.} Away from ties the local game is not an order-consistent approximation of the exact game. The antisymmetric part $\Ga$ of $\Gh$ is linear in the multiplier gaps (\cref{lem:Gsym}). An interior equilibrium needs gaps no larger than the order of the budgets; otherwise \cref{prop:small} puts play at a corner. So at interior equilibria $\Ga N$ is of second order in the budgets, the same order as the terms the local game drops. We therefore state \cref{thm:K,thm:two} for the local game as a reduced-form model, and transfer to the exact game only what survives the near-tie limit, in which $\Ga=0$ (\cref{thm:near,cor:main}). The refinements that use $\Ga$ (the effective gap $\Deff$ and the corner results with two communities), and a second-order expansion of $v$, are in \cref{app:local}. For a two-community network shaped like the composite village of \cref{sec:villages} ($w_0=0.34$, $c_{11}=10.6$, $c_{01}=2.4$, $c_{00}\in\{17.8,19.5,21\}$, $p=0.08$, equal budgets $\sigma\in\{0.01,0.03,0.1\}$), the $\Ga$ correction moves the predicted equilibrium--planner gap by 0.001--0.005 of the total budget, while the truncation error of the local game is 0.004--0.03; the sign of the gap is the same in the exact and the local game in every case.

Split the crowding matrix into its symmetric and antisymmetric parts, $\Gs=(\Gh+\Gh^\top)/2$ and $\Ga=(\Gh-\Gh^\top)/2$. Since allocations have a fixed sum, a party can only \emph{reallocate}: feasible directions lie in $\Zs=\{z:\one^\top z=0\}$. Let $\Proj$ be the orthogonal projection onto $\Zs$. For a matrix $X$ with $z^\top Xz>0$ for all nonzero $z\in\Zs$, write $X_\Zs^{-1}g$ for the unique $z\in\Zs$ with $\Proj Xz=\Proj g$.

\begin{lemma}[Curvature]\label{lem:curv}
For $z,z'\in\Zs$, the second derivative of $u_A$ along $z$ is $-2z^\top\Gs z$, and the cross derivative along $z$ (own) and $z'$ (rival) is $-z^\top\Gh z'$. In particular $u_A$ is strictly concave in $a$ on $\simplex(\sigma_A)$ if and only if $\Gs$ is positive definite on $\Zs$, and then a shift of the rival's seeds in any direction $z$ lowers the value of shifting one's own seeds in the same direction: $-z^\top\Gh z=-z^\top\Gs z<0$.
\end{lemma}

\begin{proof}[Proof of \cref{lem:curv}]
$u_A(a,b)=a^\top\beta-a^\top\Gh a-a^\top\Gh b$. Along $a+tz$, the second derivative is $-2z^\top\Gs z$; along $a+tz$ and $b+sz'$, the cross derivative is $-z^\top\Gh z'$. The feasible directions in $\simplex(\sigma_A)$ span $\Zs$.
\end{proof}

The condition ``$\Gs\succ 0$ on $\Zs$'' is the key assumption of this section. For two communities it reads $\Gamma=\Gh_{00}+\Gh_{11}-\Gh_{01}-\Gh_{10}>0$: a seed crowds seeds in its own community more than seeds in the other. We first show when it holds.

\subsection{When is the game concave?}

Let $\ip{x}{y}_w=\sum_k w_kx_ky_k$ and $\|x\|_\mu^2=\sum_k w_k\beta_kx_k^2$. Because $w_kM_{kl}=w_lM_{lk}$, $M$ is self-adjoint for $\ip{\cdot}{\cdot}_w$.

\begin{lemma}[Pair form]\label{lem:pair}
For $z\in\Zs$, let $d=W^{-1}z$ and $m=(I-M)^{-1}d$. Then
\[
2\,z^\top\Gs z=\|m\|_\mu^2-\|d\|_\mu^2 .
\]
\end{lemma}

The left side is minus the planner's second derivative when seed density moves in direction $z$. The right side counts ordered pairs of distinct people in a random person's cascade, weighted by $d$.

\begin{theorem}[Concavity, two communities]\label{thm:concave2}
Let $K=2$, $\rho<1$ and
\begin{equation}\label{eq:assort}
c_{00}+c_{11}\ \ge\ 2c_{01}.
\end{equation}
Then $\Gamma\ge 0$, with equality if and only if $c_{00}=c_{11}=c_{01}$. As $\rho\to 0$, $\Gamma=p(c_{00}+c_{11}-2c_{01})+O(p^2)$, so the condition cannot be weakened at low spread.
\end{theorem}

Condition \eqref{eq:assort} says the average within-community link intensity is at least the cross intensity. It is weaker than $\det C>0$, and it holds in every village of \cref{sec:villages}, where cross-caste links are sparser than links within either caste bloc. The proof (\cref{ec:sec:local}) writes the pair form in the basis $\{\one,d\}$, which is orthogonal for $\ip{\cdot}{\cdot}_w$, and reduces $\Gamma$ to a closed-form expression whose sign follows from \eqref{eq:assort} and $M\ge 0$.

\begin{theorem}[Concavity, any number of communities]\label{thm:concaveK}
Suppose $C$ is positive definite, so that every eigenvalue of $M$ is positive, and let $\lambda_{\min}$ be the smallest. If
\begin{equation}\label{eq:condH}
\frac{\max_k\beta_k}{\min_k\beta_k}<\frac{1}{(1-\lambda_{\min})^2},
\end{equation}
then $\Gs$ is positive definite on $\Zs$. In particular, at a tie ($\beta_k$ all equal), positive definiteness of $C$ suffices.
\end{theorem}

\begin{remark}[Assortativity is not enough when $K\ge 3$]\label{rem:K3}
For $K\ge 3$, concavity can fail even in assortative networks. In random networks with three to five communities (\cref{sec:numerics}), it fails in 0.2--0.6\% of draws with $C$ positive definite and in up to 0.5\% of draws in which every within-community intensity exceeds every cross intensity; it held in all draws satisfying \eqref{eq:condH}. Failures come from interactions between multiplier differences and crowding along chains of communities. Condition \eqref{eq:condH} is crude---it ignores that $d$ is orthogonal to $\one$---but it covers most village cases (\cref{sec:villages}). An exact criterion is available for any $K$: by \cref{lem:pair}, $\Gs\succ0$ on $\Zs$ if and only if the pair form $\|m\|_\mu^2-\|d\|_\mu^2$ is positive on $\{d=W^{-1}z:z\in\Zs\}$; and by \cref{lem:Rcurv} it is non-negative on all of $\R^K$ if and only if $\|I-D^{1/2}HD^{-1/2}\|_2\le1$, with $D=\diag(\beta)$. No explicit condition on $C$ alone is sharp. Even row diagonal dominance of $C$, which is exactly the condition of \cref{thm:Rconcave} when $K=2$, admits a rare failure of $\Gs\succ0$ on $\Zs$ ($1$ in $7{,}344$ random draws). This is not a counterexample to an extension of \cref{thm:Rconcave}: $\Gs$ restricted to $\Zs$ is half the negative Hessian of total reach $R$ only at $N=0$ below the threshold, while \cref{thm:Rconcave} concerns $R$ at every profile.
\end{remark}

\subsection{Equilibrium structure for any number of communities}

\begin{theorem}[The local game]\label{thm:K}
Suppose $\Gs\succ 0$ on $\Zs$.
\begin{enumerate}[label=(\roman*)]
\item \textbf{Existence and uniqueness.} The local game has exactly one Nash equilibrium. With equal budgets it is symmetric.
\item \textbf{Directional strategic substitutes.} For every reallocation $z\in\Zs$, $\partial^2u_A(a+tz,b+sz)/\partial t\,\partial s=-z^\top\Gs z<0$: if the rival shifts seeds in direction $z$, the value of shifting one's own seeds the same way falls.
\item \textbf{Equilibrium versus planner.} Let $N^E$ and $N^P$ be the equilibrium and planner allocations and suppose both are interior. Define the \emph{effective multipliers} $\beff=\beta-2\Ga N^E$, which depend on the equilibrium itself, so the following is an implicit characterisation, explicit only when $\Ga=0$ (\cref{cor:K}):
\[
N^E-N^P=\tfrac16\,(\Gs)_\Zs^{-1}\Proj\beff,\qquad
R(N^P)-R(N^E)=\tfrac1{36}\,(\Proj\beff)^\top(\Gs)_\Zs^{-1}\Proj\beff .
\]
Equivalently, $\Proj\Gs(N^E-N^P)=\tfrac14\Proj\Gh^\top N^E$.
\item \textbf{Unequal budgets.} Let $\nu$ be the unique vector with $\one^\top \nu=1$ and $\Proj\Gh^\top \nu=0$. At an interior equilibrium,
\[
a-b=(\sigma_A-\sigma_B)\,\nu,\qquad
\frac{a}{\sigma_A}-\frac{b}{\sigma_B}=\frac{\sigma_B-\sigma_A}{\sigma_A\sigma_B}\,\bigl(3\Gs+\Ga\bigr)_\Zs^{-1}\Proj\bigl(\beta-2T\Ga \nu \bigr).
\]
\end{enumerate}
\end{theorem}

\begin{lemma}[Symmetrised crowding]\label{lem:Gsym}
Let $H=pW^{1/2}CW^{1/2}$. Then $\Gh=W^{-1/2}YW^{-1/2}$ with
\begin{gather*}
Y=\sum_{m>r\ge0}H^mDH^r+\tfrac12\sum_{m\ge1}H^mDH^m,\\
Y-Y^\top=\sum_{m>r\ge0}\bigl(H^m(D-\beta_1I)H^r-H^r(D-\beta_1I)H^m\bigr).
\end{gather*}
In particular $\Ga$ is linear in $\beta-\beta_1\one$ and vanishes when all $\beta_k$ are equal.
\end{lemma}

\begin{proof}
Since $M^m=W^{-1/2}H^mW^{1/2}$ and $D$ commutes with $W$,
\[
M^mDM^rW^{-1}=W^{-1/2}H^mDH^rW^{-1/2}.
\]
The midpoint terms are symmetric, and $(H^mDH^r)^\top=H^rDH^m$. Replacing $D$ by $D-\beta_1I$ changes nothing in $Y-Y^\top$, because $H^{m+r}-H^{r+m}=0$.
\end{proof}

\paragraph{Interpretation.} Part (i) uses Rosen's (\citeyear{Rosen_1965}) diagonal strict concavity, which here reduces to positive definiteness of $\bigl(\begin{smallmatrix}2&1\\1&2\end{smallmatrix}\bigr)\otimes\Gs$ on $\Zs\times\Zs$. Part (iii) has a Cournot reading. $(\Gh^\top N^E)_l=\sum_k N^E_k\Gh_{kl}$ is the territory a seed in $l$ takes from all \emph{other} seeds: its external crowding. The planner counts this cost in full, while each party counts only the part borne by its own seeds. So, relative to the planner, the equilibrium places extra seeds where a seed takes the most territory from other seeds. The efficiency loss is quadratic in the effective multiplier differences and inversely proportional to the curvature. In part (iv), $\nu$ is the \emph{crowding-neutral} profile: against a population of seeds distributed like $\nu$, a seed imposes the same crowding wherever it is placed. The larger party's extra seeds follow exactly this profile, and the smaller party's \emph{share} vector tilts in a direction driven by the multipliers.

\paragraph{Directional substitutes.} For $K\ge3$, part (ii) signs the cross-partial only when both parties move along the \emph{same} direction $z$. Along distinct directions the cross-partial is $-z_A^\top\Gh z_B$, which has no sign. So best-response maps need not be monotone in any order on $\simplex(\sigma_A)$, and the monotone comparative statics of \citet{Bulow_1985} do not follow from (ii). We use ``strategic substitutes'' in this directional sense throughout. For $K=2$, $\Zs$ is one-dimensional, and (ii) is the usual notion: $u_A$ is submodular in $(x,y)$.

The antisymmetric part $\Ga$ is linear in the multiplier differences $\beta-\beta_1\one$ and vanishes at a tie (\cref{lem:Gsym}). In the near-tie limit of \cref{sec:exact}, budgets and multiplier gaps are of the same small order, crowding is evaluated at the tie, and the limit game is a local game with a symmetric crowding matrix and free multiplier gaps. For such games the formulas simplify.

\begin{corollary}[Symmetric crowding, any $K$]\label{cor:K}
In a local game with $\Gh$ symmetric and $\Gh\succ 0$ on $\Zs$, at interior equilibria
\[
N^E-N^P=\tfrac16\,\Gh_\Zs^{-1}\Proj\beta,\qquad
\frac{a}{\sigma_A}-\frac{b}{\sigma_B}=\frac{\sigma_B-\sigma_A}{3\sigma_A\sigma_B}\,\Gh_\Zs^{-1}\Proj\beta.
\]
Hence, if $\Proj\beta\neq 0$, $\beta^\top(N^E-N^P)>0$: the equilibrium over-targets high-multiplier communities in the $\beta$-weighted sense; and if $\sigma_A<\sigma_B$, then $\beta^\top a/\sigma_A>\beta^\top b/\sigma_B$: the smaller party's average multiplier per seed is higher.
\end{corollary}

\begin{proof}[Proof of \cref{cor:K}]
With $\Ga=0$, $\beff=\beta$ and the formulas follow from \cref{thm:K}. Since $(\Gh)_\Zs^{-1}\Proj\beta\in\Zs$, $\beta^\top(N^E-N^P)=\frac16(\Proj\beta)^\top\Gh_\Zs^{-1}\Proj\beta>0$ because $\Gh_\Zs^{-1}$ is positive definite on $\Zs$; the share statement is identical.
\end{proof}

Away from ties, $\Ga\ne 0$ and the effective multipliers $\beff$ differ from $\beta$. Within the local game, for two communities this only strengthens the comparisons (\cref{prop:asym} in \cref{app:local}); for $K\ge 3$ the comparisons in terms of $\beta$ can fail at corner equilibria far from ties (\cref{app:local}).

\subsection{Two communities in closed form}\label{sec:two}

With $K=2$ write $x=a_0$, $y=b_0$ for the two parties' seed densities in community 0, $z=x+y$, $\delta=\beta_0-\beta_1$, and
\[
\Gamma=\Gh_{00}+\Gh_{11}-\Gh_{01}-\Gh_{10},\qquad \Deff=\delta-(\Gh_{01}-\Gh_{10})\,T .
\]
Let $[\,\cdot\,]_I$ denote projection onto an interval $I$.

\begin{theorem}[Two communities]\label{thm:two}
Suppose $\Gamma>0$.
\begin{enumerate}[label=(\roman*)]
\item $\partial^2u_A/\partial x^2=-2\Gamma$ and $\partial^2u_A/\partial x\partial y=-\Gamma$.
\item $A$'s best response is $x=\bigl[(\delta+(\Gh_{11}-\Gh_{01})T+(\Gh_{11}-\Gh_{10})\sigma_A-\Gamma y)/(2\Gamma)\bigr]_{[0,\sigma_A]}$, and similarly for $B$.
\item The equilibrium is unique. With equal budgets $\sigma$ it is symmetric, with
 $x^*=\bigl[(\delta+(3\Gh_{11}-2\Gh_{01}-\Gh_{10})\sigma)/(3\Gamma)\bigr]_{[0,\sigma]}$.
\item The planner puts $z^P=\bigl[(\delta+(2\Gh_{11}-\Gh_{01}-\Gh_{10})T)/(2\Gamma)\bigr]_{[0,T]}$ in community 0.
\item At an interior equilibrium with an interior planner choice,
\[
z^E-z^P=\frac{\Deff}{6\Gamma},\qquad R(z^P)-R(z^E)=\frac{\Deff^2}{36\Gamma},\qquad
\frac{x}{\sigma_A}-\frac{y}{\sigma_B}=-\frac{(\sigma_A-\sigma_B)\,\Deff}{3\Gamma\,\sigma_A\sigma_B}.
\]
With equal budgets, $\operatorname{sign}(z^E-z^P)\in\{\operatorname{sign}\Deff,0\}$ in all cases.
\end{enumerate}
\end{theorem}

\subsection{From the local game to the exact game}\label{sec:exact}

The local game drops terms of second order in seed densities. They are negligible relative to the strategic terms when the multipliers are close: then the first-order incentive to tilt toward one community, $\delta$, is itself of the order of crowding. In the composite village of \cref{sec:villages} the two caste blocs have multipliers 2.59 and 2.66, although in the median individual village the gap is about 14\%. We formalise it as a limit.

\begin{lemma}[Analyticity]\label{lem:analytic}
Fix parameters $\theta^*=(w^*,C^*,p^*)$ with $\rho(M^*)<1$. The territory function $v(N;\theta)$ is real-analytic jointly in seed densities and parameters on a neighbourhood of $(0,\theta^*)$. In particular $\Gh(\theta)$ is continuous and derivatives of the series may be taken term by term.
\end{lemma}

\begin{theorem}[Exact game near ties]\label{thm:near}
Let $\theta^*$ satisfy $\rho(M^*)<1$, $\beta(\theta^*)=\bar\beta\one$, and $\Gs(\theta^*)\succ 0$ on $\Zs$ (for $K=2$ it suffices that \eqref{eq:assort} holds with $C^*$ not constant; for any $K$ that $C^*$ is positive definite). Let $\theta_\sigma\to\theta^*$ with $\hat\beta_\sigma:=(\beta(\theta_\sigma)-\beta_1(\theta_\sigma)\one)/\sigma\to\hat\beta$. Budgets are $\sigma b_A$ and $\sigma b_B$; write allocations as $a=\sigma\hat a$, $b=\sigma\hat b$ with $\hat a\in\simplex(b_A)$, $\hat b\in\simplex(b_B)$, and rescale payoffs as $\tilde u_A=(u_A-\sigma b_A\beta_1(\theta_\sigma))/\sigma^2$. Then:
\begin{enumerate}[label=(\roman*)]
\item $\tilde u_A\to\bar u_A(\hat a,\hat b):=\hat a^\top\bigl(\hat\beta-\Gh^*(\hat a+\hat b)\bigr)$ in $C^2$, where $\Gh^*=\Gh(\theta^*)$ is symmetric; likewise for $B$ and the planner.
\item For all small $\sigma$, the exact game has exactly one equilibrium; it is symmetric when $b_A=b_B$; and choices are directional strategic substitutes in every direction $z\in\Zs$.
\item The exact equilibrium and the planner's choice converge to those of the local game $\bar u$. If $|\theta_\sigma-\theta^*|+|\hat\beta_\sigma-\hat\beta|=O(\sigma)$, the error is $O(\sigma)$.
\end{enumerate}
\end{theorem}

\begin{corollary}[Main results for the exact game]\label{cor:main}
Under \cref{thm:near}, suppose the equilibrium and the planner's choice of the limit game $\bar u$ are interior and $\Proj\hat\beta\ne 0$. Then for all small $\sigma$, in the exact large-network game:
\begin{enumerate}[label=(\alph*)]
\item the equilibrium is unique, symmetric with equal budgets, and choices are directional strategic substitutes;
\item it over-targets high-multiplier communities: $\beta(\theta_\sigma)^\top(N^E-N^P)>0$; for $K=2$, it puts strictly more seeds in the higher-multiplier community than the planner;
\item if $b_A<b_B$, the smaller party's average multiplier per seed is strictly higher; for $K=2$, it puts a strictly larger share of its seeds in the higher-multiplier community.
\end{enumerate}
\end{corollary}

The interiority condition is needed. With $\hat\beta$ large relative to budgets, the equilibrium of the limit game sits at a corner (\cref{prop:small}). For $K=2$ the weak comparisons still hold there in the limit game (\cref{prop:corners} in \cref{app:local}, with $\Ga=0$), and \cref{thm:exact2} gives them in the exact game under its hypotheses; for $K\ge3$ at corners we do not know.

\paragraph{Why ties.} \Cref{thm:near} lets the multiplier gaps shrink at the same rate as budgets. This is the only way the small-budget limit is non-degenerate. If the network is held fixed with $\Proj\beta\ne0$, then $\hat\beta_\sigma=(\beta-\beta_1\one)/\sigma$ diverges, and for small $\sigma$ both the exact and the local equilibria put every seed in the highest-multiplier community (\cref{prop:small}). If the gaps shrink faster than budgets, $\hat\beta=0$; the limit game is then pure crowding, and at an interior equilibrium it coincides with the planner's choice (\cref{cor:K}), so there is no over-targeting to describe. Gaps of order $\sigma$ are exactly where targeting and crowding trade off, and that is where the local game is the correct small-budget limit.

\subsection{Two communities: the exact game at any budget}\label{sec:exact2}

With two communities the comparisons can be stated for the exact large-network game directly, in both regimes and at any budget, without the local expansion. The price is that they are stated relative to an endogenous object, the community whose seeds hold more territory at equilibrium, and that two of their hypotheses are proved only for small budgets. \Cref{cor:identify} and the list at the end of this subsection say exactly what is proved. Write $x=a_0$, $y=b_0$ and $z=x+y$ as in \cref{sec:two}. Territories depend on the profile only through $z$, so write $v_k(z)$ for $v_k(z,T-z)$, and let
\[
\Lambda(z)=v_0(z)-v_1(z)
\]
be the territory gap. A party that moves $h$ of its seeds from community 1 to community 0 gains
\[
\Upsilon_A(h)=u_A(x+h,y)-u_A(x,y)=h\,\Lambda(z+h)+x\,\Delta_hv_0+(\sigma_A-x)\,\Delta_hv_1,\qquad \Delta_hv_k=v_k(z+h)-v_k(z),
\]
and similarly $\Upsilon_B(h)$ with $(y,\sigma_B)$. Since total reach is $R(z)=zv_0(z)+(T-z)v_1(z)$, these gains satisfy the exact identity
\begin{equation}\label{eq:Rgain}
R(z+h)-R(z)=\Upsilon_A(h)+\Upsilon_B(h)-h\,\Lambda(z+h).
\end{equation}
The planner counts both parties' gains but not the transfer $h\Lambda(z+h)$. A seed moved to the community with the larger territory gains that territory for its party, partly at the expense of the other party, and the planner does not count the part taken from the rival. This is the Cournot wedge; the theorem below makes it exact.

\begin{theorem}[Two communities: exact comparisons]\label{thm:exact2}
Let $K=2$, let $\rho$ be arbitrary, and let $(a,b)$ be a pure equilibrium of the exact limit game with $z=x+y$. Label the communities so that the equilibrium territory gap is $\Lambda(z)\ge0$.
\begin{enumerate}[label=(\alph*)]
\item \textbf{Over-targeting.} Suppose $R$ is strictly concave along reallocations (by \cref{thm:Rconcave}, it suffices that $c_{01}\le\min(c_{00},c_{11})$ with $C$ not constant). If a party puts all its seeds in community 0 while $z<T$, suppose also that $v_0$ does not increase as seeds move into community 0: $v_0(z+h)\le v_0(z)$ for small $h>0$. Then every planner optimum puts at most $z$ in community 0: $z^P\le z^E$. If $\Lambda(z)>0$ and both parties' allocations are interior, $z^P<z^E$.
\item \textbf{The smaller party concentrates.} Suppose $\sigma_A<\sigma_B$ and the law of demand holds at the equilibrium: $\Lambda'(z)<0$. Then $x/\sigma_A\ge y/\sigma_B$, strictly if $\Lambda(z)>0$ and the common share would lie in $(0,1)$.
\end{enumerate}
\end{theorem}

\paragraph{The law of demand.} Part (b) needs the territory gap to shrink as seeds move into community 0. With $e=(1,-1)$, $J_{kl}=\partial v_k/\partial N_l$ and $\gamma_k=e^\top\nabla^2v_k\,e$, differentiating $R(N)=\sum_kN_kv_k(N)$ twice along $e$ gives the identity
\begin{equation}\label{eq:lawdemand}
\Lambda'(z)=e^\top Je=\tfrac12\Bigl(e^\top\nabla^2R\,e-\sum_kN_k\gamma_k\Bigr).
\end{equation}

\begin{proposition}[Law of demand]\label{prop:lawdemand}
Let $K=2$.
\begin{enumerate}[label=(\roman*)]
\item If $R$ is strictly concave along reallocations at $N$ and both territories are convex along reallocations at $N$ ($\gamma_0,\gamma_1\ge0$), then $\Lambda'<0$ at $N$.
\item If $\rho<1$ and \eqref{eq:assort} holds with $C$ not constant, there is $T_0>0$ such that $\Lambda'<0$ at every profile with $T\le T_0$.
\item If $\rho>1$, $M$ is primitive and $\psi_0\ne\psi_1$, there is $T_0>0$ such that $\Lambda'<0$ at every profile with $T\le T_0$, the communities being labelled so that $\psi_0>\psi_1$ (\cref{cor:Vexact}).
\end{enumerate}
\end{proposition}

\begin{proof}[Proof of \cref{prop:lawdemand}]
(i) is \eqref{eq:lawdemand}: the first term is negative and the second non-positive. (ii) By \cref{lem:analytic}, $J(N)=-\Gh+O(|N|)$ uniformly near $N=0$, so $\Lambda'=-\Gamma+O(T)$, and $\Gamma>0$ by \cref{thm:concave2}. (iii) is \cref{cor:Vexact}(i) \citep{Karmakar_2026B}.
\end{proof}

So the law of demand is proved for small budgets in both regimes. Convexity of territories along reallocations is proved for small budgets above the threshold (\citealp{Karmakar_2026B}; \cref{cor:Vexact}) but not in general, so part (i) is a conditional statement. Numerically the law of demand is broader than either sufficient condition. At 4{,}000 random profiles satisfying \eqref{eq:assort}, in both regimes and at total densities from $10^{-3}$ to $0.9\min_kw_k$, it held in every case, including the 2{,}000 profiles where only the weaker condition \eqref{eq:assort} holds and \cref{thm:Rconcave} does not apply. In disassortative networks ($c_{01}>(c_{00}+c_{11})/2$) it held in only 24\% of non-viral and 68\% of viral profiles. Neither row nor column dominance of the crowding Jacobian explains it: each fails at a majority of profiles where the law of demand holds.

\begin{conjecture}[Law of demand]\label{conj:lawdemand}
Let $K=2$ and suppose \eqref{eq:assort} holds with $C$ not constant. Then $\Lambda'(z)<0$ at every profile, below and above the threshold.
\end{conjecture}

\paragraph{Own-crowding.} The corner condition in \cref{thm:exact2}(a) asks that, in the community whose seeds hold more territory, own seeds crowd more than the other community's. It is the exact-game version of \cref{lem:rowdom} in \cref{app:local}.

\begin{conjecture}[Own-crowding]\label{conj:rowdom}
Let $K=2$ and suppose \eqref{eq:assort} holds with $C$ not constant. At every profile, if $v_h\ge v_l$ then $v_h$ does not increase when seeds move from $l$ into $h$.
\end{conjecture}

\begin{proposition}[Own-crowding with small budgets]\label{prop:rowdomsmall}
Let $K=2$. There is $T_0>0$ such that the conclusion of \cref{conj:rowdom} holds, strictly, at every profile with $T\le T_0$, in each of two cases: (i) $\rho<1$, $C$ is not constant and \eqref{eq:assort} holds; (ii) $\rho>1$, $M$ is primitive and $\psi_0\ne\psi_1$.
\end{proposition}

At 4{,}000 random profiles satisfying \eqref{eq:assort}, in both regimes and at total densities from $10^{-3}$ to $0.9\min_kw_k$, the conclusion of \cref{conj:rowdom} held in every case; in disassortative networks it failed at 28\% of non-viral and 3\% of viral profiles.

\paragraph{Existence of a pure equilibrium.} Own payoffs in the exact game are concave whenever total reach is concave and territories are convex, and for all small budgets below the threshold.

\begin{proposition}[Pure equilibrium, two communities]\label{prop:exist2}
Let $K=2$.
\begin{enumerate}[label=(\roman*)]
\item Suppose that, at every profile with both communities seeded, $R$ is strictly concave along reallocations and $\gamma_0,\gamma_1\ge0$. Then each party's payoff is strictly concave in its own allocation, best responses are unique, and a pure equilibrium exists.
\item If $\rho<1$ and \eqref{eq:assort} holds with $C$ not constant, there is $T_0>0$ such that for all budgets with $T\le T_0$ each party's payoff is strictly concave in its own allocation and a pure equilibrium exists.
\item If $\rho>1$, $M$ is primitive, $\psi_0\ne\psi_1$ and $\sigma_A,\sigma_B\ge r_1T$ for a fixed $r_1>0$, the same holds (\cref{cor:Vexact}(iii)).
\end{enumerate}
\end{proposition}

\paragraph{Weakly linked communities.} The small-budget results above are perturbations of the empty network of seeds. The next result perturbs instead in the strength of the link between the communities, and so holds at every budget. When $c_{01}=0$ each community is a one-community Tullock game, in which everything can be proved, and the conclusions survive a weak link.

\begin{proposition}[Weakly linked communities, any budget]\label{prop:weak}
Let $K=2$, fix $w$, $p$, $c_{00},c_{11}>0$ with $pc_{kk}w_k<1$ for $k=0,1$, and fix $\delta\in(0,1)$. There is $\bar c>0$ such that if $0<c_{01}\le\bar c$, then for all budgets with $T\le(1-\delta)\min_kw_k$ and at every profile:
\begin{enumerate}[label=(\roman*)]
\item the law of demand holds, $\Lambda'<0$;
\item own-crowding holds strictly in both communities: $\partial v_h/\partial N_h<\partial v_h/\partial N_l$ for $h\ne l$;
\item each party's payoff is strictly concave in its own allocation.
\end{enumerate}
Hence a pure equilibrium exists, and at every pure equilibrium the conclusions of \cref{thm:exact2}(a) and (b) hold.
\end{proposition}

The constant $\bar c$ is not explicit. Numerically the conclusions hold far from the decoupled limit. For $w=(0.3,0.7)$, $c_{00}=20$, $c_{11}=8$ and $\rho=0.8$, at budgets up to $0.9\min_kw_k$, the largest values of $\Lambda'$ and of the own curvature over a grid of profiles were $-10.6$ and $-13.1$ at $c_{01}=0.2$. They were still $-2.2$ and $-3.2$ at $c_{01}=6$, when the cross density is three quarters of the smaller within-community density.

\paragraph{Which community is over-targeted.} \Cref{thm:exact2} is stated relative to the community with the larger equilibrium territory. The next corollary identifies it from primitives in the regimes where we can.

\begin{corollary}[The over-targeted community]\label{cor:identify}
Let $K=2$.
\begin{enumerate}[label=(\roman*)]
\item \emph{Fixed network, small budgets, below the threshold.} Let $\rho<1$, $\beta_0>\beta_1$, and let \eqref{eq:assort} hold with $C$ not constant. There is $T_0>0$ such that for all budgets with $T\le T_0$ a pure equilibrium exists, and at every pure equilibrium the conclusions of \cref{thm:exact2}(a) and (b) hold with community 0, the higher-multiplier community, as the over-targeted one. No hypothesis of \cref{thm:exact2} remains.
\item \emph{Near ties.} Under the conditions of \cref{cor:main}, the over-targeted community is the higher-multiplier community, and the comparisons are strict.
\item \emph{Fixed network, small budgets, above the threshold.} Let $\rho>1$, $M$ primitive, $\psi_0>\psi_1$ and $c_{01}\le\min(c_{00},c_{11})$, with $C$ not constant, and let $\sigma_A,\sigma_B\ge r_1T$ for a fixed $r_1>0$. There is $T_0>0$ such that for all budgets with $T\le T_0$ a pure equilibrium exists, and at every pure equilibrium the conclusions of \cref{thm:exact2}(a) and (b) hold with community 0, the higher-growth-weight community, as the over-targeted one. No hypothesis of \cref{thm:exact2} remains. Both parties put almost all their seeds in community 0, and the planner puts almost all seeds in $\arg\max_k\varpi_k$ (\cref{cor:viralseed,cor:rent}).
\end{enumerate}
\end{corollary}

Parts (i) and (iii) are unconditional but have little content on their own. For a fixed network and small enough budgets, the equilibrium is at or near the corner of \cref{prop:small} or \cref{cor:viralseed}, where both comparisons hold weakly. Part (iii) has more bite than part (i), because there the planner's target can differ from the parties' (\cref{cor:rent}). The non-trivial comparisons are those of part (ii), where gaps and budgets are of the same order, and those at moderate budgets. At moderate budgets the identity of the over-targeted community, the law of demand and own-crowding are numerical findings, reported next.

We computed all pure equilibria of the exact game in 1{,}600 random two-community networks: half below and half above the threshold ($\rho$ uniform on $[0.2,0.97]$ and $[1.05,3]$), $w_0$ uniform on $[0.1,0.9]$, total budgets log-uniform from $0.002$ to $0.9\min_kw_k$, and the smaller party holding 50\%, 30\% or 15\% of all seeds. In every viral network and in half of the non-viral ones $c_{01}\le\min(c_{00},c_{11})$; in the other half only \eqref{eq:assort} holds. There were 1{,}600 equilibria, 1{,}460 of them at a corner. Total reach was concave, and the law of demand held at every equilibrium. Own-crowding held in all 84 corner cases that need it. With community 0 fixed by the equilibrium labelling, rather than by the larger territory at each profile as in \cref{conj:rowdom}, it fails at about a third of all profiles, so the corner condition is a property of equilibria. Both comparisons held at every equilibrium relative to the community with the larger equilibrium territory. That community was the higher-multiplier community in every non-viral case. It was the higher-growth-weight community in every viral case except three interior equilibria where the territory gap is below $2\times10^{-4}$ of the territory scale, a numerical tie. The identification is a property of equilibria, not of profiles: at arbitrary profiles the larger-territory community is the higher-multiplier (or higher-growth-weight) one in only about 98\% of cases.

\paragraph{What is proved.} For two communities:
\begin{itemize}
\item \emph{proved for every budget:} the comparisons of \cref{thm:exact2}, relative to the larger-territory community, given strictly concave total reach, the law of demand (for (b)) and own-crowding at corners (for (a)); concavity of total reach under $c_{01}\le\min(c_{00},c_{11})$ (\cref{thm:Rconcave});
\item \emph{proved for small budgets, in both regimes:} the law of demand, own-crowding, existence of a pure equilibrium, and the identity of the over-targeted community, the higher-multiplier community below the threshold and the higher-growth-weight community above it (\cref{cor:identify}(i) and (iii); above the threshold under $c_{01}\le\min(c_{00},c_{11})$ and with each party holding a fixed share of the seeds);
\item \emph{proved at every budget below the threshold for weakly linked communities:} the law of demand, own-crowding, own-concavity, existence, and hence the comparisons of \cref{thm:exact2} at every pure equilibrium (\cref{prop:weak});
\item \emph{proved in the near-tie limit:} uniqueness and strict comparisons in terms of multipliers (\cref{cor:main});
\item \emph{numerical at moderate budgets:} the law of demand and own-crowding at every profile (\cref{conj:lawdemand,conj:rowdom}), existence and uniqueness of equilibrium, and the identity of the over-targeted community.
\end{itemize}

\subsection{Computing equilibria}\label{sec:algo}

The territory function can be evaluated without simulation. Truncating the series at depth $D$, the backward recursion $u_D=\one$, $u_{m-1}=\one+MG_mu_m$ gives $v\approx u_0$ in $O(K^2D)$ operations, and for $\rho<1$ the truncation error is at most $\sum_{d>D}M^d\one=O(\rho^D)$. Equilibria of the local game can then be computed by projected gradient play.

\begin{proposition}[Linear convergence of projected gradient play]\label{prop:algo}
Suppose $\Gs\succ 0$ on $\Zs$ with smallest eigenvalue $\kappa>0$ there. Let $g(a,b)=(\nabla_au_A,\nabla_bu_B)=(\beta-2\Gs a-\Gh b,\ \beta-2\Gs b-\Gh a)$, $J$ its (constant) Jacobian and $L_J=\|J\|$. Projected gradient play with step $\gamma=\kappa/L_J^2$,
\[
(a,b)_{t+1}=\mathrm{proj}_{\simplex(\sigma_A)\times\simplex(\sigma_B)}\bigl((a,b)_t+\gamma\,g((a,b)_t)\bigr),
\]
converges to the unique equilibrium $x^*$ with $|x_t-x^*|\le(1-\kappa^2/L_J^2)^{t/2}|x_0-x^*|$.
\end{proposition}

Each step costs one projection onto a simplex ($O(K\log K)$) and one matrix--vector product. For the exact game we use the same iteration with exact payoffs, or a fine grid when $K=2$; near ties \cref{thm:near} makes the exact pseudo-gradient strongly monotone too, so the guarantee carries over for small budgets.

%% file: s6_numerics.tex
\section{Numerical results}\label{sec:numerics}

This section checks the payoff formula against simulation and studies the exact game where the theorems do not reach: away from ties, at corner solutions, for $K\ge 3$, and in the viral regime. Methods and code are described in \cref{app:numerics}.

\subsection{The payoff formula}
\begin{figure}[t]
\centering
\includegraphics[width=0.55\textwidth]{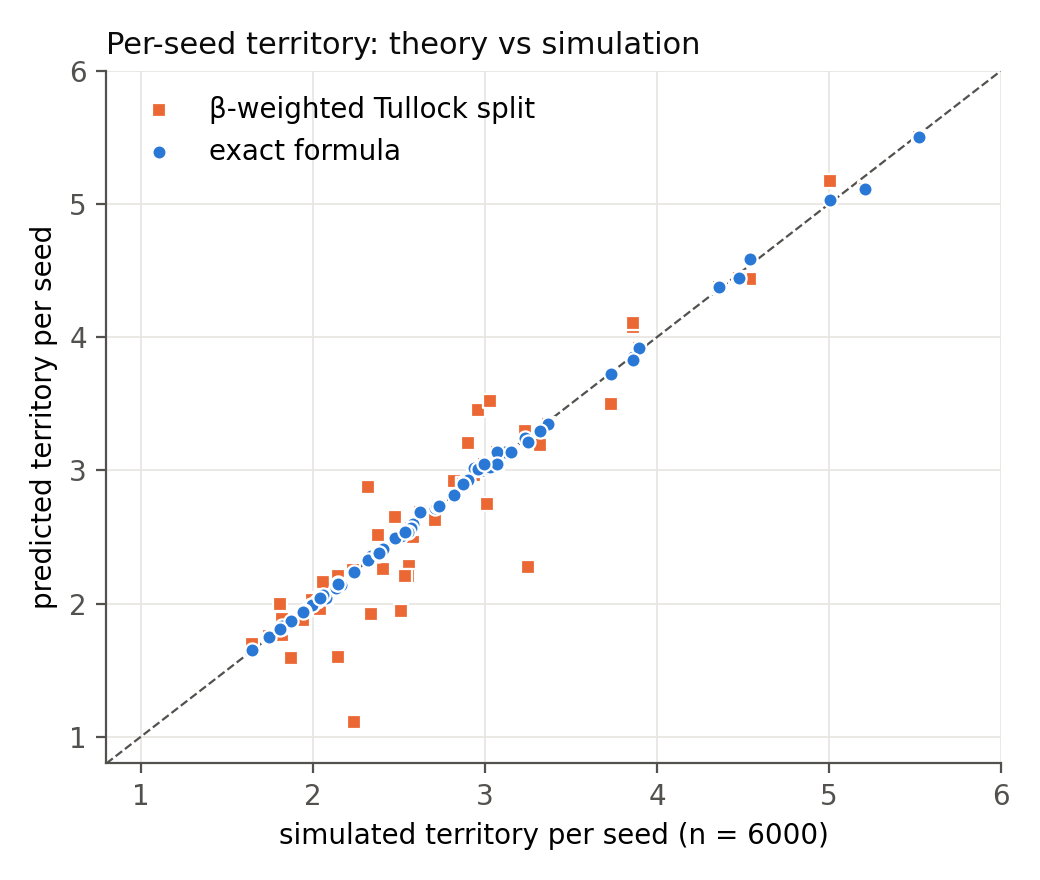}
\caption{Per-seed territory: the formula of \cref{def:v} (circles) and a $\beta$-proportional split of total reach (squares) against simulated territory on SBM networks with $n=6000$, two communities, $\rho\in[0.53,0.84]$.}\label{fig:validation}
\end{figure}

\Cref{fig:validation} compares the territory formula with simulated territories on SBM networks with $n=6000$: five two-community networks with $\rho$ from 0.53 to 0.84, and nine seed configurations each, with up to 700 seeds. The median relative error is 0.4\% and the largest 2.3\%. A natural shortcut---splitting total reach across communities in proportion to $\beta$---is off by up to 50\% when one community is seeded much more heavily than the other, so the shape of the territory function matters. In the viral regime we simulated two networks ($w=(0.3,0.7)$, $C=\bigl(\begin{smallmatrix}24&3\\3&11\end{smallmatrix}\bigr)$, $\rho=1.3$ and $2.0$, $n=6000$) with five seed configurations each, from 5+5 to 300+50 seeds (16 community-level territories, 480 network draws each). The relative deviation from the formula is at most 0.9\% except in the 5+5 configuration at $\rho=1.3$, where a few cascades decide the split of the giant and territories are measured only to $\pm2.5\%$; there the deviations are 4.2\% and 3.3\% (1.8 and 1.2 standard errors). At $\rho=2$ every territory is within one standard error. At $\rho=1.3$ the two single-community configurations show a small but statistically detectable bias ($-0.55\%$ and $-0.88\%$, 2.0 and 3.4 standard errors), the finite-size bias that \cref{sec:villages} also finds above the threshold, where we prove no rate. Simulations directly on the limit tree agree with the series within two standard errors in all four parameter sets tried (40{,}000 trees each), and to 0.1--0.4\% in a high-precision run with heavy seeding. The identity of \cref{prop:total} holds to $10^{-13}$ in 300 random cases with $\rho$ from 0.3 to 4.

\subsection{Two communities: parameter sweeps of the exact game}
We computed equilibria of the exact large-network game (\cref{cor:payoffs}) on a 101-point grid of seed shares per party. The design varies the minority share $w_0\in\{0.1,0.2,0.34,0.5\}$, the cohesion ratio $c_{00}/c_{11}\in\{1,1.7,3,5\}$ (with $c_{11}=10$ and $c_{01}=2$), $\rho\in\{0.3,0.6,0.85,1.5\}$ and the budget per party $\sigma\in\{0.005,0.02,0.05,0.15\}$: 256 cases. In 48 of them total seeding $T=2\sigma$ is at least the smaller community's share, which violates \ref{S2}: some profiles on the grid would seed more than the whole community, where the territory formula has no meaning. We exclude these cases, which leaves 208: 156 non-viral and 52 viral. Most non-viral cases are far from a tie: the median gap between the two multipliers is 34\% of their average, and it exceeds 15\% in nearly three quarters of the cases.

Grid equilibria are approximate equilibria of the continuous game. We therefore evaluated each grid equilibrium against deviations on a grid twenty times finer. In every case with a grid equilibrium, it is an $\epsilon$-equilibrium of the continuous game with $\epsilon$ at most $1.2\times10^{-5}$ of the equilibrium payoff (median 0). ``Unique'' below means unique among grid points.

\paragraph{Equal budgets, non-viral (156 cases).}
\begin{itemize}
\item There is exactly one grid equilibrium, and it is symmetric, in 146 cases. In the other 10 the grid shows a pair of adjacent points, $(x,x+0.01)$ and its mirror image, and no symmetric grid point; the symmetric equilibrium of the continuous game lies between them.
\item Choices are strategic substitutes in all cases: the best response to a rival who seeds only community 0 never puts more in community 0 than the best response to a rival who seeds only community 1. The inequality is strict in 53 cases; in the rest both best responses sit at the same corner.
\item Relative to the planner, the equilibrium never puts less into the higher-multiplier community, and puts strictly more in 42 of the 146 cases with a symmetric grid equilibrium. The excess share is 0 at the median for $\sigma\le 0.05$ and 0.15 at $\sigma=0.15$; the largest is 0.375, at $\rho=0.85$.
\item Equilibrium efficiency, equilibrium reach over the planner's, is at least 0.955.
\item At $\sigma=0.005$ both parties put everything in the higher-multiplier community in 44 of 48 cases (\cref{prop:small}); in three of the others the two multipliers are equal.
\end{itemize}

\paragraph{Unequal budgets (108 non-viral cases).} All of these satisfy \ref{S2}. With budget ratios from 2.5 to 30, the smaller party puts a strictly larger share of its seeds into the higher-multiplier community in 71 cases and the same share in 37 (both at a corner); it never puts a smaller share. The equilibrium is unique in 106 cases; the other two show two adjacent grid points.

\paragraph{Viral regime (52 cases, $\rho=1.5$).} Strategic substitutes \emph{fail} in 22 cases: there a party's best response moves toward the community its rival floods. Once cascades merge into a giant component, the game becomes a race for the giant, and seeding where the rival seeds can pay. Efficiency is at least 0.857, lower than in the non-viral regime. Multipliers are not defined here, so the over-targeting comparison does not apply. \Cref{sec:viral} explains these findings: the viral game is a contest for the giant component, and the failures of substitutability are the escalation of the party that is ahead in that contest.

\subsection{More than two communities}
\paragraph{Concavity.} We drew random networks with $K=3,4,5$, community shares from Dirichlet distributions, a mix of assortative and unstructured link matrices, and $\rho$ up to $0.999$ (\cref{app:numerics}). \Cref{tab:concK} reports how often $\Gs\succ 0$ on $\Zs$ fails. Concavity never fails under condition \eqref{eq:condH}, as \cref{thm:concaveK} requires, and almost never under diagonal dominance, but it does fail occasionally in assortative networks.

\begin{table}[t]
\centering\small
\caption{Failures of concavity ($\Gs\succ 0$ on $\Zs$) in random networks, by condition on $C$}\label{tab:concK}
\begin{tabular}{lrrr}
\toprule
Condition & $K=3$ & $K=4$ & $K=5$\\
\midrule
Condition \eqref{eq:condH} & 0 / 209 & 0 / 45 & 0 / 9\\
$C$ diagonally dominant & 0 / 2{,}995 & 0 / 2{,}423 & 1 / 1{,}926\\
$c_{kk}\ge c_{kl}$ for all $l$ & 1 / 3{,}540 & 7 / 3{,}590 & 17 / 3{,}665\\
$C$ positive definite & 8 / 4{,}258 & 16 / 4{,}174 & 26 / 4{,}143\\
\bottomrule
\end{tabular}
\end{table}

\paragraph{Closed forms and comparisons away from ties.} In 300 random local games with $K\in\{3,4\}$ and interior equilibria, the closed forms of \cref{thm:K} match a projected-gradient solver to $9\times10^{-9}$. Away from ties, the equilibrium over-targets in the $\beta$-weighted sense, $\beta^\top(N^E-N^P)\ge 0$, in all 281 cases with an interior planner choice, and the smaller party has the higher $\beta$-weighted allocation in all 300 cases. These two statements are proved only near ties for $K\ge 3$.

%% file: s6b_viral.tex
\section{Above the threshold: the viral regime}\label{sec:viral}

When $\rho>1$, each adopter passes the message to more than one person on average, cascades merge into a giant component, and a positive share of the population is reached. \Cref{thm:L}(b) and \cref{cor:payoffs} give exact payoffs at every allocation, but multipliers are no longer defined and the local game of \cref{sec:local} does not apply. This section shows that the game becomes a contest for the giant component, characterises its first two orders, and explains why strategic substitutes can fail.

\paragraph{Notation.} Throughout this section $\rho>1$ and $M$ is primitive, which holds when $C$ is irreducible and some $c_{kk}>0$ (as in every village). Let $\psi>0$ and $\ell>0$ be the right and left Perron vectors of $M$ with $\ell^\top\psi=1$, so that $M^m/\rho^m\to\psi\ell^\top$, and let $Q=I-\psi\ell^\top$. Let $\zeta_l$ be the survival probability of the multi-type Poisson Galton--Watson tree with root type $l$, and
\[
\xi=\sum_lw_l\zeta_l,
\]
the share of the population in the giant component. $\psi_k$ measures how fast a cascade started in community $k$ grows in the long run. With $\tilde M=M\diag(\one-\zeta)$, the offspring matrix of a cascade conditioned to die out, let
\[
\varpi_k=(1-\zeta_k)\bigl[(I-\tilde M)^{-1}\one\bigr]_k ,
\]
the expected number of people a seed in $k$ reaches \emph{if} its cascade dies out before joining the giant: the seed's \emph{periphery}. Total seed density is $\varepsilon=\one^\top N$.

\subsection{Few seeds: a lottery contest for the giant}

In this subsection $\one^\top N=\varepsilon$, $q=W^{-1}N$, and $P_m=(MG_1)\cdots(MG_m)$ with $P_0=I$. By the proof of \cref{thm:L}(b), the territory series converges whenever $q\ne0$.

\begin{theorem}[Viral territories]\label{thm:V}
Uniformly over seed allocations $N\ge 0$ with $\one^\top N=\varepsilon$, including allocations that leave some communities unseeded,
\[
\max_k\Bigl|\frac{v_k(N)\,(\psi^\top N)}{\xi\,\psi_k}-1\Bigr|\longrightarrow 0\qquad\text{as }\varepsilon\to 0 .
\]
\end{theorem}

\paragraph{Order of limits.} \Cref{thm:V} is a statement about the limit territory function $v$, so the network size goes to infinity first (\cref{thm:L}(b)) and the seed density $\varepsilon$ goes to zero afterwards. It covers seed numbers that grow linearly in $n$, however slowly. It does not cover a bounded number of seeds, the regime of \citet{Akbarpour_2025}. There each cascade reaches the giant only with probability $\zeta_k<1$, and the split of the giant among the cascades that reach it stays random as $n\to\infty$.

\begin{lemma}\label{lem:Vgiant}
$\zeta_l>0$ for every $l$, and $\sup_{N\ge0,\ \one^\top N=\varepsilon}|R(N)-\xi|\to0$ as $\varepsilon\to0$, where $R(N)=\sum_lw_l\pi_l(q)$.
\end{lemma}

A seed in community $k$ thus holds on average the share $\psi_k/(\psi^\top N)$ of the giant component. The reason is that seeds start far apart, each cascade either dies out or grows like $\rho^t$ in the Perron direction, and all cascades grow at the same rate, so the giant is split in proportion to the seeds' growth weights. The proof (\cref{ec:sec:viral}) splits the territory series at a fixed depth, uses Perron--Frobenius to show that every territory is a common constant times $\psi_k$ up to a bounded term, and pins the constant down with the total-reach identity of \cref{prop:total} and a lemma showing that total reach tends to $\xi$ uniformly.

\begin{corollary}[A lottery contest]\label{cor:lottery}
Uniformly over allocations with total budget $T\to 0$,
\[
u_A(a,b)=\xi\,\frac{\psi^\top a}{\psi^\top(a+b)}\,\bigl(1+o(1)\bigr).
\]
\end{corollary}

\begin{proof}[Proof of \cref{cor:lottery}]
$u_A=\sum_ka_kv_k=\xi\,(\psi^\top a)/(\psi^\top N)\cdot(1+\bar\theta_A)$ with $|\bar\theta_A|\le\max_k|\theta_k|\to0$.
\end{proof}

The viral game is therefore, to first order, a Tullock lottery contest for the giant component in which a seed in community $k$ counts with weight $\psi_k$.

\begin{corollary}[Seed the fastest-growing community]\label{cor:viralseed}
Let $k^*$ be the unique maximiser of $\psi_k$ and fix $r\in(0,\frac12]$. For every $\tau>0$ there is $T_0>0$ such that, whenever $T\le T_0$ and $\sigma_A,\sigma_B\ge rT$, every allocation $a$ with $\|a/\sigma_A-e_{k^*}\|_1\ge\tau$ is strictly worse for $A$ than putting all its seeds in $k^*$, whatever $B$ does. Hence in every equilibrium both parties put at least a share $1-\tau$ of their seeds in $k^*$.
\end{corollary}

As below the threshold (\cref{prop:small}), with few seeds the rival does not affect \emph{where} a party seeds, but the ranking changes. Below the threshold communities are ranked by the multiplier $\beta_k$, total expected reach; above it by the growth weight $\psi_k$. Unlike below the threshold, however, a party's payoff \emph{level} depends on the rival's budget at first order.

\subsection{Total reach and the planner}

\begin{proposition}[Total reach]\label{prop:Vtotal}
Uniformly over $N\ge 0$ with $\one^\top N=\varepsilon$,
\[
R(N)=\xi+\varpi^\top N+O(\varepsilon^2),
\]
and $R$ is real-analytic in $N$ on a one-sided neighbourhood of $0$.
\end{proposition}

\begin{corollary}[Parties and planner target different communities]\label{cor:rent}
Suppose $\varpi$ has a unique maximiser $k^P$. As $T\to0$, the planner's allocation concentrates on $k^P$, while equilibrium allocations concentrate on $k^*=\arg\max_k\psi_k$ (\cref{cor:viralseed}, under its budget condition). If $k^P\ne k^*$, the efficiency loss is
\[
R(N^P)-R(N^E)=T\,(\varpi_{k^P}-\varpi_{k^*})+o(T).
\]
\end{corollary}

The giant is reached whatever the allocation, so the planner cares only about the periphery, the people reached by cascades that die out. The parties fight over how the giant is split, which is a pure transfer between them. Viral competition is thus a rent-seeking contest. The distortion is cruder than below the threshold: the parties target a \emph{different} community from the planner, not merely too much of the same one. In the viral cases of the parameter sweep of \cref{sec:numerics}, the rankings by $\psi$ and by $\varpi$ disagree in 48 of 52 cases.

\subsection{Beyond first order}\label{sec:viralbeyond}

\Cref{thm:V} describes territory \emph{values} for small budgets. Equilibrium analysis also needs their first and second derivatives, which do not follow from convergence of values. \citet{Karmakar_2026B} obtains them. It represents territories through random protection sets (\cref{lem:protect}), extends them analytically to complex and slightly negative seed densities, and uses a normal-families argument to show that the lottery approximation holds in $C^2$, uniformly over allocations, including those that leave a community unseeded. We state the consequences used in this paper.

\begin{proposition}[Small budgets above the threshold: the exact game; \citealp{Karmakar_2026B}]\label{cor:Vexact}
Assume $\rho>1$ and $M$ primitive. Let $K=2$, $\psi_0>\psi_1$, $X=\psi^\top a$ and $Y=\psi^\top b$. For all sufficiently small total budgets, at every profile:
\begin{enumerate}[label=(\roman*)]
\item $v_0>v_1$; the law of demand $\Lambda'<0$ holds; and own-crowding holds strictly: $v_0$ strictly decreases when seeds move from community 1 into community 0;
\item for any fixed $\tau>0$, a party with $X\ge(1+\tau)Y$ (the favourite) sees strategic complements, and one with $Y\ge(1+\tau)X$ (the underdog) sees strategic substitutes;
\item if $\sigma_A,\sigma_B\ge r_1T$ for a fixed $r_1>0$, each party's payoff is strictly concave in its own allocation, and a pure equilibrium exists.
\end{enumerate}
\end{proposition}

In the lottery game $u_A=\xi X/(X+Y)$ the cross-partial along a common reallocation has the sign of $X-Y$, which is \citeauthor{Dixit_1987}'s (\citeyear{Dixit_1987}) favourite/underdog result with seeds weighted by growth; part (ii) says that the exact game inherits it for small budgets. With unequal budgets this pins down the curvature at equilibrium: both parties put almost all their seeds in $k^*$ (\cref{cor:viralseed}), so the larger party is the favourite, with complements, and the smaller party the underdog, with substitutes.

At moderate budgets the exact game is not close to the lottery, and \citet{Karmakar_2026B} studies it numerically on 480 two-community cases. There a party's payoff is concave in its own allocation and the equilibrium is unique in every case; the larger party is the favourite and moves toward the planner's community first, while the smaller party concentrates in $k^*$; both over-target $k^*$ relative to the planner; and unequal budgets reduce rent-seeking. These are numerical findings. The strategic-substitute ``failures'' in the viral cases of the sweep of \cref{sec:numerics} occur against rivals who put everything in one community, profiles at which one party is clearly the favourite; at every interior symmetric equilibrium of that grid, choices are substitutes, by \cref{lem:symR,thm:Rconcave}.

\subsection{Total reach is concave in both regimes}\label{sec:Rconcave}

\begin{lemma}[Symmetric profiles]\label{lem:symR}
At a profile with $a=b=N/2$ and a common reallocation $z\in\Zs$,
\[
\frac{\partial^2u_A(a+tz,b+sz)}{\partial t\,\partial s}=\tfrac12\,z^\top\nabla^2R(N)\,z .
\]
\end{lemma}

\begin{proof}[Proof of \cref{lem:symR}]
By \cref{lem:decomp}, $u_A=a^\top v(N)$. Differentiating, $\partial_tu_A=z^\top v+a^\top Dv\,z$ and $\partial_s\partial_tu_A=z^\top Dv\,z+a^\top D^2v[z,z]$. Since $R=N^\top v$, $z^\top\nabla^2R\,z=2z^\top Dv\,z+N^\top D^2v[z,z]$. Put $a=N/2$.
\end{proof}

So at a symmetric profile, choices are strategic substitutes along $z$ if and only if total reach is strictly concave along $z$. Below the threshold this is the condition $\Gamma>0$ of \cref{sec:local}. Concavity of total reach is not automatic, but it has an exact characterisation in every regime and at every seed density.

\begin{lemma}[Curvature of total reach]\label{lem:Rcurv}
Let $N\ge0$ with $N\ne0$ and $q<\one$, let $\pi=\pi(q)$, and let $\hat w=w\circ(\one-\pi)$, $\hat M=M\diag(\one-\pi)=pC\hat W$, $\hat\beta=(I-\hat M)^{-1}\one$ and $\hat\mu=\hat w\circ\hat\beta$. For every $z\in\R^K$, with $\eta=W^{-1}z/(\one-q)$,
\[
z^\top\nabla^2R(N)\,z=-\Bigl(\bigl\|(I-\hat M)^{-1}\eta\bigr\|_{\hat\mu}^2-\|\eta\|_{\hat\mu}^2\Bigr),\qquad \|x\|_{\hat\mu}^2=\textstyle\sum_k\hat\mu_kx_k^2 .
\]
Equivalently, with $\hat H=p\hat W^{1/2}C\hat W^{1/2}$ and $\hat D=\diag(\hat\beta)$, $R$ is concave at $N$ if and only if $\|I-\hat D^{1/2}\hat H\hat D^{-1/2}\|_2\le1$.
\end{lemma}

The right-hand side counts ordered pairs of distinct people in a seed-free cluster, weighted by $\eta$. A cluster with no seed is again a subcritical block-model tree, with the same $C$ but weights $w\circ(\one-\pi)$; this is why the same formula covers both regimes. Below the threshold, as $q\to0$, it reduces to the pair form behind \cref{thm:concave2}.

\begin{theorem}[Total reach is concave]\label{thm:Rconcave}
Let $K=2$ and $c_{01}\le\min(c_{00},c_{11})$, so that each community links at least as densely within itself as across. Then, below or above the threshold and at every seed allocation $N\ne0$ with $q<\one$, $R$ is concave in $N$, strictly unless $c_{00}=c_{11}=c_{01}$. Hence choices are strategic substitutes at every symmetric profile, at any budget, and the planner's problem has a unique solution.
\end{theorem}

Below the threshold and with few seeds, the weaker condition $c_{00}+c_{11}\ge2c_{01}$ of \cref{thm:concave2} suffices. At larger densities, and above the threshold, it does not: among random networks satisfying it, total reach fails to be concave along reallocations in about 5\% of viral cases, almost all with $\det C\le0$. The condition of \cref{thm:Rconcave} holds in every village. In 200{,}000 stress tests (half viral, a third exactly on the boundary $c_{01}=\min(c_{00},c_{11})$, extreme community sizes and densities) the curvature was never positive. With three communities, the analogous condition ($c_{kl}\le c_{kk}$ for all $k,l$, with $C$ positive definite) gave a positive semidefinite pair form in 961 of 962 random cases; a proof for $K\ge3$ is open.

%% file: s7b_share.tex
\section{A vote-share objective}\label{sec:share}

Parties in elections may care about their share of those reached rather than about the number reached. Let
\[
\pi_A(a,b)=\frac{u_A(a,b)}{u_A(a,b)+u_B(a,b)}=\frac{a^\top v(N)}{N^\top v(N)},\qquad \pi_B=1-\pi_A,
\]
where the second form is \cref{lem:decomp}. The game is constant-sum, so there is no planner comparison inside it. We still compare its equilibrium with the joint-reach benchmark of \cref{sec:model}, as a positive statement about where seeds go. This section asks which predictions of the reach objective survive. The target community survives. Over-targeting survives and is stronger. The difference between small and large parties disappears.

\paragraph{Territories are the price.} For any $K$, either regime and any profile with $R=N^\top v>0$,
\begin{equation}\label{eq:sharegrad}
R\,\frac{\partial\pi_A}{\partial a_k}=(1-\pi_A)\frac{\partial u_A}{\partial a_k}-\pi_A\frac{\partial u_B}{\partial a_k}=(1-\pi_A)\,v_k+\sum_j\bigl(a_j-\pi_AN_j\bigr)\,\frac{\partial v_j}{\partial N_k}.
\end{equation}
A share-maximiser counts the territory its seeds take from the rival as a gain, so it weighs the crowding it imposes on the rival against the crowding it imposes on itself. At a \emph{proportional} profile, where both parties use the same shares ($a/\sigma_A=b/\sigma_B$), $\pi_A=\sigma_A/T$ and $a_j-\pi_AN_j=0$ for every $j$. All crowding terms then vanish, and each party ranks communities by territory alone. So a proportional profile with total seeding $N$ satisfies both parties' first-order conditions on their simplices if and only if
\begin{equation}\label{eq:wardrop}
v_k(N)=\max_jv_j(N)\quad\text{for every }k\text{ with }N_k>0 ,
\end{equation}
that is, if territories are equalised across the communities that are seeded. Compare the reach objective, under which a party internalises the crowding of its own seeds, and the planner, who internalises all crowding.

\begin{proposition}[Vote share]\label{prop:share}
\begin{enumerate}[label=(\roman*)]
\item \emph{Small budgets.} Fix $r\in(0,\tfrac12]$ and let $\sigma_A,\sigma_B\ge rT$. If $\rho<1$ and $\beta$ has a unique maximiser $k^*$, or if $\rho>1$ and $k^*$ is the unique maximiser of $\psi$, then for every $\tau>0$ there is $T_0>0$ such that for $T\le T_0$ every allocation $a$ with $\|a/\sigma_A-e_{k^*}\|_1\ge\tau$ gives $A$ a strictly lower share than putting all its seeds in $k^*$, whatever $B$ does.
\item \emph{Near ties.} Under the conditions of \cref{thm:near}, the share game has, for all small $\sigma$, exactly one equilibrium. Its rescaled allocations converge to the unique equilibrium of the quadratic game with payoffs $b_B\bar u_A-b_A\bar u_B$ for $A$ and $b_A\bar u_B-b_B\bar u_A$ for $B$, where $\bar u$ are the local-game payoffs of \cref{thm:near}(i) with symmetric crowding $\Gh^*$. If that equilibrium is interior, then:
 \begin{enumerate}[label=(\alph*)]
 \item both parties use the same shares, $\hat a/b_A=\hat b/b_B$, whatever their budgets;
 \item $\hat N^S-\hat N^P=\tfrac12\,(\Gh^*)_\Zs^{-1}\Proj\hat\beta$, three times the over-targeting of the reach game (\cref{cor:K}), and the territories of seeded communities are equal at the limit (the near-tie form of \eqref{eq:wardrop});
 \item along a common direction $z\in\Zs$, the smaller party's choices are strategic substitutes and the larger party's are complements; with equal budgets the parties' choices do not interact.
 \end{enumerate}
\end{enumerate}
\end{proposition}

So the share objective keeps the reach objective's target, makes over-targeting three times as large near ties, and removes the comparative static on budget size. Both parties seed in the same proportions, because a share-maximiser values the territory its seeds take from the rival as much as the territory it keeps for itself. The prediction that small parties concentrate (\cref{thm:K,thm:exact2}) is therefore specific to objectives that value reach, such as campaigns for turnout, membership or sales. The same holds above the threshold: under the share objective the common-pot contest of \citet{Karmakar_2026B} is exactly the lottery $X/(X+Y)$, which has the strictly dominant strategy $k^*$ at every budget, so the budget-driven differentiation found there for reach-maximising parties disappears with it.

We checked \cref{prop:share}(ii) on the exact formula, with the shape of the composite village and $c_{00}$ moved toward the tie at the rate $\sigma$, and budgets in ratio 1:3. As $\sigma$ halves from 0.02 to 0.0025, the two parties' shares in community 0 under the share objective agree to within 0.001, while under the reach objective they differ by 0.09--0.10. The ratio of over-targeting under the two objectives, $(z^S-z^P)/(z^E-z^P)$, rises from 2.52 to 2.93, toward the limit 3.

%% file: s7_villages.tex
\section{Indian village networks: how accurate is the block-level formula?}\label{sec:villages}

\subsection{Data}
We use the microfinance village networks of \citet{Banerjee_2013} and the individual survey files of \citet{Jackson_2012}, from 75 villages in Karnataka, India. A tie between two surveyed adults is the union of twelve relations: lending or borrowing money, kerosene or rice; giving or seeking advice; medical help; kinship; friendship; temple company; and visits in both directions. Caste is recorded as Scheduled Caste (SC), Scheduled Tribe (ST), Other Backward Class (OBC) or General. Our main split is SC/ST against OBC/General; we drop six villages with fewer than five SC/ST respondents, leaving 69. For each village we estimate $w$ and the link densities within and between the two blocs, and set $c_{kl}=n\times$ (estimated density); $p$ is varied over a grid.

\begin{table}[t]
\centering\small
\caption{Two-community parameters of 69 Karnataka villages (surveyed adults)}\label{tab:villages}
\begin{tabular}{lcc}
\toprule
Quantity & Median & Interquartile range\\
\midrule
Surveyed adults $n$ & 217 & 181--269\\
SC/ST share $w_0$ & 0.31 & 0.24--0.41\\
Link density within SC/ST & 0.082 & 0.064--0.107\\
Link density within OBC/General & 0.049 & 0.036--0.065\\
Link density between blocs & 0.011 & 0.007--0.017\\
Share of ties within a bloc & 0.87 & 0.82--0.90\\
\bottomrule
\end{tabular}
\end{table}

\Cref{tab:villages} summarises the estimates. SC/ST are the minority in 88\% of villages and the denser bloc in 84\%. The cross density is below both within-bloc densities in every village, so condition \eqref{eq:assort} holds everywhere, and $\Gamma>0$ in all 196 non-viral village--$p$ cases. The typical village thus has a cohesive minority. Below we also use a \emph{composite village}, built from the median densities of \cref{tab:villages}, the median $n$ and the mean SC/ST share 0.34. It is a convenient illustration, but it is not the median of anything: its two blocs are closer to balanced than in most individual villages.

\subsection{Findings}

\paragraph{Multipliers are close but not tied.} In the composite village at $p=0.08$ ($\rho=0.62$), the multipliers are 2.59 for SC/ST and 2.66 for OBC/General: the higher density of the minority is offset by its smaller size. Individual villages are less balanced. Across villages the median gap between the two multipliers at $p=0.08$ is 13.9\% of their average, about the same as the gap between the blocs' mean degrees (13.5\%). So the composite village is close to the near-tie regime of \cref{thm:near}, but most individual villages are in the moderate-gap range where the exact game of \cref{sec:exact2} is the relevant description, and where our predictions are numerical.

\begin{figure}[t]
\centering
\includegraphics[width=0.6\textwidth]{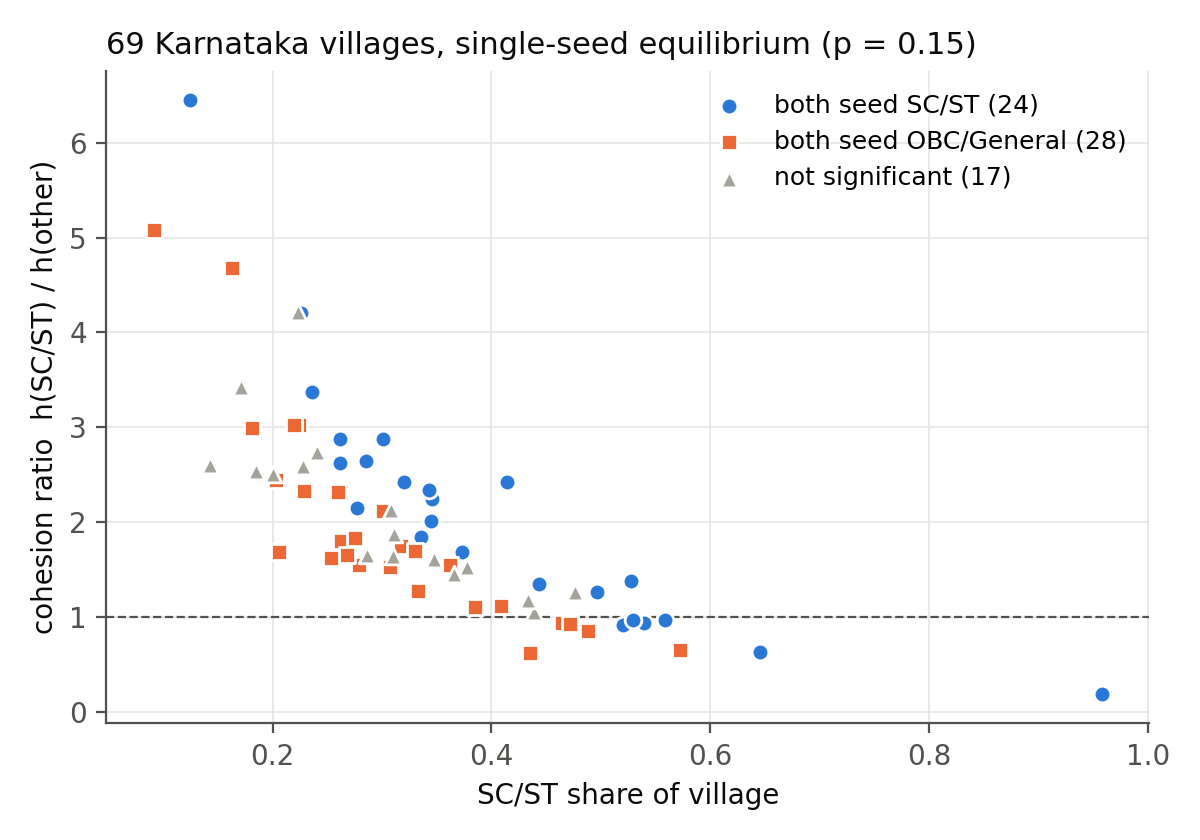}
\caption{Single-seed equilibria on the 69 real village graphs at $p=0.15$, by SC/ST share and cohesion ratio. ``Not significant'': the two communities are not distinguishable at two standard errors.}\label{fig:map}
\end{figure}

\paragraph{One seed each: no strategic content.} With one seed per party and multi-step spread simulated on the real graphs (4{,}000 runs per profile), the equilibrium is ``both seed the community whose members have more contacts'' in 92--98\% of the statistically clear cases, and the rival's choice moves a party's incentive by at most about 6\% of its payoff (\cref{fig:map}). No village has an equilibrium in which the parties seed different communities. This is \cref{prop:small} on real networks.

\begin{figure}[t]
\centering
\includegraphics[width=0.85\textwidth]{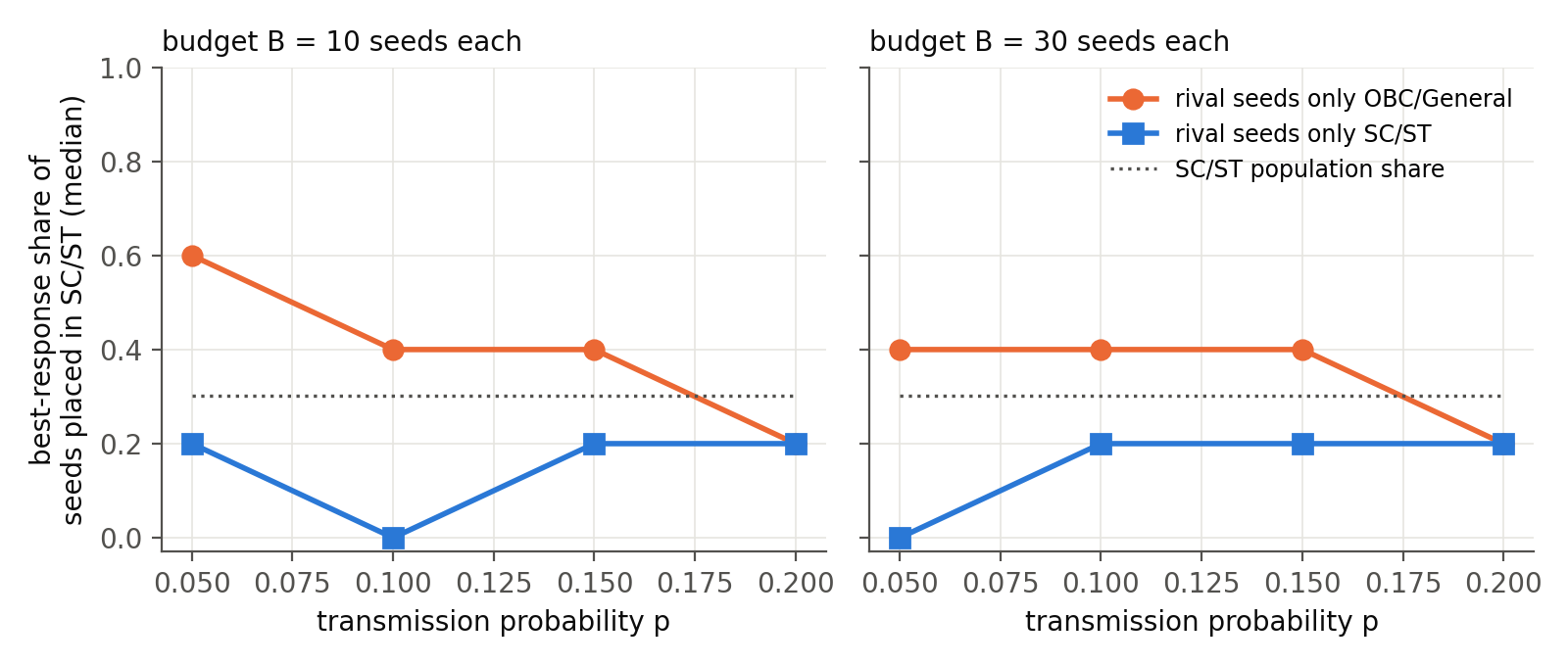}
\caption{Median best-response share of seeds placed in SC/ST on 23 real village graphs, against a rival that seeds only OBC/General or only SC/ST.}\label{fig:budgetsim}
\end{figure}

\paragraph{Budgets: strategic substitutes on real graphs.} With 10 or 30 seeds per party in 23 villages, best responses on the real graphs fall as the rival moves seeds into SC/ST (\cref{fig:budgetsim}). A party facing a rival that seeds only OBC/General puts a median 20--60\% of its seeds in SC/ST; facing a rival that seeds only SC/ST, 0--20\%. The interaction is strongest at low $p$. The simulations follow the model: the per-informer tie rule, and disjoint seed sets drawn uniformly within each bloc. Each party chooses its number of SC/ST seeds on a grid of step $B/5$, and each profile is averaged over 1{,}000 runs with common random numbers across profiles. In some small villages a profile asks for more seeds than a bloc has members; then every member is seeded and the seeds are split in proportion. This affects a best response in 4 of 92 village--$p$ cases with $B=10$ and 36 of 92 with $B=30$; dropping those cases changes the theory's match rates below by at most one point. An earlier run with the party-level 50/50 tie rule and independently drawn (possibly overlapping) seed sets gives the same best response in 58\% of cases and one within a grid step in 93--95\%.

\paragraph{The theory predicts the simulated best responses.} Using only each village's fitted two-community parameters, the exact large-network game predicts the simulated best response on the real graphs, against a rival that seeds only one bloc, at exactly the same grid point in 70\% of cases with $B=10$ and 80\% with $B=30$ (village-bootstrap standard errors about 3.5 points), and within one grid step in 99--100\%. On a six-point grid the within-one-step rate is a weak test, so we compare exact-match rates with simple benchmarks: seeding in proportion to bloc size matches in 35--52\% of cases, the best pair of constant shares chosen in-sample in 33--36\%, and a uniformly random grid point in 17\%. The theory's symmetric equilibrium, which ignores where the rival actually seeds, matches in 53--55\%, so the rival's allocation matters for the prediction. On simulations from the fitted SBM itself the exact-match rate is 79--88\%, so part of the remaining gap on real graphs is network structure that the SBM misses, such as clustering and degree heterogeneity. The theory gets the direction of the strategic effect right in 88--92\% of cases. This is an approximation test: it asks how well a two-parameter-block summary of a village predicts behaviour on the real graph against rivals who seed only one bloc. It does not compare the model with alternative behavioural models, and it does not test the model against observed seeding.

\paragraph{All rival strategies, and the cost of mistakes.} The simulations record the full $6\times6$ payoff table of each village, so the prediction can be checked against every rival allocation, not only the two extremes. Against the four interior rival allocations, the theory picks the simulated best response exactly in 75\% (below the threshold) and 72\% (viral) of cases with $B=10$, and in 88\% and 81\% with $B=30$; within one grid step it is right in 97--100\%. Exact-match rates overstate the cost of a mismatch, because neighbouring grid points are often near-ties. We therefore also report the \emph{regret} of the predicted best response: the simulated payoff lost by playing it instead of the simulated best response, as a share of the best payoff. Over all rival allocations, the mean regret is 0.19--0.25\% with $B=10$ and 0.03--0.06\% with $B=30$, and the 90th percentile is below 1.2\%. For comparison, seeding in proportion to bloc size loses 1.1--1.9\% with $B=10$ and 0.2--0.8\% with $B=30$, and a uniformly random grid point loses 4--7\%. The regret is measured against the best of six noisy simulated payoffs, so it is biased upward by Monte Carlo noise.

\paragraph{Targeting individuals.} The comparisons so far restrict both parties to block-level play. To measure what block-level information costs, we let party $A$ target individuals, against a rival $B$ that seeds uniformly within blocs at the theory's equilibrium share. The simulations use the same rules on the same 23 villages, with $p\in\{0.05,0.1,0.15,0.2\}$, 2{,}000 runs per profile and common random numbers. Placing its $B$ seeds on the villagers with the most contacts raises $A$'s reach over the theory's block-level best response by a median of 31--33\% with $B=10$ and 10--12\% with $B=30$, in both regimes, and lowers the rival's reach by 13--35\%. The gain is significant at two standard errors in at least 96\% of cases. Seeding by eigenvector centrality does much worse, and it loses to block-level seeding with $B=30$ in most villages, because the most central people are neighbours and crowd each other. So block-level information is far from sufficient when individual targeting is possible: degree information is worth much more than the gap between good and bad block-level allocations. The block-level allocation still has value for an individual targeter. With $B=30$, a party that splits its seeds across blocs as the theory recommends and then picks the best-connected people within each bloc does better than one that picks the best-connected people overall (significantly better in 37 of 92 cases, worse in 12; mean gain 1.3\%). With $B=10$ the two strategies are equivalent. The game with individual targeting is a natural extension (\cref{sec:discussion}).

\paragraph{Approach to the limit.} The village networks are far from $n\to\infty$, so the agreement above is a finding about the formula's accuracy at village scale. To see how it approaches the limit, we scaled each fitted two-bloc SBM up by factors 1, 4 and 16 (median $n$ = 220, 880 and 3{,}520), keeping expected degrees and seed densities fixed, and simulated the full $6\times6$ payoff table under the same rules (1{,}000, 400 and 200 runs per profile; 144 village--$p$--budget cases in which every profile is feasible). The systematic error of the exact formula is its median bias in a party's payoff, across the 70 non-viral and 74 viral cases (bootstrap standard errors of the median in parentheses):
\begin{itemize}
\item below the threshold, $-0.56\%$ $(0.13)$ at village size, $-0.07\%$ $(0.07)$ at four times and $0.01\%$ $(0.04)$ at sixteen times;
\item above it, $-1.29\%$ $(0.27)$, $-0.26\%$ $(0.06)$ and $-0.09\%$ $(0.04)$.
\end{itemize}
The bias falls at least as fast as $1/n$ until it is no longer distinguishable from Monte Carlo noise; with three sizes and these standard errors the rate itself is not identified. The formula slightly overstates payoffs in small networks, more so in the viral regime, where no rate is proved. The median absolute error falls from 0.65\% to 0.25\% below the threshold and from 1.35\% to 0.37\% above it; at the largest size it is below the median Monte Carlo standard error of a single payoff (0.37\% and 0.44\%). Best responses match the theory's on the same grid in 78--81\% of rival strategies at village size and 82--87\% at the largest size. Below the threshold the rate stays flat, because neighbouring grid points are near-ties that Monte Carlo noise can reorder; above it the rate rises from 78\% to 87\%.

\begin{figure}[t]
\centering
\includegraphics[width=\textwidth]{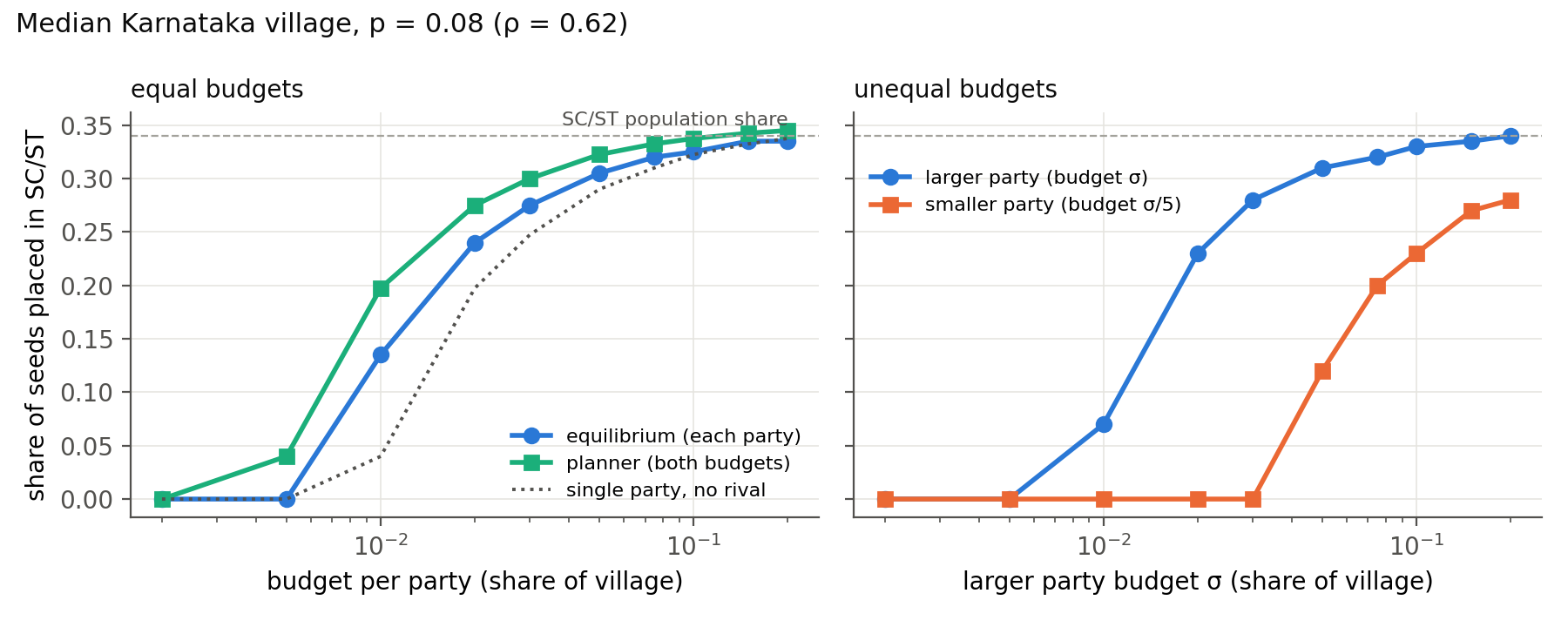}
\caption{Exact large-network equilibrium in the composite village ($w_0=0.34$, $c_{00}=17.8$, $c_{11}=10.6$, $c_{01}=2.4$, $p=0.08$, $\rho=0.62$). Left: equal budgets; equilibrium, planner with both budgets, and a single party with no rival. Right: the larger party has budget $\sigma$ and the smaller party $\sigma/5$.}\label{fig:median}
\end{figure}

\paragraph{The composite village.} \Cref{fig:median} shows the exact equilibrium of the composite village as budgets grow. Below a budget of about 0.5\% of the village per party, both parties put every seed in OBC/General, the higher-multiplier bloc. As budgets grow, crowding pushes seeds toward the SC/ST bloc, and allocations approach population shares. The equilibrium lies between the planner's allocation and that of a single party with no rival. With unequal budgets, the smaller party stays out of SC/ST much longer than the larger party, which diversifies first. So over a range of budgets competition leads both parties to under-target the cohesive SC/ST minority relative to the planner: the over-targeted bloc is OBC/General, and the minority is reached later and less. The reason is mechanical, not a preference: in this village the larger bloc has the slightly higher multiplier.

\paragraph{Three and four caste groups.} Splitting the villages into three groups (SC/ST, OBC, General) gives 118 non-viral village--$p$ cases with $p\in\{0.05,0.08,0.12\}$; splitting into four (SC, ST, OBC, General) gives 58. In every case $C$ is positive definite and the local game is concave. Condition \eqref{eq:condH}, and hence a proof of concavity, covers 90 of the 118 three-group cases and 28 of the 58 four-group cases. So the failures of concavity in \cref{rem:K3} do not arise on these real caste structures.

\subsection{Above the threshold}\label{sec:villagesviral}

\paragraph{Villages are viral at moderate $p$, and often in each bloc separately.} The fitted two-bloc SBM reaches the epidemic threshold at $p_c=1/\rho(CW)$, with median 0.128 (interquartile range 0.117--0.137). So $p=0.15$ is viral in 62 of 69 villages and $p=0.2$ in all of them. The second eigenvalue passes 1 at a median $p$ of 0.195, and $\lambda_2>1$ in 37 of 69 villages at $p=0.2$ and 63 at $p=0.3$. With three caste groups the counts are 26 and 40 of 45; with four, 17 and 20 of 24. Caste blocs are cohesive enough to sustain a cascade on their own. This is the case of \cref{sec:viral} in which the next-order expansion fails, so we use the exact formula throughout.

\paragraph{Viral spread breaks the near-tie.} The growth weights $\psi$ do not depend on $p$. In every two-bloc village the top bloc by $\psi$ is the one with the higher mean degree, and it coincides with the top bloc by multiplier just below the threshold (69 of 69): the parties' target is continuous across the threshold. But the gap is much wider. Across villages the median ratio of the two growth weights is 1.41 (interquartile range 1.18--1.97), against a median multiplier gap of 13.9\% at $p=0.08$. (The composite village is again more balanced: its growth-weight ratio is 1.075, against a multiplier gap of 3\%. The median of the ratios across villages is not the ratio in the village built from median densities.) A planner, by contrast, would target the other bloc: the top blocs by $\psi$ and by the periphery $\varpi$ differ in 68 of 69 villages at $p=0.2$ and in all at $p=0.3$. These are the conditions of \cref{cor:rent}.

\paragraph{The exact game at village seed densities.} We computed the exact two-bloc equilibrium for every viral village at $p\in\{0.15,0.2,0.3\}$ with 10 or 30 seeds per party, and with 30 against 10: 600 cases, in which 9--28\% of surveyed adults are seeds. At these densities \cref{cor:viralseed} is not literally true---both parties put all their seeds in the top bloc $k^*$ in only 1--19\% of cases---but its direction is. The median equilibrium share of seeds in $k^*$ is 0.60--0.76, against a median population share of 0.56 and a median planner share of 0--0.46. Both parties seed $k^*$ above its population share in at least 98.5\% of cases, the planner in 0.5\%, and both parties seed it at least as heavily as the planner in all 600. Because most of the village is reached anyway at these densities, the efficiency loss is small: median 0.36\%, 90th percentile 1.6\%, maximum 10\%. With 30 seeds against 10, the larger party puts a smaller share of its seeds in $k^*$ than the smaller party in 185 of 200 cases and the same share in the rest, as the common-pot analysis of \citet{Karmakar_2026B} predicts.

\paragraph{Theory against simulation.} In the budget simulations on the real graphs, 47 village--$p$ cases per budget are viral. There the exact formula matches the simulated best response exactly in 67--77\% of cases, against 72--84\% below the threshold, and within one grid step in all of them. It predicts the direction of the strategic effect less well (77--85\%, against 100\% below the threshold). The simulated strategic effect is itself weaker above the threshold: best responses are weak substitutes---the best response to an all-SC/ST rival puts no more seeds in SC/ST than the best response to an all-OBC/General rival---in 81--85\% of viral cases, against all cases below it.

\subsection{Caveats}
About 46\% of households were surveyed, so ties involving unsurveyed people are missing. If surveyed households are a uniform sample, the surveyed network is an induced subgraph of the village network. For an SBM this leaves link probabilities unchanged but divides every $c_{kl}$, and hence $M=pCW$, by the sampling rate $s\approx0.46$. Results depend on $p$ and $C$ only through $M$ (\cref{rem:p}), so the full village behaves like our fitted network at transmission probability $p/s$. Every finding stated as a function of $p$ therefore holds for the full village with $p$ multiplied by about 0.46: the median threshold moves from 0.128 to about 0.06, and $\lambda_2$ passes 1 at a median $p$ of about 0.09 instead of 0.195. Findings that depend on $M$ only up to scale are unaffected: the Perron and second eigenvectors and the ranking of blocs by growth weight; so is the comparison of the multipliers at a given $\rho$. The scale of $p$ is not directly interpretable in any case, so we vary it over a grid. We do not estimate $p$, and nothing is fitted to outcome data; whether a given village is viral is therefore not identified, and we report both regimes. Sampling that is correlated with caste or degree would bias the fitted $w$ and $C$ in ways this rescaling does not correct. Seeds are uniformly random within a community, which is the block-information assumption. Parties that can target well-connected individuals face a different problem, and they gain substantially (\cref{sec:villages}, ``Targeting individuals''); we do not solve the game in which both parties target individuals. Village networks are small ($n\approx 200$) and clustered, with 20--60 seeds, while \cref{thm:L} is a large-network limit (with an $O(1/n)$ rate only below the threshold). The agreement reported here is therefore an empirical finding about the formula's accuracy at village scale, not a consequence of the limit theorems.

%% file: s8_discussion.tex
\section{Discussion and conclusion}\label{sec:discussion}

\paragraph{Why competition is a matter of density.} A seed's value is its territory. When seeds are few, territories do not overlap and the rival does not matter (\cref{prop:small}): competition between campaigns with a handful of seeds each is, to first order, two separate planning problems. Competition appears when budgets are a positive share of the population, and it acts through one channel, crowding, which is strongest near the epidemic threshold, where cascades are long.

\paragraph{Over-targeting and size.} Each rival internalises the crowding its seeds impose on its own seeds but not on the rival's. Like Cournot firms that over-produce relative to a monopolist, rivals over-seed the communities where a seed is most valuable, relative to a single campaign that controls all seeds (\cref{thm:K,thm:exact2}); with two communities the wedge is exactly the territory a moved seed takes from the rival (\cref{eq:Rgain}). A large rival's marginal seed mostly crowds its own seeds, so it spreads out sooner, while a small rival's seeds face mostly the rival's seeds wherever they go. Differentiation thus comes from unequal budgets, not, as in opinion-dynamics models \citep{Grabisch_2018,Vohra_2025,LiTan_2026}, from differences in impact or agent biases. It depends on the objective: share-maximising rivals value the territory they take as much as the territory they keep, and use the same shares whatever their budgets (\cref{prop:share}).

\paragraph{Below and above the threshold.} Below the threshold competition is a second-order crowding effect: rivals target the right communities, but too heavily. Above it, competition is first-order and redistributive: rivals contest a giant component that a single campaign would reach anyway, so they target the fastest-growing community rather than the one whose failed cascades reach most people (\cref{cor:rent}).

\paragraph{Political reading.} If seeds are campaign workers or first contacts, the model predicts that competing parties devote more effort to the communities where a seed reaches most people than a single campaign would, and that smaller parties are more concentrated there when parties value reach. The community where a seed reaches most is not necessarily the cohesive one: in the villages it is often the larger bloc, so competition can leave a cohesive minority under-served (\cref{sec:villages}). The messages are homogeneous, so the model cannot produce parties that lean toward \emph{different} communities; that needs partisan bases or persuasion that differs by community. Testing these predictions needs data on how campaigns allocate workers or contacts across communities.

\paragraph{The value of network information.} \citet{Akbarpour_2025} show that for a single seeder with a bounded number of seeds in the viral regime, a few extra random seeds do as well as optimal seeding. Under competition, payoffs are seeds times territories and do not saturate in the number of seeds, so an uninformed rival that seeds at random needs a fixed proportion more seeds to match an informed one, not a fixed number more. In the villages that proportion is small at realistic budgets (a median of 1.3--1.5\% with 10 seeds), so community information is worth most when budgets are small. Individual information is worth more: targeting the best-connected individuals gains 10--33\% over block-level play (\cref{sec:villages}). Block-level allocation is the first stage of a campaign's problem, and the model describes that stage accurately.

\paragraph{Open problems and extensions.} (i) For two communities with strong cross links, the law of demand and own-crowding at moderate budgets are verified numerically but not proved (\cref{conj:lawdemand,conj:rowdom}); \cref{lem:TCpair} reduces them to the sign of a pair count over protection sets. For three or more communities away from ties, results for the exact game are numerical. (ii) The tie rule matters above the threshold, where we have no robustness result, and we have no rate of convergence in the network size there. (iii) The block model has Poisson degrees and no clustering; extending the territory formula to the configuration-model framework of \citet{Sadler_2025} would handle degree heterogeneity. (iv) The game is one-shot and simultaneous; the game in which both rivals target individuals within communities, and sequential seeding, are natural extensions.

\section*{Code and data}
All code used for the computations and simulations in this paper, together with a README describing how to reproduce every table and numerical statement, will be released in a public repository. The village networks are those of \citet{Banerjee_2013} and \citet{Jackson_2012}, distributed by the Harvard Dataverse under a guestbook; we do not redistribute them, and our code reads the original files. The derived block parameters for each village are included in the repository.

%% file: ec_proofs.tex
\section{Proofs for \cref{sec:territory}}\label{ec:sec:territory}

\subsection{Proof of \cref{thm:L}(a)}
Throughout, $G^p_n$ denotes the \emph{live-edge graph}: $G_n$ with each edge kept independently with probability $p$. It is itself an SBM with link probabilities $p\,c_{kl}/n$ (for $c_{kl}/n\le 1$).

\begin{lemma}[Live-edge reduction]\label{lem:liveedge}
Consider the following process on $G^p_n$: every seed holds its own identity at time 0; a person not yet holding an identity adopts at time $t$ if some live neighbour adopted at time $t-1$, and copies the identity of one such neighbour chosen uniformly at random. This process has the same law as the competing independent cascade with the per-informer rule (run on identities as in the proof of \cref{lem:decomp}). Consequently:
\begin{enumerate}[label=(\alph*)]
\item the adoption time of every person is $t(x)=\operatorname{dist}_{G^p_n}(x,S)$, where $S$ is the seed set;
\item the territory $T(s)$ of a seed $s$ lies inside its live component $\mathcal{C}(s)$ and is a function of $\mathcal{C}(s)$, the seeds in it and the tie coins in it.
\end{enumerate}
\end{lemma}

\begin{proof}
In the cascade, the edge $u$--$v$ is tried by $u$ only in the round after $u$ adopts, and the attempt matters only if $v$ has not yet adopted. If the attempt fails and $v$ adopts later, $v$'s own attempt along the same edge reaches an adopter and changes nothing. So each edge is used at most once in a way that matters, and its coin can be flipped in advance. Given the live edges, a person adopts in the first round in which a live neighbour adopted in the previous round, which gives (a) by induction on $t$, and the informers at that round are exactly those live neighbours, which gives the tie rule. Part (b) follows because identities travel only along live edges.
\end{proof}

By exchangeability within communities, $v^n_k(N)=\E|T(s)|$, where $s$ is a uniformly random member of community $k$ that is a seed, the other $N_k-1$ seeds of $k$ and the $N_l$ seeds of each $l\ne k$ are uniformly random among the remaining members, all independent of the graph.

Let $\T_k$ be the marked multi-type Poisson Galton--Watson tree: the root has type $k$ and is a seed; a vertex of type $t$ has $\text{Poisson}(M_{tl})$ children of type $l$, independently over $l$ and vertices; each non-root vertex of type $l$ is a seed with probability $q_l$, independently; every vertex carries an independent uniform tie coin. Run the process of \cref{lem:liveedge} on $\T_k$ (it is already a live-edge graph).

For a vertex $x$, let $D(x)$ be the distance from $x$ to the nearest seed among $x$ and its descendants ($D(x)=\infty$ if there is none). Then $D(x)=0$ if $x$ is a seed, and otherwise $D(x)=1+\min_c D(c)$ over the children $c$ of $x$.

\begin{lemma}[The root's message travels along geodesics]\label{lem:geo}
If the root holds $x$, then $t(x)=\operatorname{depth}(x)$ and the root holds every vertex on the path from the root to $x$.
\end{lemma}

\begin{proof}
Follow informers back from $x=x_m$ to $x_0=\text{root}$. Times drop by exactly one at each step, so $t(x)=m$ and the informer chain is a walk of length $m$. Since the root is a seed, $t(x)\le\operatorname{dist}(x,\text{root})=\operatorname{depth}(x)$, so $m\le\operatorname{depth}(x)$. A walk of length $\operatorname{depth}(x)$ from the root to $x$ on a tree is the geodesic, and every $x_i$ holds the root's identity.
\end{proof}

\begin{lemma}[Exact characterisation]\label{lem:path}
Let $u$ have depth $d$, with path $\text{root}=u_0,u_1,\dots,u_d=u$. The root holds $u$ if and only if, for every $j=1,\dots,d$, the event $F_j$ holds:
\begin{enumerate}[label=(\arabic*)]
\item $u_j$ is not a seed;
\item no child $c$ of $u_j$ off the path has $D(c)\le j-2$;
\item among the $1+J_j$ informers of $u_j$ at time $j$, the tie coin of $u_j$ picks $u_{j-1}$; here $J_j$ is the number of off-path children of $u_j$ with $D(c)=j-1$.
\end{enumerate}
\end{lemma}

\begin{proof}
\emph{Step 1: $F_{j+1},\dots,F_d$ imply $D(u_i)\ge i$ for every $i>j$.} Work downward. $u_d$ is not a seed and its children have $D\ge d-1$, so $D(u_d)\ge d$. If $D(u_{i+1})\ge i+1$, then $u_i$ is not a seed, its off-path children have $D\ge i-1$, and $D(u_{i+1})\ge i+1$, so $D(u_i)\ge i$. In particular $D(u_{j+1})\ge j+1$: the on-path child never informs $u_j$ before time $j+2$ and takes no part in the tie at $u_j$.

\emph{Step 2: if.} Induct on $j$, assuming the root holds $u_{j-1}$ with $t=j-1$. The neighbours of $u_j$ are its parent and its children. An off-path child $c$ adopts at time $D(c)$ whenever $D(c)<j+1$, since any route through $u_j$ is longer. By (2), nobody informs $u_j$ before time $j$. At time $j$ the informers are the parent and the $J_j$ off-path children with $D(c)=j-1$; the on-path child is excluded by Step 1. By (3), $u_j$ copies the root's identity.

\emph{Step 3: only if.} By \cref{lem:geo} the root holds $u_{j-1}$ at time $j-1$ and $u_j$ at time $j$. So $u_j$ is not a seed (a seed keeps its own identity), no informer arrives before time $j$, which is (2), and the coin picked the parent among the $1+J_j$ informers, which is (3); by Step 1, $J_j$ counts exactly the off-path children with $D=j-1$.
\end{proof}

\paragraph{Locality.} $F_j$ depends only on the mark and coin of $u_j$ and on the subtrees of its off-path children to depth $j-1$ below them. Hence whether the root holds a vertex at depth at most $d$ is determined by the marked ball of radius $2d$ around the root. The same is true on any graph whose ball of radius $2d$ around the seed is a tree, since every quantity involved is computed from paths of length at most $2d$.

\begin{lemma}\label{lem:treeexp}
$\E|T(\text{root})|$ on $\T_k$ equals $v_k(q)$ of \cref{def:v}, whenever the series converges.
\end{lemma}

\begin{proof}
\emph{The recursion.} For a vertex $x$ of type $l$, $\Prob(D(x)\le s)=\mathcal A_l(s)$. Indeed $\mathcal A_l(0)=q_l$, and for $s\ge 1$, $D(x)>s$ if and only if $x$ is not a seed and no child has $D\le s-1$. Children of type $r$ with $D\le s-1$ form a thinned Poisson process with mean $M_{lr}\mathcal A_r(s-1)$, so $1-\mathcal A_l(s)=(1-q_l)\exp(-\sum_rM_{lr}\mathcal A_r(s-1))$.

\emph{Many-to-one.} Applying the Mecke equation $\E\sum_{x\in\Pi}h(x,\Pi\setminus\{x\})=\int\E\,h(x,\Pi)\,\mu(dx)$ for a Poisson process $\Pi$ with intensity $\mu$ \citep[Theorem 4.1]{Last_2017} generation by generation,
\[
\E\sum_{|u|=d}\prod_{j=1}^d f_j(u_j)=\sum_{t_1,\dots,t_d}\prod_{j=1}^dM_{t_{j-1}t_j}\prod_{j=1}^d\E f_j,
\]
where $t_0=k$, $u_j$ has type $t_j$, and in the $j$-th factor the off-path children of $u_j$ are again $\text{Poisson}(M_{t_j\cdot})$ with independent subtrees, independent across $j$.

\emph{One path vertex.} For $u_j$ of type $t$, thinning splits its off-path children into independent Poisson counts: those with $D\le j-2$ have mean $a_t(j)=(MA(j-2))_t$, and those with $D=j-1$ have mean $\lambda_t=(M(\mathcal A(j-1)-\mathcal A(j-2)))_t$. With $J\sim\text{Poisson}(\lambda_t)$,
\[
\Prob(F_j)=(1-q_t)\,e^{-a_t(j)}\,\E\Bigl[\frac{1}{1+J}\Bigr]=(1-q_t)\,e^{-a_t(j)}\,\frac{1-e^{-\lambda_t}}{\lambda_t}=g_t(j).
\]
\emph{Summing.} By \cref{lem:path} and independence across $j$, $\Prob(\text{root holds }u)=\prod_j g_{t_j}(j)$ for each path; summing over paths of each depth gives $\E|T(\text{root})|=1+\sum_{d\ge1}e_k^\top(MG_1)\cdots(MG_d)\one$.
\end{proof}

\begin{lemma}[Local coupling]\label{lem:coupling}
For every $R$ and $L$ there is a coupling of $(G^p_n,\text{seeds},\text{coins})$ rooted at $s$ with $(\T_k,\text{coins})$, $q=N/n_\cdot$, such that $\Prob\bigl(\text{the two marked balls of radius }R\text{ differ},\ |B_R(\T_k)|\le L\bigr)\le C(R,L,M,w)/n$, uniformly in $N$.
\end{lemma}

\begin{proof}
Explore $G^p_n$ breadth-first from $s$ to depth $R$. When a type-$t$ vertex is explored with $e_l$ type-$l$ vertices already seen: new type-$l$ neighbours are $\text{Binomial}(n_l-e_l,pc_{tl}/n)$, whose total-variation distance from $\text{Poisson}(M_{tl})$ is at most $n_l(pc_{tl}/n)^2+|(n_l-e_l)pc_{tl}/n-M_{tl}|=O((e_l+1)/n)$ by Le Cam's inequality; edges to vertices already seen have probability at most $L\max_{t,l}pc_{tl}/n$; seed marks are drawn without replacement, and the probability that the next type-$l$ vertex is a seed differs from $q_l$ by at most $L/(n_l-L)$ whatever $N$ is; tie coins are coupled identically. Summing over at most $L$ explored vertices gives the bound.
\end{proof}

\begin{lemma}[Uniform integrability]\label{lem:UI}
If $\rho<1$, $\sup_{n,N}\E|T(s)|^2<\infty$.
\end{lemma}

\begin{proof}
A Bernoulli($\pi$) variable is stochastically dominated by Poisson($-\log(1-\pi)$), so the exploration of $\mathcal{C}(s)$ is dominated, for $n\ge n_0$, by a Galton--Watson tree with $\text{Poisson}(\bar M)$ offspring, where $\bar M\ge M$ is positive with $\rho(\bar M)<1$. Hence $|T(s)|\le|\mathcal{C}(s)|\le_{\text{st}}Z$, its total progeny, whatever the seeds are. Let $h>0$ be the right Perron vector of $\bar M$, $\bar\rho=\rho(\bar M)$, and $X_d=h^\top Z_d$ the weighted size of generation $d$. Then $\E[X_{d+1}\mid\mathcal{F}_d]=\bar\rho X_d$ and, by Poisson variances, $\operatorname{Var}(X_{d+1}\mid\mathcal{F}_d)\le cX_d$. So $\E X_{d+1}^2\le\bar\rho^2\E X_d^2+c\bar\rho^d$, which gives $\E X_d^2\le\bar\rho^{2d}X_0^2+c\sum_{i<d}\bar\rho^{2(d-1-i)}\bar\rho^{i}=O(\bar\rho^{d})$, and by Minkowski $\|Z\|_2\le(\min h)^{-1}\sum_d\|X_d\|_2<\infty$.
\end{proof}

\begin{proof}[Proof of \cref{thm:L}(a)]
Convergence of the series and continuity: each term is at most $e_k^\top M^d\one$, which is summable, and each term is continuous in $q$.

Fix $R$ and $L$, and let the \emph{bad} event be the union of: the coupling of \cref{lem:coupling} fails on $B_R$; $|B_R(\T_k)|>L$; $\T_k$ reaches depth $R$. Off the bad event, the exploration of $G^p_n$ finds nothing at depth $R$, so $\mathcal{C}(s)=B_{R-1}(s)$ is identical, with marks and coins, to the finite tree $\T_k$, and by \cref{lem:liveedge}(b) the territories coincide. Write $X=|T(s)|$ and $Y$ for the tree territory. Each is stochastically dominated by the $Z$ of \cref{lem:UI} (the two need not be dominated by the same copy), and $x\mapsto x\one\{x>L'\}$ is non-decreasing, so $\E[X;X>L']$ and $\E[Y;Y>L']$ are at most $\E[Z;Z>L']$. Hence for any $L'$
\[
|v^n_k(N)-v_k(q)|\le\E[(X+Y)\one_{\text{bad}}]\le 2L'\Prob(\text{bad})+2\E[Z\one\{Z>L'\}],
\]
with $\Prob(\text{bad})\le e_k^\top\bar M^R\one+\Prob(|B_R(\T_k)|>L)+C(R,L)/n$. No term depends on $N$. Choosing $L'$, then $R$, then $L$, then $n$ makes the right side small.
\end{proof}

\begin{proof}[Proof of \cref{lem:decomp}]
Run the cascade on identities: each new adopter takes the identity of an informer chosen uniformly at random among those that succeeded in that round. A person's party message is the party of the seed whose identity she holds. Because the tie rule treats informers identically whatever their party, this process has exactly the law of the competing cascade with the per-informer rule, and the identity dynamics do not depend on party labels at all. Hence $U_A=\E\sum_{s\in S_A}|T(s)|$, where $S_A$ is $A$'s seed set and $T(s)$ the territory of seed $s$. Given the total seed vector, the seeds in community $k$ are a uniformly random set of members and $A$'s seeds are a uniformly random subset of them, independent of the graph and the coins. So every seed in $k$, whichever party owns it, has the same expected territory $v^n_k(A+B)$, and summing over $A$'s seeds gives the claim.
\end{proof}

\begin{proof}[Proof of \cref{prop:rate}]
Explore the live cluster of $s$ breadth-first, one vertex at a time, until it is exhausted, and run the same exploration on $\T_k$. At step $j$ the explored vertex reveals its new children, its live edges to vertices already seen, and the seed marks of the new children. Couple the two explorations step by step with the coupling of \cref{lem:coupling}: Le Cam's coupling of each Bernoulli trial with a Poisson variable for the children, and identical tie coins. After the first discrepancy, let the two explorations run independently. Let $S_j$ be the number of vertices seen by either exploration after step $j$, $\mathcal F_j$ the joint history, and $D_j$ the event that the first discrepancy occurs at step $j$. On no discrepancy the clusters, marks and coins coincide, and so do the territories (\cref{lem:liveedge}(b)). So
\[
|v^n_k(N)-v_k(q)|\le\sum_j\E\bigl[(|T^n(s)|+|T(s)|)\one_{D_j}\bigr].
\]
\emph{Future given the past.} Given $\mathcal F_j$, each exploration continues as its own Markov chain from its current state. For $n\ge n_0$, a $\text{Binomial}(n_l-e,pc_{tl}/n)$ count is stochastically dominated by $\text{Poisson}(\bar M_{tl})$, with $\bar M$ as in \cref{lem:UI}. So each future cluster is dominated by the seen vertices plus independent $\bar M$-trees from the active ones, and $\E[|T^n(s)|+|T(s)|\mid\mathcal F_j]\le c_1S_j$ with $c_1=2(1+\max_l\E\bar Z_l)$, where $\bar Z_l$ is the total progeny of the $\bar M$-tree from type $l$.

\emph{One step.} Let $G_{j-1}\in\mathcal F_{j-1}$ be the event that there is no discrepancy before step $j$, neither exploration is exhausted before step $j$, and $S_{j-1}\le\min_lw_ln/2$. On $G_{j-1}$ the two explorations coincide up to step $j-1$, so exhaustion happens at the same step in both; this is the stopping time that replaces the total progeny in the summation below. Let $X_j$ and $X'_j$ be the numbers of new vertices revealed at step $j$ by the network and by the tree. Given $\mathcal F_{j-1}$, the tree's $X'_j$ is a sum of independent Poisson variables with means $M_{tl}$, and $X_j,X'_j\le_{\text{st}}\bar X$, a Poisson variable with mean $\max_t\sum_l\bar M_{tl}$, whose moments of every order are bounded. A discrepancy at step $j$ has three sources. On $G_{j-1}$:
\begin{itemize}
\item \emph{Children.} The $n_l-e_l$ Bernoulli trials for type-$l$ children are coupled one by one with Poisson variables of mean $pc_{tl}/n$, and the remaining Poisson mass $(M_{tl}-(n_l-e_l)pc_{tl}/n)^+=O((1+S_{j-1})/n)$ is coupled with zero. Trial $i$ disagrees with probability at most $(pc_{tl}/n)^2$. Given that it disagrees, the other trials are independent of it, and the Poisson count at $i$ has conditional mean $O(1)$; so $\E[(X_j+X'_j)\one\{\text{trial }i\text{ disagrees}\}\mid\mathcal F_{j-1}]\le c(pc_{tl}/n)^2$. Summing over at most $n$ trials, and adding the leftover mass, this source contributes at most $c_2(1+S_{j-1})/n$ both to $\Prob(D_j\mid\mathcal F_{j-1})$ and to $\E[(X_j+X'_j)\one_{D_j}\mid\mathcal F_{j-1}]$.
\item \emph{Edges back to seen vertices.} The explored vertex has a live edge to one of the $S_{j-1}$ seen vertices with probability at most $c_2S_{j-1}/n$. This event is independent of the new children, so it contributes at most $c_2S_{j-1}/n$ to the probability and $c_2S_{j-1}\E\bar X/n$ to the expectation.
\item \emph{Seed marks.} The $r$-th new child is a seed with probability $(N_l-\text{seeds seen})/(n_l-\text{vertices seen})$, against $q_l$ on the tree. These differ by at most $2(S_{j-1}+r)/(w_ln)$. So the mark discrepancy contributes at most $\sum_{r\ge1}\Prob(\bar X\ge r)\,2(S_{j-1}+r)/(w_ln)\le c(1+S_{j-1})/n$ to the probability, and $\sum_{r\ge1}\E[2\bar X\one\{\bar X\ge r\}]\,2(S_{j-1}+r)/(w_ln)\le c(1+S_{j-1})/n$ to the expectation, using $\E\bar X^3<\infty$.
\end{itemize}
Since $S_j=S_{j-1}+X_j+X'_j$ on $D_j$, adding the three sources gives
\[
\E\bigl[S_j\one_{D_j}\mid\mathcal F_{j-1}\bigr]\le S_{j-1}\Prob(D_j\mid\mathcal F_{j-1})+\E\bigl[(X_j+X'_j)\one_{D_j}\mid\mathcal F_{j-1}\bigr]\le c_3\,\frac{(1+S_{j-1})^2}{n}\qquad\text{on }G_{j-1}.
\]

\emph{Summing.} On $G_{j-1}$ the tree exploration has not been exhausted before step $j$, so $j\le Z$, the total progeny of $\T_k$ (one vertex is explored per step), and $S_{j-1}\le Z$. These inequalities hold pointwise on $G_{j-1}$; we do not condition on $Z$. Since $D_j\subseteq G_{j-1}\cup\{S_{j-1}>\min_lw_ln/2\}$, the tower property gives
\begin{align*}
&\sum_j\E\bigl[(|T^n|+|T|)\one_{D_j}\bigr]\le c_1\sum_j\E\bigl[\one_{G_{j-1}}\E[S_j\one_{D_j}\mid\mathcal F_{j-1}]\bigr]+R_n\\&\le\frac{c_1c_3}{n}\,\E\Bigl[\sum_{j\le Z}(1+Z)^2\Bigr]+R_n\le\frac{c_1c_3}{n}\E[(1+Z)^3]+R_n .
\end{align*}
Here $R_n\le c_1\,n\,\Prob(\bar Z>\min_lw_ln/2)$ covers explorations that see more than half of a community. It is exponentially small because $\bar Z$, the total progeny of the $\bar M$-tree, has an exponential moment when $\rho(\bar M)<1$. Since $Z\le_{\text{st}}\bar Z$, $\E[(1+Z)^3]<\infty$. No constant depends on $N$; they depend on $M$, and on $w$ through $\min_lw_l$.
\end{proof}

\begin{proof}[Proof of \cref{thm:L}(b) and \cref{prop:total}]

\par\smallskip\noindent\emph{Lower bound.} Fix a depth $d$. By locality, the number of vertices at depth at most $d$ held by $s$ is a function of the marked ball $B_{2d}(s)$ whenever that ball is a tree, and it is at most $|B_d(s)|$, whose moments are bounded uniformly in $n$ for any $\rho$ (domination as in \cref{lem:UI} over $d$ generations). \Cref{lem:coupling} then gives convergence of the depth-$\le d$ part of the territory to the depth-$\le d$ part of the series. Letting $d\to\infty$, $\liminf_n v^n_k\ge v_k(q)$.

\par\smallskip\noindent\emph{The series converges.} $\mathcal A(t)$ increases to the least fixed point $\pi$ of $F(x)=\one-(\one-q)\circ e^{-Mx}$, and $g_t(m)\le(1-q_t)e^{-(MA(m-2))_t}\to 1-\pi_t$. $F$ is concave with $DF(\pi)=\diag(\one-\pi)M$, so $q=F(0)\le F(\pi)-DF(\pi)\pi$, that is, $DF(\pi)\pi\le\pi-q$. Since $q<\one$ makes $\one-\pi>0$, $DF(\pi)$ is irreducible; as $\pi>0$ and $q\ne 0$, the subinvariance theorem for non-negative matrices \citep[Thm.~1.6]{Seneta_1981} gives $\rho(\diag(\one-\pi)M)<1$, and the tail of the series is geometric.

\par\smallskip\noindent\emph{Total reach on the tree (\cref{prop:total}).} Consider the unimodular multi-type Poisson tree: the root has type $k$ with probability $w_k$, and marks and coins are as before. Unimodularity holds because $w_kM_{kl}=w_lM_{lk}$, and i.i.d.\ marks preserve it. Send mass 1 from each seed to each vertex it holds. The expected mass sent by the root is $\sum_kw_kq_kv_k(q)$; the expected mass received is the probability that the root is reached, which is the probability that its tree contains a seed, $\sum_lw_l\pi_l$. The mass-transport principle \citep{Aldous_2007} equates the two. If $\rho<1$ the tree is a.s.\ finite and the same argument applies.

\par\smallskip\noindent\emph{Matching totals in the network.} Every reached person lies in exactly one territory, so $\sum_kN_kv^n_k=\E R^n$, the expected number reached. A person is reached if and only if their live component contains a seed. A finite-type SBM with irreducible $C$ is a graphical kernel sequence with irreducible limit, so Theorems 3.1 and 3.6 of \citet{Bollob_s_2007} apply. If $\rho>1$, there is with high probability a unique component of size $\Theta(n)$ (the second largest has $o(n)$ vertices), and it contains $(w_l\zeta_l+o_p(1))n$ vertices of type $l$, with $\zeta_l>0$ for \emph{every} $l$ by irreducibility (part (v) of the proof of \cref{lem:Vgiant}). Since $q\ne0$, some community $k$ has $N^{(n)}_k\ge q_kn_k/2$ seeds for large $n$, and they are placed uniformly in $k$ independently of the graph. So the probability that the giant contains no seed is at most $(1-q_k/2)^{(w_k\zeta_k/2)n}$ on that event, which is exponentially small. Small components are handled by \cref{lem:coupling}, and components of intermediate size cover a vanishing share of vertices by Theorem 3.6 of \citet{Bollob_s_2007}. If $\rho<1$, every component is small. Hence $\E R^n/n\to\sum_lw_l\pi_l$.

\par\smallskip\noindent\emph{Conclusion.} Write $q^{(n)}_k=N^{(n)}_k/n_k$. Combining, $\sum_kw_kq^{(n)}_k\bigl(v^n_k-v_k(q)\bigr)\to 0$. Each term has non-negative $\liminf$: when $q_k>0$ by the lower bound, and when $q_k=0$ because $v^n_k\ge0$, $v_k(q)<\infty$ and $q^{(n)}_k\to0$. A sum of terms with non-negative $\liminf$ that tends to zero has every term tending to zero. So $w_kq^{(n)}_kv^n_k\to w_kq_kv_k(q)$ for every $k$, and dividing by $w_kq_k$ gives $v^n_k\to v_k(q)$ when $q_k>0$.

\par\smallskip\noindent\emph{Continuity.} Let $q'$ range over a neighbourhood of $q$ in $[0,1)^K$ and let $q^-$ be the coordinatewise minimum over it, chosen with $q^-\ne0$. By monotonicity in $q$, $\mathcal A(t;q')\ge \mathcal A(t;q^-)$, so $g_t(m;q')\le(1-q^-_t)e^{-(MA(m-2;q^-))_t}\to1-\pi_t(q^-)$. Since $\rho(\diag(\one-\pi(q^-))M)<1$, the tail of the series is geometric uniformly over the neighbourhood, and each term is continuous; so $v$ is continuous at $q$.
\end{proof}

\begin{proof}[Proof of \cref{cor:payoffs}]
By \cref{lem:decomp}, $U_A/n=\sum_ka^{(n)}_kv^n_k(N^{(n)})$. Let $(a^{(n)},b^{(n)})\to(a,b)$ be any sequence of feasible allocations, with $N=a+b$ and $q=W^{-1}N$. Then $q\ne0$ because $\one^\top N=T>0$, and $q<\one$ because $T<\min w$. If $N_k>0$, \cref{thm:L}(b) gives $v^n_k\to v_k(q)$, so $a^{(n)}_kv^n_k\to a_kv_k(q)$. If $N_k=0$, then $0\le a^{(n)}_kv^n_k\le N^{(n)}_kv^n_k\to0=a_kv_k(q)$, again by \cref{thm:L}(b). So $U_A/n\to u_A(a,b)$ along every convergent sequence. Since the set of allocations is compact, this implies uniform convergence: otherwise there would be $\eta>0$ and allocations with error at least $\eta$ along a subsequence, which has a convergent sub-subsequence, a contradiction. Continuity of $u_A$ follows from that of $v$ (\cref{thm:L}(b)), or below the threshold from \cref{thm:L}(a). If $(a,b)$ is an equilibrium of the limit game and $(A^{(n)}/n,B^{(n)}/n)\to(a,b)$, then by uniform convergence and continuity, $\max_{a'}U_A(a'n,B^{(n)})/n-U_A(A^{(n)},B^{(n)})/n\le\max_{a'}u_A(a',b)-u_A(a,b)+o(1)=o(1)$, and similarly for $B$; and if $n$-person equilibria converge along a subsequence, uniform convergence and continuity make the limit an equilibrium of the limit game.
\end{proof}

\begin{proof}[Proof of \cref{lem:finitemono}]
Write $t$ and $t'$ for distances to $S$ and $S'$, so $t'\le t$.

\emph{Case $t'(y)<t(y)$.} Following informers back from $y$ under $S'$ gives a walk of length $t'(y)$ to a seed $x\in S'$. Then $\operatorname{dist}(y,x)\le t'(y)<t(y)$, so $x\notin S$. Hence $y$ holds the identity of a seed in $S'\setminus S$ with probability one: the left side of (a) is $0$ and the left side of (b) is $1$.

\emph{Case $t'(y)=t(y)$.} Induct on $t=t(y)$. If $t=\infty$ both sides vanish; if $t=0$, $y\in S$ and both sides equal $\one\{y\in\Sigma\}$. Let $1\le t<\infty$ and write $I=I_S(y)$, $I'=I_{S'}(y)$. If $u\in I$, then $t'(u)\le t(u)=t-1$ and $t'(u)\ge t'(y)-1=t-1$, so $u\in I'$ with $t'(u)=t(u)$, and the induction hypothesis applies to $u$. If $u\in I'\setminus I$, then $t(u)\ge t(y)-1=t'(u)$ and $t(u)\ne t-1$, so $t'(u)<t(u)$ and the first case applies to $u$. By \eqref{eq:hrec}, for (a),
\[
h_{S'}(y;\Sigma)=\frac1{|I'|}\sum_{u\in I}h_{S'}(u;\Sigma)\le\frac1{|I'|}\sum_{u\in I}h_S(u;\Sigma)\le h_S(y;\Sigma),
\]
since $|I'|\ge|I|$. For (b), with $\Sigma'=\Sigma\cup(S'\setminus S)$ and $x=\sum_{u\in I}h_S(u;\Sigma)\le|I|$,
\[
h_{S'}(y;\Sigma')\ge\frac{x+|I'\setminus I|}{|I'|}\ge\frac{x}{|I|}=h_S(y;\Sigma).\qedhere
\]
\end{proof}

\begin{proof}[Proof of \cref{prop:mono}]
\emph{Finite $n$.} Draw $S'$ uniformly with counts $N+e_l$, pick one of its members in community $l$ uniformly as the added seed, and let $S$ be the rest; $S$ is uniform with counts $N$. For $v^n_k$, let $s$ be a uniform member of $S\cap V_k$; given $S'$ it is also uniform in $S'\cap V_k$ when $l\ne k$, and uniform among the members other than the added seed when $l=k$, which by exchangeability has the same law. Apply \cref{lem:finitemono}(a) with $\Sigma=\{s\}$, sum over $y$ and average over the graph and seeds. For $H^n_k$, apply (a) with $\Sigma=S\cap V_k$ when $l\ne k$ and (b) when $l=k$.

\emph{The limit.} Monotonicity passes to pointwise limits, so it holds wherever \cref{thm:L} gives convergence: on $[0,1]^K$ if $\rho<1$, and for any $\rho$ on the interior $(0,1)^K$, hence by continuity of $v$ (\cref{thm:L}(b)) on $[0,1)^K\setminus\{0\}$.

\emph{Bounds when $\rho<1$.} At $q=0$, $g\equiv1$ and $v=\sum_dM^d\one=\beta$, so monotonicity gives $v\le\beta$; the $d=0$ term of the series gives $v\ge1$.
\end{proof}

\section{Proofs for \cref{sec:small}}\label{ec:sec:small}

\begin{proof}[Proof of \cref{prop:expansion}]
Analyticity is \cref{lem:analytic}. At $q=0$, $\mathcal A(t)=0$, $a=s=0$, $\phi=1$, $g=1$. Differentiating the recursion, $\partial \mathcal A(t)/\partial q\,(0)=\sum_{j=0}^tM^j$, so $\partial a(m)/\partial q\,(0)=M\sum_{j=0}^{m-2}M^j$ and $\partial s(m)/\partial q\,(0)=M\sum_{j=0}^{m-1}M^j$. At $(0,0)$, $\partial\phi/\partial a=\partial\phi/\partial s=-\frac12$. Hence
\[
\frac{\partial g_t(m)}{\partial q_l}(0)=-\one\{t=l\}-\tfrac12\Bigl[M\sum_{j=0}^{m-2}M^j+M\sum_{j=0}^{m-1}M^j\Bigr]_{tl},
\]
Differentiating term by term and using $\sum_{d\ge m}M^{d-m}\one=\beta$,
\[
-\frac{\partial v_k}{\partial q_l}(0)=\sum_{m\ge1}\Bigl[(M^mD)_{kl}+\tfrac12\Bigl(M^mD\,M\bigl(2\textstyle\sum_{j=0}^{m-2}M^j+M^{m-1}\bigr)\Bigr)_{kl}\Bigr]=L_{kl},
\]
since $M(2\sum_{j=0}^{m-2}M^j+M^{m-1})=2\sum_{r=1}^{m-1}M^r+M^m$. The chain rule with $q_l=N_l/w_l$ gives $\Gh=LW^{-1}$. For one community, $L=\beta\sum_{m\ge1}[\rho^m(1-\rho^m)/(1-\rho)+\frac12\rho^{2m}]=\rho(2-\rho)/(2(1-\rho)^3)$.
\end{proof}

\begin{proof}[Proof of \cref{prop:small}]
Let $a\in\simplex(\sigma_A)$ with $a\neq\sigma_A e_{k^*}$ and $a(t)=(1-t)a+t\sigma_A e_{k^*}$. Moving density from $k$ to $k^*$ changes $u_A$ at rate $v_{k^*}-v_k+\sum_j a_j(\partial_{k^*}-\partial_k)v_j$. By \cref{prop:expansion}, on $|N|\le 2\bar\sigma$ this is at least $(\beta_{k^*}-\beta_k)-c\bar\sigma$ for a constant $c$. For $\bar\sigma$ small it is positive for every $k\ne k^*$, so $t\mapsto u_A(a(t),b)$ is strictly increasing and $u_A(\sigma_Ae_{k^*},b)>u_A(a,b)$. The planner's case is the same with $\sum_j N_j(\partial_{k^*}-\partial_k)v_j$.
\end{proof}

\begin{proof}[Proof of \cref{prop:tierule}]
(a) By \cref{lem:liveedge}(a), adoption times are $t(y)=\operatorname{dist}(y,S)$ under every informer-based rule, because the rule only decides which message a person adopts, not when. A shortest path from an informer $u$ of $y$ to $S$, extended by $y$, is a shortest path from $y$. So if every shortest path from $y$ to $S$ ends in $S_A$, the same holds for every informer of $y$. By induction on $t(y)$, every informer of $y$ then holds $A$'s message, and so does $y$, whatever the rule. The same holds for $B$. Every person outside $\mathcal T$ with $t(y)<\infty$ is of one of these two kinds, and a person with $t(y)=\infty$ adopts nothing. The bound follows by taking expectations.

(b) A person in $\mathcal T$ has a seed of each party in her live cluster $\mathcal C(y)$. Given the graph, seeds are placed uniformly without replacement within communities, so for distinct $x,x'$ the probability that $x\in S_A$ and $x'\in S_B$ is at most $2\max_k(a_k/w_k)\max_l(b_l/w_l)$ for $n\ge n_0$. Hence $\Prob(y\in\mathcal T\mid G^p_n)\le2|\mathcal C(y)|^2\max_k(a_k/w_k)\max_l(b_l/w_l)$. The domination in the proof of \cref{lem:UI} gives $\E|\mathcal C(y)|^2\le\E Z^2<\infty$. Summing over $y$ gives the claim with $C=2\E Z^2$.

(c) In the notation of the proof of \cref{prop:small}, moving a mass $m$ of $A$'s seeds into $k^*$ raises $A$'s limit per-head payoff $u_A$ by at least $m\,g/2$ when $\bar\sigma$ is small, where $g=\beta_{k^*}-\max_{k\ne k^*}\beta_k$. By \cref{lem:decomp} and \cref{prop:rate}, the finite-network per-head payoff under the per-informer rule is within $C'\sigma_A/n$ of $u_A$. By (a) and (b), switching to another informer-based rule changes it by at most $C\sigma_A\sigma_B/(\min_kw_k)^2$ more. A best reply under that rule therefore has $m\,g/2\le2C\sigma_A\sigma_B/(\min_kw_k)^2+2C'\sigma_A/n$, that is, $m/\sigma_A\le c\,(\sigma_B+1/n)$.
\end{proof}

\section{Proofs for \cref{sec:local}}\label{ec:sec:local}

\begin{proof}[Proof of \cref{lem:pair}]
Let $z\in\Zs$ and $d=W^{-1}z$. Since $WM^m=(M^m)^\top W$, for all $m,r\ge0$,
\[
z^\top M^mDM^rW^{-1}z=d^\top WM^mDM^rd=\ip{M^md}{DM^rd}_w=:\tau_{m,r},
\]
and $\tau_{m,r}=\tau_{r,m}$ because $\ip{x}{Dy}_w=\sum_kw_k\beta_kx_ky_k$ is symmetric. By the definition of $L$, $z^\top\Gh z=\sum_{m>r\ge0}\tau_{m,r}+\frac12\sum_{m\ge1}\tau_{m,m}=\frac12\bigl(\sum_{m,r\ge0}\tau_{m,r}-\tau_{0,0}\bigr)$. Since $\sum_{m,r}\tau_{m,r}=\|(I-M)^{-1}d\|_\mu^2$ and $\tau_{0,0}=\|d\|_\mu^2$, and $z^\top\Gh z=z^\top\Gs z$, the claim follows.
\end{proof}

\begin{proof}[Proof of \cref{thm:concave2}]
\emph{Coordinates.} For $K=2$ let $d=W^{-1}(1,-1)=(1/w_0,-1/w_1)$, so that $\ip{d}{\one}_w=0$, $\|\one\|_w^2=1$ and $\|d\|_w^2=\kappa:=1/(w_0w_1)$. Write $M\one=m_+\one+m_\times d$ and $Md=\kappa m_\times\one+m_-d$; the coefficient $\kappa m_\times$ follows from self-adjointness. Here $m_+=\ip{M\one}{\one}_w$ and $m_-=\ip{Md}{d}_w/\kappa$ are Rayleigh quotients of the self-adjoint $M$, so $m_+,m_-\in[\lambda_2,\lambda_1]\subset(-1,1)$. Moreover
\[
m_-=p\,w_0w_1\,(c_{00}+c_{11}-2c_{01})\ge0
\]
by \eqref{eq:assort}, and $\Delta_M:=\det(I-M)=(1-m_+)(1-m_-)-\kappa m_\times^2=(1-\lambda_1)(1-\lambda_2)>0$.

\emph{Products.} $d\circ d=\kappa\one+\iota d$ with $\iota=(w_1-w_0)\kappa$. So for $x=x_0\one+x_1d$ and similarly $y,z$,
\[
\textstyle\sum_kw_kx_ky_kz_k=x_0y_0z_0+\kappa(x_0y_1z_1+x_1y_0z_1+x_1y_1z_0)+\iota\kappa\,x_1y_1z_1 .
\]
In these coordinates $\beta=(1-m_-,\ m_\times)/\Delta_M$ and $m=(I-M)^{-1}d=(\kappa m_\times,\ 1-m_+)/\Delta_M$. Substituting into $\|m\|_\mu^2-\|d\|_\mu^2=\sum_kw_k\beta_k(m_k^2-d_k^2)$ gives
\[
\frac{\Delta_M^3}{\kappa}\bigl(\|m\|_\mu^2-\|d\|_\mu^2\bigr)=(1-m_-)\,Y+\kappa m_\times^2(3-m_--2m_+)+\iota m_\times\,Y,\qquad Y=(1-m_+)^2-\Delta_M^2 .
\]
\emph{Signs.} (i) Since $m_-\ge0$ and $\kappa m_\times^2\ge0$, $0<\Delta_M\le(1-m_+)(1-m_-)\le1-m_+$, so $Y\ge0$, with $Y=0$ only if $m_-=m_\times=0$. (ii) The cross entry is non-negative: $w_0M_{01}=w_0w_1(m_+-m_-)+m_\times(w_1-w_0)\ge0$, which gives $\iota m_\times\ge-(m_+-m_-)$. (iii) Hence the right side is at least $(1-m_+)Y+\kappa m_\times^2(3-m_--2m_+)\ge0$, because $m_+,m_-<1$. (iv) Equality forces $m_\times=0$ and $Y=0$, hence $m_-=0$; then $Md=0$ and $M\one=m_+\one$, which means $c_{00}=c_{11}=c_{01}$.

By \cref{lem:pair} with $z=(1,-1)$, $2\Gamma=\|m\|_\mu^2-\|d\|_\mu^2\ge0$. Finally, as $p\to0$ with $C$ fixed, $L=M+O(p^2)$ and $\Gh=pC+O(p^2)$, so $\Gamma=p(c_{00}+c_{11}-2c_{01})+O(p^2)$.
\end{proof}

\begin{proof}[Proof of \cref{thm:concaveK}]
By \cref{lem:pair}, $2z^\top\Gs z=\|m\|_\mu^2-\|d\|_\mu^2$ for $z\in\Zs$. $M$ is self-adjoint for $\ip{\cdot}{\cdot}_w$ and similar to $pW^{1/2}CW^{1/2}$, which is positive definite when $C$ is; so its eigenvalues lie in $[\lambda_{\min},\rho]\subset(0,1)$, those of $(I-M)^{-1}$ are at least $1/(1-\lambda_{\min})$, and $\|m\|_w\ge\|d\|_w/(1-\lambda_{\min})$. Hence
\[
\|m\|_\mu^2-\|d\|_\mu^2\ge\beta_{\min}\|m\|_w^2-\beta_{\max}\|d\|_w^2\ge\bigl[\beta_{\min}(1-\lambda_{\min})^{-2}-\beta_{\max}\bigr]\|d\|_w^2>0
\]
under \eqref{eq:condH}, for $z\ne0$.
\end{proof}

\begin{proof}[Proof of \cref{thm:K}]
(i) Existence follows from continuity and concavity in own strategy on compact convex sets \citep[Theorem 1]{Rosen_1965}. The pseudo-gradient $g=(\beta-2\Gs a-\Gh b,\ \beta-2\Gs b-\Gh a)$ has constant Jacobian $J=\bigl(\begin{smallmatrix}-2\Gs&-\Gh\\-\Gh&-2\Gs\end{smallmatrix}\bigr)$, and for $(z_A,z_B)\in\Zs\times\Zs$,
\[
(z_A,z_B)^\top J(z_A,z_B)=-2z_A^\top\Gs z_A-2z_B^\top\Gs z_B-2z_A^\top\Gs z_B=-(z_A,z_B)^\top\Bigl(\bigl(\begin{smallmatrix}2&1\\1&2\end{smallmatrix}\bigr)\otimes\Gs\Bigr)(z_A,z_B)<0
\]
unless $z_A=z_B=0$. If $x$ and $x'$ are equilibria, the first-order conditions give $g(x)^\top(x'-x)\le0$ and $g(x')^\top(x-x')\le0$; adding, $(x'-x)^\top J(x'-x)\ge0$ with $x'-x\in\Zs\times\Zs$, so $x=x'$. With equal budgets the game is symmetric, and uniqueness gives symmetry.

(ii) is \cref{lem:curv}.

(iii)--(iv) At an interior equilibrium, $\beta-2\Gs a-\Gh b=\lambda_A\one$ and $\beta-2\Gs b-\Gh a=\lambda_B\one$. Adding and projecting, $\Proj(3\Gs+\Ga)N^E=2\Proj\beta$. Subtracting, $\Proj(\Gh-2\Gs)(a-b)=-\Proj\Gh^\top(a-b)=0$; with $\one^\top(a-b)=\sigma_A-\sigma_B$ this gives $a-b=(\sigma_A-\sigma_B)\nu$, where $\nu$ exists and is unique because $\Proj\Gh^\top z=0$ and $z\in\Zs$ imply $z^\top\Gs z=z^\top\Gh^\top z=0$, hence $z=0$. The planner's condition is $2\Proj\Gs N^P=\Proj\beta$. Therefore
\[
\Proj\Gs(N^E-N^P)=\Proj\Gs N^E-\tfrac14\Proj(3\Gs+\Ga)N^E=\tfrac14\Proj(\Gs-\Ga)N^E=\tfrac14\Proj\Gh^\top N^E,
\]
and writing $\Gs-\Ga=\frac13(3\Gs+\Ga)-\frac43\Ga$ gives $\frac16\Proj(\beta-2\Ga N^E)$. Since $R$ is quadratic with Hessian $-2\Gs$ on $\Zs$, $\nabla R(N^P)\perp\Zs$ and $N^E-N^P\in\Zs$, we get $R(N^P)-R(N^E)=(N^E-N^P)^\top\Gs(N^E-N^P)$, which equals the stated expression. For the shares, $a/\sigma_A-b/\sigma_B=(\sigma_B-\sigma_A)(N^E-T\nu)/(2\sigma_A\sigma_B)$. Since $\Proj\Gh^\top \nu=0$ means $\Proj\Gs \nu=\Proj\Ga \nu$, we have $\Proj(3\Gs+\Ga)\nu=4\Proj\Ga \nu$ and so $\Proj(3\Gs+\Ga)(N^E-T\nu)=2\Proj(\beta-2T\Ga \nu)$, with $N^E-T\nu\in\Zs$. The matrix $3\Gs+\Ga$ is invertible on $\Zs$ because $z^\top(3\Gs+\Ga)z=3z^\top\Gs z>0$.
\end{proof}

\begin{proof}[Proof of \cref{thm:two}]
With $P_k=\beta_k-\Gh_{k0}z-\Gh_{k1}(T-z)$, $u_A=xP_0+(\sigma_A-x)P_1$. Differentiating,
\[
\partial u_A/\partial x=\delta+(\Gh_{11}-\Gh_{01})T+(\Gh_{11}-\Gh_{10})\sigma_A-2\Gamma x-\Gamma y,
\]
which gives (i) and, by strict concavity, (ii). The best responses are $\frac12$-Lipschitz, so the composition of the two is a contraction and the equilibrium is unique; symmetry with equal budgets follows. Setting $x=y$ gives (iii). $R=zP_0+(T-z)P_1$ is a concave quadratic with $R''=-2\Gamma$, which gives (iv). At an interior equilibrium the two first-order conditions give $z^E=(2\delta+(3\Gh_{11}-2\Gh_{01}-\Gh_{10})T)/(3\Gamma)$ and $x-y=(\Gh_{11}-\Gh_{10})(\sigma_A-\sigma_B)/\Gamma$. Subtracting $z^P$ gives $\Deff/(6\Gamma)$; $R(z^P)-R(z)=\Gamma(z-z^P)^2$ gives the loss; and with $x=(z+d)/2$, $y=(z-d)/2$ the share difference is $(\sigma_B-\sigma_A)\bigl[z^E-(\Gh_{11}-\Gh_{10})T/\Gamma\bigr]/(2\sigma_A\sigma_B)=(\sigma_B-\sigma_A)\Deff/(3\Gamma\sigma_A\sigma_B)$. With equal budgets, $z^E$ and $z^P$ are clippings to $[0,T]$ of numbers that differ by $\Deff/(6\Gamma)$, and clipping is monotone.
\end{proof}

\begin{proof}[Proof of \cref{lem:analytic}]
(1) \emph{A norm in which $M$ contracts.} Let $h>0$ be the Perron vector of a positive matrix $\ge M^*$ with spectral radius below 1, and $\|x\|_h=\max_k|x_k|/h_k$. There is $\rho'<1$ with $\|M(\theta)x\|_h\le\rho'\|x\|_h$ for all complex $\theta$ near $\theta^*$.
(2) \emph{$\mathcal A(t)$ stays in a small complex ball.} For complex $q$ with $\|q\|_h\le r_0$, let $F(x)=q+(\one-q)\circ(\one-e^{-Mx})$. Since $|1-e^{-z}|\le|z|e^{|z|}$, $\|F(x)\|_h\le r_0+(1+r_0')e^{cr}\rho'\|x\|_h$ on $\|x\|_h\le r$, where $r_0'=r_0\max_kh_k$ bounds $|q_k|$ and $c$ bounds $\|M(\theta)\|_h$. Choose $r$ so that $\rho''=(1+r_0')e^{cr}\rho'<1$, then $r_0\le(1-\rho'')r$. $F$ maps the ball of radius $r$ into itself, so every $\mathcal A(t)$ lies in it and is analytic in $(q,\theta)$ as a finite composition of analytic maps.
(3) \emph{The keep factor is bounded.} $\phi$ is entire with $|\phi(a,s)|\le e^{\max(|a|,|s|)}$, so $|g_t(m)|\le(1+r_0)e^{c'r}=:1+\varepsilon$ uniformly in $m$.
(4) \emph{Uniform convergence.} The $d$-th term is analytic and bounded by $C((1+\varepsilon)\rho')^d$; shrinking $r,r_0$ makes $(1+\varepsilon)\rho'<1$. A uniformly convergent series of analytic functions is analytic (Weierstrass), and may be differentiated term by term.
\end{proof}

\begin{proof}[Proof of \cref{thm:near}]
(i) By \cref{lem:analytic}, near $(0,\theta^*)$, $v(\tilde N;\theta)=\beta(\theta)-\Gh(\theta)\tilde N+r(\tilde N;\theta)$ with $|r|\le c|\tilde N|^2$, $|\nabla_{\tilde N} r|\le c|\tilde N|$ and $|\nabla^2_{\tilde N} r|\le c$. With $a=\sigma\hat a$, $b=\sigma\hat b$, $\tilde N=\sigma(\hat a+\hat b)$ and $\one^\top\hat a=b_A$,
\[
\tilde u_A=\hat a^\top\hat\beta_\sigma-\hat a^\top\Gh(\theta_\sigma)(\hat a+\hat b)+\hat a^\top r(\tilde N;\theta_\sigma)/\sigma .
\]
The first two terms form a quadratic polynomial whose coefficients converge to $\hat\beta$ and $\Gh^*$. The remainder and its first and second derivatives in $(\hat a,\hat b)$ are $O(\sigma)$, because $\tilde N$ is $\sigma$ times an affine function of $(\hat a,\hat b)$. Hence $\tilde u_A\to\bar u_A$ in $C^2$, with error $O(\sigma+|\hat\beta_\sigma-\hat\beta|+|\Gh(\theta_\sigma)-\Gh^*|)$, and $\Gh(\theta)$ is analytic, hence locally Lipschitz. $\Gh^*$ is symmetric by \cref{lem:Gsym}. The planner is handled identically.

(ii) Let $\tilde g_\sigma$ be the pseudo-gradient of the rescaled game and $J^*=\bigl(\begin{smallmatrix}-2\Gh^*&-\Gh^*\\-\Gh^*&-2\Gh^*\end{smallmatrix}\bigr)$ the Jacobian of the limit, which satisfies $z^\top J^*z\le-\kappa^*|z|^2$ on $\Zs\times\Zs$ with $\kappa^*>0$. By (i), $D\tilde g_\sigma\to J^*$ uniformly on the compact strategy set, so for small $\sigma$, $z^\top D\tilde g_\sigma(x)z\le-\frac{\kappa^*}2|z|^2$ for all $x$ and $z\in\Zs\times\Zs$. The diagonal blocks give strict concavity in own strategy, hence existence \citep[Theorem 1]{Rosen_1965}; the argument of \cref{thm:K}(i), with $J$ replaced by the average of $D\tilde g_\sigma$ along the segment between two equilibria, gives uniqueness. Symmetry with $b_A=b_B$ follows from uniqueness, and the cross blocks give strategic substitutes in every direction.

(iii) Let $x_\sigma$ and $x^*$ be the equilibria of the rescaled and the limit game, and $\bar g$ the limit pseudo-gradient. The two variational inequalities give $\bar g(x^*)^\top(x_\sigma-x^*)\le0$ and $\tilde g_\sigma(x_\sigma)^\top(x^*-x_\sigma)\le0$. Adding, and using $(\bar g(x^*)-\bar g(x_\sigma))^\top(x_\sigma-x^*)\ge\kappa^*|x_\sigma-x^*|^2$,
\[
\kappa^*|x_\sigma-x^*|^2\le(\tilde g_\sigma(x_\sigma)-\bar g(x_\sigma))^\top(x_\sigma-x^*)\le\sup|\tilde g_\sigma-\bar g|\cdot|x_\sigma-x^*| ,
\]
so $|x_\sigma-x^*|\le\sup|\tilde g_\sigma-\bar g|/\kappa^*$, which is $O(\sigma)$ under the stated rate. The planner's maximiser is handled in the same way.
\end{proof}

\begin{proof}[Proof of \cref{cor:main}]
By \cref{thm:near}(iii), rescaled allocations converge to those of the limit game, a local game with symmetric crowding $\Gh^*\succ0$ on $\Zs$ and multipliers $\hat\beta$. By \cref{cor:K}, its interior equilibrium and planner choice satisfy $\hat N^E-\hat N^P=\frac16\Gh^{*\,-1}_\Zs\Proj\hat\beta$. Since $\one^\top(N^E-N^P)=0$, $\beta(\theta_\sigma)^\top(N^E-N^P)=\sigma^2\hat\beta_\sigma^\top(\hat N^E_\sigma-\hat N^P_\sigma)\to\sigma^2\cdot\frac16(\Proj\hat\beta)^\top\Gh^{*\,-1}_\Zs\Proj\hat\beta>0$, after dividing by $\sigma^2$. The share statement is the same. For $K=2$, \cref{thm:two}(v) applies to the limit game with $\Deff=\hat\delta$, because $\Gh^*$ is symmetric.
\end{proof}

\begin{proof}[Proof of \cref{thm:exact2}]
(a) If $z=T$ there is nothing to prove, so let $z<T$; then some party has seeds in community 1.
\begin{itemize}
\item If $x<\sigma_A$ and $y<\sigma_B$, equilibrium gives $\Upsilon_A(h)\le0$ and $\Upsilon_B(h)\le0$ for small $h>0$, so by \eqref{eq:Rgain} $R(z+h)-R(z)\le-h\Lambda(z+h)$. By continuity of $\Lambda$ and $\Lambda(z)\ge0$, the right side is at most $o(h)$, so the right derivative of $R$ at $z$ is non-positive.
\item If $x=\sigma_A$ and $y<\sigma_B$, then $\Upsilon_B(h)\le0$, and \eqref{eq:Rgain} with $x=\sigma_A$ gives $R(z+h)-R(z)\le\Upsilon_A(h)-h\Lambda(z+h)=\sigma_A\,\Delta_hv_0\le0$ by the extra hypothesis. The case $y=\sigma_B$, $x<\sigma_A$ is symmetric.
\end{itemize}
In every case the right derivative of $R$ at $z$ is non-positive, and since $R$ is strictly concave, $R(z')<R(z)$ for every $z'>z$; so every planner optimum is at most $z$. If both allocations are interior, $v$ is differentiable at $z$. (It is real-analytic on $(0,1)^2$: by \cref{lem:protect}, near any $q\in(0,1)^2$ the series is dominated termwise by the real series at $q/2$, so it converges locally uniformly on a complex neighbourhood.) Both first-order conditions then hold with equality, and \eqref{eq:Rgain} gives $R'(z)=-\Lambda(z)<0$; hence $z^P<z$.

(b) If $z\in\{0,T\}$, both parties have the same share in community 0. Otherwise both $q_0,q_1>0$, so $v$ is differentiable at $z$. Let $g(s)=s\,v_0'(z)+(1-s)\,v_1'(z)$, which is strictly decreasing in $s$ because $g'(s)=\Lambda'(z)<0$. The marginal value of moving seeds into community 0 is $\phi_A=\Lambda(z)+\sigma_Ag(s_A)$ for $A$, with $s_A=x/\sigma_A$, and $\phi_B=\Lambda(z)+\sigma_Bg(s_B)$ for $B$. Suppose $s_A<s_B$. Then $x<\sigma_A$ and $y>0$, so $\phi_A\le0\le\phi_B$, which gives
\[
-\frac{\Lambda(z)}{\sigma_B}\le g(s_B)<g(s_A)\le-\frac{\Lambda(z)}{\sigma_A}.
\]
So $\Lambda(z)(1/\sigma_A-1/\sigma_B)<0$, which contradicts $\Lambda(z)\ge0$ and $\sigma_A<\sigma_B$. If $s_A=s_B=s\in(0,1)$, both first-order conditions hold with equality, so $\sigma_Ag(s)=\sigma_Bg(s)$; hence $g(s)=0$ and $\Lambda(z)=0$.
\end{proof}

\begin{proof}[Proof of \cref{prop:rowdomsmall}]
By \cref{lem:analytic}, $\partial v_h/\partial N_h-\partial v_h/\partial N_l=-(\Gh_{hh}-\Gh_{hl})+O(T)$ uniformly over profiles, and $v=\beta+O(T)$. If $\beta_0\ne\beta_1$, then for small $T$ the community with the larger territory is the higher-multiplier one at every profile, and $\Gh_{hh}>\Gh_{hl}$ by \cref{lem:rowdom}. If $\beta_0=\beta_1$, then $\Ga=0$ by \cref{lem:Gsym}, and in the notation of the proof of \cref{lem:rowdom}, $m_\times=0$, so $\Gs_{00}-\Gs_{01}=\tfrac12w_1\mathfrak B(d,d)=w_1\Gamma>0$ and likewise $\Gs_{11}-\Gs_{10}=w_0\Gamma>0$; both communities qualify. Case (ii) is \cref{cor:Vexact}(i): for small budgets the larger territory belongs to the higher-growth-weight community at every profile, and its territory strictly decreases as seeds move into it.
\end{proof}

\begin{proof}[Proof of \cref{prop:exist2}]
With $y$ fixed, $u_A=xv_0(z)+(\sigma_A-x)v_1(z)$ with $z=x+y$, so at every $x$ with $0<z<T$,
\[
\frac{\partial^2u_A}{\partial x^2}=2\Lambda'(z)+x\,v_0''(z)+(\sigma_A-x)\,v_1''(z)=R''(z)-y\,v_0''(z)-(\sigma_B-y)\,v_1''(z),
\]
since $R''=2\Lambda'+zv_0''+(T-z)v_1''$; here $v_k''=\gamma_k$. (i) The last two terms are non-positive, so $\partial^2u_A/\partial x^2\le R''<0$. (ii) By \cref{lem:analytic}, $\Lambda'=-\Gamma+O(T)$ and $|v_k''|\le c$ uniformly for small $T$, and $x,\sigma_A-x\le T$; so $\partial^2u_A/\partial x^2\le-2\Gamma+2cT<0$ for small $T$, with $\Gamma>0$ by \cref{thm:concave2}. In both cases $u_A$ is continuous on $[0,\sigma_A]$ (\cref{thm:L}) and strictly concave on the interior, hence strictly concave. The same holds for $B$. Strategy sets are compact intervals and payoffs are continuous, so a pure equilibrium exists by the Debreu--Glicksberg--Fan theorem \citep{Glicksberg_1952}.
\end{proof}

\begin{proof}[Proof of \cref{prop:weak}]
Write $v(q;c_{01})$ to show the dependence on the link, and let $Q_\delta=[0,1-\delta]^2$.

\emph{Step 1 (joint regularity).} Choose $\bar c_0>0$ so that $\|M\|_\infty=\max_k\sum_lM_{kl}\le\bar\rho<1$ for $c_{01}\le\bar c_0$. For real $q'\in Q_\delta$ the trajectory $\mathcal A'(t)$ of \cref{def:v} lies in $[0,1]^2$. For complex $q$ with $\|q-q'\|_\infty\le s$, let $D_t=\mathcal A(t)-\mathcal A'(t)$. Since $e^{-Mx'}\le\one$ for real $x'\ge0$,
\[
\|D_t\|_\infty\le s+\bar\rho\,e^{C\|D_{t-1}\|_\infty}\|D_{t-1}\|_\infty .
\]
Fix $\kappa>0$ with $\bar\rho e^{C\kappa}\le\rho'<1$. If $s\le(1-\rho')\kappa$, induction gives $\|D_t\|_\infty\le\kappa$ for all $t$. The arguments of $\phi$ then have real parts at least $-C\kappa$, so $|g_t(m)|\le(1+s)e^{C\kappa}$ and $\|(MG_1)\cdots(MG_d)\|_\infty\le(\bar\rho(1+s)e^{C\kappa})^d$, which is summable for $\kappa$ and $s$ small. So the series converges uniformly on a complex neighbourhood of $Q_\delta$, uniformly in $c_{01}\in[0,\bar c_0]$, and its terms are continuous in $(q,c_{01})$. By Weierstrass's theorem and Cauchy's estimates, $v$ and its first and second $q$-derivatives are continuous in $(q,c_{01})$ on $Q_\delta\times[0,\bar c_0]$.

\emph{Step 2 (no link).} At $c_{01}=0$, $M=\diag(m_0,m_1)$ with $m_k=pc_{kk}w_k<1$. A type-$k$ root has only type-$k$ descendants, so $v_k(N)=V_k(N_k)$, where $V_k$ is the territory function of the one-community network $(w_k,c_{kk},p)$. By \cref{cor:tullock}, $V_k(x)=R_k(x)/x$, where $R_k$ is that network's total reach, with $R_k(0)=0$. For $0<x\le(1-\delta)w_k$, \cref{lem:Rcurv} with $K=1$ gives $R_k''(x)<0$, because the thinned offspring mean $m_k(1-\pi_k)$ lies in $(0,1)$, so $(1-m_k(1-\pi_k))^{-1}>1$. Hence $V_k'(x)=(xR_k'(x)-R_k(x))/x^2<0$ for $x>0$, since $R_k(0)=0$ and $R_k$ is strictly concave. At $x=0$, $V_k'(0)=-\Gh<0$ with the one-community closed form of \cref{prop:expansion}, and $R_k''(0)=2V_k'(0)<0$. In general $R_k''=2V_k'+xV_k''$. Now, at every profile:
\begin{itemize}
\item $\Lambda'=V_0'(N_0)+V_1'(N_1)<0$;
\item $\partial v_h/\partial N_h-\partial v_h/\partial N_l=V_h'(N_h)<0$;
\item by the formula in the proof of \cref{prop:exist2}, $\partial^2u_A/\partial x^2=\bigl[2V_0'(N_0)+x\,V_0''(N_0)\bigr]+\bigl[2V_1'(N_1)+x'\,V_1''(N_1)\bigr]$, where $x\le N_0$ and $x'=\sigma_A-x\le N_1$ are $A$'s seeds in the two communities. Each bracket is affine in $A$'s seeds, equal to $2V_k'<0$ when $A$ has none there and to $R_k''<0$ when $A$ has all of them. So both brackets are negative.
\end{itemize}

\emph{Step 3 (perturbation).} The three quantities are continuous functions of $(N,x,x',c_{01})$ on the compact set $\{N_k\le(1-\delta)w_k,\ 0\le x\le N_0,\ 0\le x'\le N_1\}\times[0,\bar c_0]$, by Step 1. They are strictly negative at $c_{01}=0$, so they are bounded above by a negative constant there, and by uniform continuity they remain negative for $c_{01}\le\bar c$. This gives (i)--(iii).

\emph{Step 4 (conclusions).} By (iii) and continuity of payoffs, the Debreu--Glicksberg--Fan theorem gives a pure equilibrium. For $c_{01}\le\min(c_{00},c_{11})$ and $C$ not constant, $R$ is strictly concave by \cref{thm:Rconcave}. The law of demand holds by (i), and the corner condition of \cref{thm:exact2}(a) holds for either labelling of the communities by (ii). So \cref{thm:exact2} applies at every pure equilibrium.
\end{proof}

\begin{proof}[Proof of \cref{cor:identify}]
(i) By \cref{prop:expansion}, $v=\beta+O(T)$ uniformly, so $\Lambda\ge\beta_0-\beta_1-cT>0$ at every profile for small $T$. Also $R''=-2\Gamma+O(T)<0$ uniformly, so $R$ is strictly concave along reallocations; the law of demand holds by \cref{prop:lawdemand}(ii) and own-crowding by \cref{prop:rowdomsmall}. Existence is \cref{prop:exist2}(ii). (ii) is \cref{cor:main}. (iii) By \cref{cor:Vexact}(i), for small budgets $\Lambda>0$, the law of demand holds and own-crowding holds strictly for community 0, at every profile. $R$ is strictly concave by \cref{thm:Rconcave}. Existence is \cref{cor:Vexact}(iii). The last sentence restates \cref{cor:viralseed,cor:rent}.
\end{proof}

\begin{proof}[Proof of \cref{prop:algo}]
Let $X=\simplex(\sigma_A)\times\simplex(\sigma_B)$ and $F(x)=\mathrm{proj}_X(x+\gamma g(x))$. The equilibrium $x^*$ satisfies the variational inequality $g(x^*)^\top(x-x^*)\le0$ on $X$, so $F(x^*)=x^*$. For $x\in X$, $\Delta=x-x^*\in\Zs\times\Zs$ and $g(x)-g(x^*)=J\Delta$. Since projection is non-expansive,
\[
|F(x)-x^*|^2\le|\Delta+\gamma J\Delta|^2=|\Delta|^2+2\gamma\,\Delta^\top J\Delta+\gamma^2|J\Delta|^2\le(1-2\gamma\kappa+\gamma^2L_J^2)|\Delta|^2,
\]
using $-\Delta^\top J\Delta=\Delta^\top((\begin{smallmatrix}2&1\\1&2\end{smallmatrix})\otimes\Gs)\Delta\ge\kappa|\Delta|^2$ (the eigenvalues of $(\begin{smallmatrix}2&1\\1&2\end{smallmatrix})$ are 1 and 3). With $\gamma=\kappa/L_J^2$ the factor is $1-\kappa^2/L_J^2$.
\end{proof}

\section{Proofs for \cref{sec:viral}}\label{ec:sec:viral}

\begin{proof}[Proof of \cref{lem:Vgiant}]
(i) \emph{Tree interpretation.} By the recursion in \cref{lem:treeexp}, $\mathcal A_l(t)=\Prob(D(\text{root})\le t)$, so $\pi_l(q)=\lim_tA_l(t)$ is the probability that the tree $\T_l$ contains a seed when each vertex of type $k$ is a seed independently with probability $q_k$.

(ii) \emph{Upper bound, assuming $\zeta>0$.} $\pi_l(q)\le\zeta_l+\Prob(\T_l\text{ finite and contains a seed})\le\zeta_l+\max_kq_k\,\E[|\T_l|;\T_l\text{ finite}]$. The last expectation is finite. By Poisson thinning, conditional on extinction $\T_l$ is a multi-type Poisson tree with offspring means $\tilde M=M\diag(\one-\zeta)$. Moreover $\zeta=F_0(\zeta)$ with $F_0(x)=\one-e^{-Mx}$, which is strictly concave along rays and irreducible, so $DF_0(\zeta)\zeta<F_0(\zeta)-F_0(0)=\zeta$ entrywise. The subinvariance theorem \citep[Thm.~1.6]{Seneta_1981} then gives $\rho(\diag(\one-\zeta)M)<1$, and $\tilde M$ has the same spectrum. Hence $\E[|\T_l|\mid\text{finite}]\le((I-\tilde M)^{-1}\one)_l$. Since $\max_kq_k\le\varepsilon/\min_kw_k$, the bound is uniform.

(iii) \emph{On survival every type appears infinitely often.} This needs only irreducibility. For every type $t$ there is $r_t\le K$ with $(M^{r_t})_{tk}>0$, so each vertex, independently of everything outside its subtree, has a type-$k$ descendant at most $K$ generations below it with probability at least $c>0$. Let $B_t$ be the event that some vertex in generation $tK$ has such a descendant; these descendants lie in the disjoint windows of generations $tK+1,\dots,(t+1)K$. Then $\Prob(B_t\mid\mathcal{F}_{tK})\ge c$ on the event that generation $tK$ is non-empty. On survival these conditional probabilities sum to infinity, so infinitely many $B_t$ occur almost surely, by L\'evy's extension of the Borel--Cantelli lemma \citep[Ch.~4]{Durrett_2019}.

(iv) \emph{Lower bound.} Let $Z^{(k)}$ be the number of type-$k$ vertices of $\T_l$. Since $1-x\le e^{-x}$ and $\sum_kq_k\ge\sum_kN_k=\varepsilon$,
\[
\Prob(\text{no seed}\mid\T_l)\le\exp\bigl(-\varepsilon\min_kZ^{(k)}\bigr).
\]
Hence $\pi_l(q)\ge\zeta_l-\E[\exp(-\varepsilon\min_kZ^{(k)});\T_l\text{ infinite}]$. By (iii), $\min_kZ^{(k)}=\infty$ almost surely on survival, so the expectation is $0$ and $\pi_l(q)\ge\zeta_l$ exactly, for every $q\ne0$.

(v) \emph{$\zeta>0$.} This is the standard positivity of the survival probability of a supercritical irreducible multi-type Galton--Watson process \citep[Ch.~V, for positively regular processes]{Athreya_1972}; we include a short proof that uses only irreducibility. If $\zeta_l=0$ for some $l$, then $\zeta=0$ by irreducibility, every tree is a.s.\ finite, and $\pi(q)\to0$ by dominated convergence, since $\Prob(\text{seed}\mid\T_l)\le\min(1,\varepsilon|\T_l|/\min w)$. But for $q\ne0$, $\pi(q)>0$ and $\pi\ge(1-\max_kq_k)(1-\tau)M\pi$ once $\pi$ is small, by $1-e^{-y}\ge(1-\tau)y$ for small $y$. By subinvariance $\rho((1-\max q)(1-\tau)M)\le1$, which contradicts $\rho>1$ for small $\varepsilon,\tau$.

Combining (ii) and (iv) gives the lemma.
\end{proof}

\begin{proof}[Proof of \cref{thm:V}]

\emph{Step 1 (split).} For fixed $m_0\ge1$,
\[
v=\sum_{d<m_0}P_d\one+P_{m_0}\tilde v,\qquad \tilde v=\one+\sum_{d>m_0}(MG_{m_0+1})\cdots(MG_d)\one\ge\one .
\]
The head $\chi:=\sum_{d<m_0}P_d\one$ satisfies $0\le \chi\le \bar\chi(m_0)\one$ with $\bar\chi(m_0)=\max_k(\sum_{d<m_0}M^d\one)_k$, independent of $q$.

\emph{Step 2 (early keep factors).} $\phi(a,s)\ge e^{-s}\ge1-s$ gives $1-g_t(m)\le q_t+s_t(m)$, and induction with $1-e^{-x}\le x$ gives $\mathcal A(t)\le\sum_{j\le t}M^jq$. Hence
\[
\max_{m\le m_0}\max_t\bigl(1-g_t(m)\bigr)\le C(m_0)\,\varepsilon/\min_kw_k=:\varsigma,
\]
and $(1-\varsigma)^{m_0}M^{m_0}x\le P_{m_0}x\le M^{m_0}x$ entrywise for $x\ge0$.

\emph{Step 3 (Perron--Frobenius).} Since $\psi\ell^\top$ is entrywise positive, for every $\tau>0$ there is $m_0$ with $(1-\tau)\rho^{m_0}(\ell^\top x)\psi\le M^{m_0}x\le(1+\tau)\rho^{m_0}(\ell^\top x)\psi$ for all $x\ge0$.

\emph{Step 4.} With $\gamma_0=\rho^{m_0}\ell^\top\tilde v$, Steps 1--3 give $v_k=\chi_k+\gamma_0\,\psi_k(1+\theta_k)$ with $-\tau'\le\theta_k\le\tau$ and $\tau'=1-(1-\tau)(1-\varsigma)^{m_0}$.

\emph{Step 5.} By \cref{prop:total}, $N^\top v=R(N)$, so $\gamma_0\,(\psi^\top N)(1+\bar\theta)=R(N)-N^\top \chi$ with $\bar\theta\in[-\tau',\tau]$ and $0\le N^\top \chi\le\varepsilon \bar\chi(m_0)$. Therefore
\[
\frac{v_k\,(\psi^\top N)}{\xi\psi_k}=\frac{\chi_k(\psi^\top N)}{\xi\psi_k}+\frac{R(N)-N^\top \chi}{\xi}\cdot\frac{1+\theta_k}{1+\bar\theta},
\]
and the first term is at most $\varepsilon \bar\chi(m_0)\max\psi/(\xi\min\psi)$. Choose $\tau$, then $m_0$, then $\varepsilon$ small enough that $\varsigma$, $\varepsilon \bar\chi(m_0)$ and $|R/\xi-1|$ (\cref{lem:Vgiant}) are small. Then the right side is uniformly close to 1.
\end{proof}

\begin{proof}[Proof of \cref{cor:viralseed}]
Let $s(a,b)=\psi^\top a/\psi^\top(a+b)$, $s_1=s(\sigma_Ae_{k^*},b)$ and $s_2=s(a,b)$. Then
\[
s_1-s_2=\frac{(\psi^\top b)(\sigma_A\psi_{k^*}-\psi^\top a)}{(\sigma_A\psi_{k^*}+\psi^\top b)(\psi^\top a+\psi^\top b)} .
\]
If $\|a/\sigma_A-e_{k^*}\|_1\ge\tau$, a share of at least $\tau/2$ of $A$'s seeds lies outside $k^*$, so $\sigma_A\psi_{k^*}-\psi^\top a\ge\sigma_A(\tau/2)g$ with $g=\psi_{k^*}-\max_{k\ne k^*}\psi_k>0$. With $\psi^\top b\ge\sigma_B\min\psi$, denominators at most $(T\max\psi)^2$, and $\sigma_A,\sigma_B\ge rT$, we get $s_1-s_2\ge r^2(\tau/2)g\min\psi/(\max\psi)^2=:\kappa_\tau>0$. By \cref{cor:lottery}, $|u_A-\xi s|\le\xi\,o(1)$, so all-in-$k^*$ wins once $2\,o(1)<\kappa_\tau$.
\end{proof}

\begin{proof}[Proof of \cref{prop:Vtotal}]
Let $\Phi(\pi,q)=\pi-\one+(\one-q)\circ e^{-M\pi}$. At $(\zeta,0)$, $\partial_\pi\Phi=I-\diag(e^{-M\zeta})M=I-\diag(\one-\zeta)M$, which is invertible because $\rho(\diag(\one-\zeta)M)<1$ (proof of \cref{lem:Vgiant}). The analytic implicit function theorem gives an analytic branch $\hat\pi(q)$ with $\hat\pi(0)=\zeta$, locally the unique fixed point near $\zeta$. \Cref{lem:Vgiant} gives $\pi(q)\to\zeta$ uniformly, so $\pi=\hat\pi$ for small $\varepsilon$. Differentiating, $d\pi=(I-\tilde D M)^{-1}\tilde D\,dq$ with $\tilde D=\diag(\one-\zeta)$. Since $R=w^\top\pi$, $dq=W^{-1}dN$ and $WM=M^\top W$,
\[
w^\top(I-\tilde DM)^{-1}\tilde DW^{-1}=\bigl[(I-M\tilde D)^{-1}\one\bigr]^\top\tilde D=\varpi^\top .
\]
\end{proof}

\begin{proof}[Proof of \cref{cor:rent}]
By \cref{prop:Vtotal}, $R(N)=\xi+\varpi^\top N+O(T^2)$ uniformly, so the planner's allocation divided by $T$ tends to $e_{k^P}$ and $R(N^P)=\xi+T\varpi_{k^P}+o(T)$. By \cref{cor:viralseed}, for every $\eta$ and small $T$, $N^E$ puts a share of at least $1-\eta$ on $k^*$, so $R(N^E)=\xi+T\varpi_{k^*}+O(\eta T)+O(T^2)$.
\end{proof}

\begin{proof}[Proof of \cref{lem:Rcurv}]
Write $R=1-\sum_lw_l\,\E_l\bigl[\prod_{v\in\mathcal C}(1-q_{t(v)})\bigr]$, where $\mathcal C$ is the root's cluster in the limiting multi-type Poisson tree. The product vanishes on infinite clusters, because $q\ne0$ and every type appears infinitely often on survival (\cref{lem:Vgiant}). Along $q+td$, with $d=W^{-1}z$,
\[
\frac{d^2}{dt^2}\prod_v(1-q_v-t\,d_v)=\prod_v(1-q_v)\cdot\sum_{u\ne v}\eta_u\eta_v,\qquad \eta=d/(\one-q).
\]
\emph{Thinning.} Weighting the tree by $\prod_v(1-q_{t(v)})$ turns it into a Poisson multi-type tree with means $M_{kl}(1-\pi_l)$. A type-$l$ child is kept with probability $1-\pi_l$, the probability that its subtree contains no seed, and the total weight of a type-$l$ root is $1-\pi_l$. Hence $z^\top\nabla^2R\,z=-\sum_l\hat w_l\,\hat\E_l\bigl[\sum_{u\ne v}\eta_u\eta_v\bigr]$, with $\hat\E$ the expectation for the tree with means $\hat M$.

\emph{Pair count.} For that tree, $S_l=\eta_l+\sum_{\text{children}}S_c$. Poisson offspring give $s:=\E S^2=\eta^2+2\eta\circ\hat Mm+\hat Ms+(\hat Mm)^2$, where $m=\E S=(I-\hat M)^{-1}\eta$. Since $\hat Mm=m-\eta$, this gives $\E\sum_{u\ne v}\eta_u\eta_v=s-(I-\hat M)^{-1}\eta^2=(I-\hat M)^{-1}(m^2-\eta^2)$. Finally $\hat W\hat M$ is symmetric, so $\hat w^\top(I-\hat M)^{-1}=(\hat w\circ\hat\beta)^\top$.

\emph{Criterion.} In the coordinates $x\mapsto\hat W^{1/2}x$, the quadratic form is $S\hat DS-\hat D$ with $S=(I-\hat H)^{-1}$. Congruence by $S^{-1}=I-\hat H$ shows that $S\hat DS-\hat D\succeq0$ if and only if $\hat H\hat D+\hat D\hat H-\hat H\hat D\hat H\succeq0$. Conjugating by $\hat D^{-1/2}$ and writing $\mathcal H=\hat D^{1/2}\hat H\hat D^{-1/2}$, this is $\mathcal H+\mathcal H^\top-\mathcal H^\top\mathcal H\succeq0$, that is, $(I-\mathcal H)^\top(I-\mathcal H)\preceq I$.
\end{proof}

\begin{proof}[Proof of \cref{thm:Rconcave}]
Let $h_{kl}=\hat H_{kl}$, $\alpha_0=1-h_{00}$ and $\alpha_1=1-h_{11}$; both lie in $(0,1]$, since $\rho(\hat H)<1$. Set $\nu_0=pc_{01}\hat w_0$ and $\nu_1=pc_{01}\hat w_1$, so that $h_{01}^2=\nu_0\nu_1$. The hypothesis is exactly $\nu_0\le1-\alpha_0$ and $\nu_1\le1-\alpha_1$. From $(I-\hat M)\hat\beta=\one$, $r^2:=\hat\beta_0/\hat\beta_1=(\alpha_1+\nu_1)/(\alpha_0+\nu_0)$. With $\mathcal H$ as in \cref{lem:Rcurv},
\[
I-\mathcal H=\begin{pmatrix}\alpha_0 &-h_{01}r\\-h_{01}/r&\alpha_1\end{pmatrix}.
\]
So $I-(I-\mathcal H)^\top(I-\mathcal H)\succeq0$ if and only if two conditions hold. The first is that its diagonal entries are nonnegative: $1-\alpha_0^2-\nu_0\nu_1(\alpha_0+\nu_0)/(\alpha_1+\nu_1)\ge0$ and the mirror condition. The second is that its determinant $F:=1-\operatorname{tr}\bigl((I-\mathcal H)^\top(I-\mathcal H)\bigr)+(\alpha_0\alpha_1-\nu_0\nu_1)^2$ is nonnegative. Here
\[
F=(1-\alpha_0^2)(1-\alpha_1^2)-2\alpha_0\alpha_1\nu_0\nu_1+\nu_0^2\nu_1^2-\nu_0\nu_1\,\frac{(\alpha_0+\nu_0)^2+(\alpha_1+\nu_1)^2}{(\alpha_0+\nu_0)(\alpha_1+\nu_1)} .
\]
\emph{Diagonal entries.} Since $\nu_1/(\alpha_1+\nu_1)\le1$, the subtracted term is at most $\nu_0 (\alpha_0+\nu_0)\le1-\alpha_0\le1-\alpha_0^2$.

\emph{Determinant.} Let $\Sigma_0=\alpha_0+\nu_0\le1$ and $\Sigma_1=\alpha_1+\nu_1\le1$. Then
\[
\frac{\partial F}{\partial \nu_0}=\nu_1\Bigl[-2\alpha_0\alpha_1+2\nu_0\nu_1-\frac{\Sigma_1\alpha_0}{\Sigma_0^2}-\frac{\alpha_0+2\nu_0}{\Sigma_1}\Bigr]\le \nu_1\Bigl[-2\alpha_0\alpha_1-\frac{\Sigma_1\alpha_0}{\Sigma_0^2}-\alpha_0-2\nu_0(1-\nu_1)\Bigr]\le0,
\]
because $(\alpha_0+2\nu_0)/\Sigma_1\ge \alpha_0+2\nu_0$. By the symmetry $(\alpha_0,\nu_0)\leftrightarrow(\alpha_1,\nu_1)$, also $\partial F/\partial \nu_1\le0$. Hence $F\ge F(\alpha_0,\alpha_1,1-\alpha_0,1-\alpha_1)$, and substituting gives
\[
F(\alpha_0,\alpha_1,1-\alpha_0,1-\alpha_1)=(1-\alpha_0)(1-\alpha_1)\bigl[(1+\alpha_0)(1+\alpha_1)-2\alpha_0\alpha_1+(1-\alpha_0)(1-\alpha_1)-2\bigr]=0 .
\]
\emph{Strictness.} Suppose $(\nu_0,\nu_1)\ne(1-\alpha_0,1-\alpha_1)$, that is, not $c_{00}=c_{11}=c_{01}$. Then $F>0$, because $c_{01}>0$ by irreducibility, so $\partial F/\partial \nu_0<0$ and $\partial F/\partial \nu_1<0$ strictly. A $2\times2$ symmetric matrix with nonnegative diagonal and positive determinant is positive definite, so $(I-\mathcal H)^\top(I-\mathcal H)\prec I$, and $R$ is strictly concave.

\emph{Consequences.} The statement about symmetric profiles follows from \cref{lem:symR}. Uniqueness of the planner's solution follows from strict concavity on the simplex.
\end{proof}

\section{Proofs for \cref{sec:share}}\label{ec:sec:share}

\begin{proof}[Proof of \cref{prop:share}]
(i) Below the threshold, \cref{lem:analytic} gives $|v_k-\beta_k|\le cT$ uniformly, so $a^\top v=a^\top\beta(1+O(T))$ and $N^\top v=N^\top\beta(1+O(T))$, since $\beta\ge\one$. Hence $\pi_A=s(a,b)(1+O(T))$ uniformly, with $s(a,b)=\beta^\top a/\beta^\top N$. Above the threshold, \cref{cor:lottery} and \cref{lem:Vgiant} give $u_A=\xi\,s(a,b)(1+o(1))$, now with $s=\psi^\top a/\psi^\top N$, and $R=\xi(1+o(1))$, so again $\pi_A=s(a,b)(1+o(1))$. In both cases the proof of \cref{cor:viralseed} applies verbatim, with $\beta$ or $\psi$ as the weights.

(ii) With the notation of \cref{thm:near}, write $B=b_A+b_B$, $u_A=\sigma b_A\beta_1+\sigma^2\tilde u_A$ and $R=\sigma B\beta_1+\sigma^2\tilde R$, where $\tilde R=\tilde u_A+\tilde u_B$. Then
\[
\pi_A=\frac{b_A\beta_1+\sigma\tilde u_A}{B\beta_1+\sigma\tilde R}=\frac{b_A}{B}+\frac{\sigma}{B^2\beta_1}\bigl(b_B\tilde u_A-b_A\tilde u_B\bigr)+O(\sigma^2),
\]
and since $\tilde u_A,\tilde u_B$ converge in $C^2$ (\cref{thm:near}(i)) and the denominator is bounded below, the rescaled payoff $(\pi_A-b_A/B)B^2\beta_1/\sigma$ converges in $C^2$ to $P_A=b_B\bar u_A-b_A\bar u_B$; likewise for $B$. In the limit game, $\bar u_B=\hat b^\top(\hat\beta-\Gh^*\hat N)$ is linear in $\hat a$, so
\[
\nabla_{\hat a}P_A=b_B\bigl(\hat\beta-\Gh^*\hat N-\Gh^*\hat a\bigr)+b_A\Gh^*\hat b ,\qquad \nabla_{\hat b}P_B=b_A\bigl(\hat\beta-\Gh^*\hat N-\Gh^*\hat b\bigr)+b_B\Gh^*\hat a ,
\]
using the symmetry of $\Gh^*$. The Jacobian of the pseudo-gradient has diagonal blocks $-2b_B\Gh^*$ and $-2b_A\Gh^*$ and off-diagonal blocks $\pm(b_A-b_B)\Gh^*$, which cancel in its symmetric part. So it is uniformly negative definite on $\Zs\times\Zs$ and the limit game is strongly monotone. Existence, uniqueness and convergence of equilibria follow exactly as in the proof of \cref{thm:near}(ii)--(iii). At an interior equilibrium of the limit game, both gradients are proportional to $\one$. Dividing the first by $b_B$ and the second by $b_A$ and subtracting gives $\Proj\Gh^*(\hat a/b_A-\hat b/b_B)\cdot B=0$. Since $\hat a/b_A-\hat b/b_B\in\Zs$ and $\Gh^*\succ0$ on $\Zs$, this gives (a). Substituting (a) back, the crowding terms cancel and $\Proj(\hat\beta-\Gh^*\hat N^S)=0$, which is the limit form of \eqref{eq:wardrop}. The planner of the limit game satisfies $\Proj(\hat\beta-2\Gh^*\hat N^P)=0$, so $\Proj\Gh^*(\hat N^S-\hat N^P)=\frac12\Proj\hat\beta$, which gives (b). The cross-partial of $P_A$ along $(z,z)$ is $(b_A-b_B)\,z^\top\Gh^*z$, negative when $b_A<b_B$, positive when $b_A>b_B$ and zero when they are equal, which gives (c).
\end{proof}

\section{Protection sets}\label{sec:protect}

Territories have a representation that holds in both regimes and is used below the threshold for the second-order expansion (\cref{prop:second}) and in the proof of \cref{thm:exact2}.

\begin{lemma}[Protection sets]\label{lem:protect}
For each community $k$ there are random finite sets $\mathcal U(u)$, one for each vertex $u$ of the tree $\T_k$, whose joint law does not depend on $q$, such that
\[
v_k(q)=\E\Bigl[\sum_{u\in\T_k}\ \prod_{x\in\mathcal U(u)}\bigl(1-q_{t(x)}\bigr)\Bigr].
\]
The set $\mathcal U(u)$ consists of the vertices on the path from the seed to $u$ and, for each off-path child $c$ of the path vertex at depth $m$, the subtree of $c$ down to the vertices $x$ with $\operatorname{dist}(c,x)\le m-2$ or $\le m-1$, chosen by an independent coin that encodes the tie rule. Only the law of each single $\mathcal U(u)$ enters the formula; the joint law of the sets for different $u$ plays no role, because the expectation is linear.
\end{lemma}

So the seed holds $u$ exactly when a random ``protection set'' around the path to $u$ contains no other seed. Two consequences follow. First, a second derivative of $v_k$ is an expected weighted count of pairs in protection sets, as \cref{lem:Rcurv} is for total reach. Second, $v_k$ extends analytically to complex densities, and there it is bounded by its value at a smaller real density. That bound allows a normal-families argument, which upgrades \cref{thm:V} from values to derivatives.

\begin{lemma}[Curvature of territories as a pair count]\label{lem:TCpair}
Let $q\in(0,1)^K$, $z\in\R^K$, $\eta=W^{-1}z/(\one-q)$ (componentwise), and $\omega(u)=\prod_{x\in\mathcal U(u)}(1-q_{t(x)})$. Then
\[
z^\top\nabla v_k(N)=-\E\Bigl[\sum_{u\in\T_k}\omega(u)\sum_{x\in\mathcal U(u)}\eta_{t(x)}\Bigr],\qquad
z^\top\nabla^2v_k(N)\,z=\E\Bigl[\sum_{u\in\T_k}\omega(u)\sum_{x\ne y\in\mathcal U(u)}\eta_{t(x)}\eta_{t(y)}\Bigr].
\]
\end{lemma}

So convexity of territories along reallocations, the hypothesis of \cref{prop:lawdemand}(i) and \cref{prop:exist2}(i), says that a weighted count of ordered pairs of distinct vertices in protection sets is non-negative, exactly as concavity of total reach (\cref{lem:Rcurv}) says that the same weighted count over seed-free clusters is. With $e=(1,-1)$, \eqref{eq:lawdemand} then reads $\Lambda'=-\tfrac12\bigl(P_R+\sum_kN_kP_k\bigr)$, where $P_R\ge0$ is the pair count of \cref{lem:Rcurv} and $P_k$ that of \cref{lem:TCpair}. So the law of demand needs only the \emph{combined} count to be positive, which is weaker than convexity of each territory. At zero budget below the threshold, the pair count of \cref{lem:TCpair} was positive in all 1{,}000 random networks satisfying \eqref{eq:assort} (computed from a cubic fit of $v$ near $N=0$), and negative in two thirds of disassortative ones. Splitting each protection set into the blocks attached to the path vertices, the pairs across blocks contribute a square, which is non-negative. The pairs within a block reduce to pair counts of truncated subtrees, whose sign depends on how $M$ acts on $d=W^{-1}(1,-1)$. Under $c_{01}\le\min(c_{00},c_{11})$, $Md$ has the sign pattern of $d$, but $M^2d$ need not, and this is where a proof of convexity, or of \cref{conj:lawdemand}, must do more work.

\begin{proof}[Proof of \cref{lem:protect}]
By \cref{lem:path}, the seed holds a vertex $u_d$ at depth $d$ if and only if every path vertex $u_j$, $1\le j\le d$, satisfies three conditions:
\begin{enumerate}[label=(\alph*)]
\item $u_j$ is not a seed;
\item every off-path child $c$ of $u_j$ has $D(c)\ge j-1$;
\item the tie at $u_j$ is won against the $J_j$ off-path children with $D(c)=j-1$, which happens with probability $1/(1+J_j)$.
\end{enumerate}
Here $D(c)$, the time at which a rival message first reaches $c$ from below, is the distance from $c$ to the nearest seed in its subtree. Write $1/(1+J)=\int_0^1s^J\,ds$. Given $s$, the factor $s^J$ is the probability that each tied child independently passes a coin of bias $s$. So, given $s$, (b) and (c) together say this: for each off-path child $c$, independently, with probability $s$ the vertices of $c$'s subtree at distance at most $j-2$ from $c$ contain no seed (that is, $D(c)\ge j-1$), and otherwise those at distance at most $j-1$ from $c$ contain none ($D(c)\ge j$).

Let $\mathcal U(u_d)$ be the union, over $j$, of $\{u_j\}$ and of these randomly truncated off-path subtrees. Its law does not depend on $q$. The off-path subtrees at different $j$ are disjoint, and seeds are marked independently. So, given the tree, the probability that $u_d$ is held equals the probability that $\mathcal U(u_d)$ contains no seed, averaged over the coins, that is, $\E\bigl[\prod_{x\in\mathcal U(u_d)}(1-q_{t(x)})\mid\text{tree}\bigr]$. (The coins replace the tie coin of \cref{lem:path}, which picks among the $1+J_j$ informers; they give the same conditional probability.) Summing over $u$ gives the formula.
\end{proof}

\begin{proof}[Proof of \cref{lem:TCpair}]
Differentiate each product in \cref{lem:protect} along $q+tW^{-1}z$: the first derivative of $\prod_x(1-q_{t(x)}-t\,d_{t(x)})$ at $t=0$ is $-\omega(u)\sum_x\eta_{t(x)}$ and the second is $\omega(u)\sum_{x\ne y}\eta_{t(x)}\eta_{t(y)}$, with $d=W^{-1}z$. The series converges locally uniformly on a complex neighbourhood of $q$, where each summand is dominated termwise by the real series at $q/2$, so by Weierstrass's theorem it may be differentiated term by term.
\end{proof}

\section{Numerical methods and replication}\label{app:numerics}

All computations use Python (NumPy, SciPy). File names refer to the replication folder.

\paragraph{Territory formula.} \texttt{sbm\_theory.py} evaluates the series of \cref{def:v} by iterating the recursion for $\mathcal A(t)$ and accumulating path products until the increment falls below $10^{-12}$; it also computes $\beta$, $\Gh$ (two independent summations of the series for $L$, which agree to $10^{-11}$) and total reach from the fixed point of \cref{prop:total}.

\paragraph{Simulation of territories.} \texttt{idsim.py} simulates the competing cascade with identities on SBM networks and records each seed's territory. \Cref{fig:validation} uses $n=6000$, five networks ($w$ and $C$: $(0.3,0.7)$ with $C=\bigl(\begin{smallmatrix}24&3\\3&11\end{smallmatrix}\bigr)$ at $p\in\{0.06,0.08,0.095\}$; $(0.2,0.8)$ with $C=\bigl(\begin{smallmatrix}40&2\\2&8\end{smallmatrix}\bigr)$ at $p=0.09$; $(0.5,0.5)$ with $C=\bigl(\begin{smallmatrix}12&2\\2&12\end{smallmatrix}\bigr)$ at $p=0.1$), nine seed configurations each, and 200 network draws per configuration. \texttt{check\_tree.py} simulates the process directly on the limit tree; \texttt{check\_mass\_transport.py} checks \cref{prop:total}.

\paragraph{Exact two-community game.} \texttt{game.py} tabulates exact payoffs on a grid of shares $x,y\in\{0,0.01,\dots,1\}$ (with equal budgets, payoffs depend on $(x,y)$ only through $x+y$, which makes the table cheap) and finds all pure equilibria, the planner's choice and the no-rival optimum. \texttt{sweep.py} and \texttt{sweep\_asym.py} run the designs of \cref{sec:numerics}; results are in \texttt{results\_sweep.csv} and \texttt{results\_sweep\_asym.csv}.

\paragraph{Proof checks.} \texttt{check\_proofs.py}, \texttt{check\_lq\_algebra.py} and \texttt{check\_gamma.py} verify every closed form of \cref{sec:local} numerically. In particular, over 200{,}000 random two-community networks with $\rho$ up to $1-10^{-4}$ and $w_0$ down to $10^{-3}$, the pair form, the closed form in the proof of \cref{thm:concave2} and the crowding series agree to a relative error of $5\times10^{-8}$; $\Gamma>0$ in all 124{,}348 cases satisfying \eqref{eq:assort}, including 30{,}167 with $\det C\le0$; and $\Gamma\le0$ in 28\% of the cases violating it. \texttt{check\_prop4.py} checks \cref{thm:near} on a family approaching a tie with the shape of the composite village: as $\sigma$ halves from 0.02 to 0.00125, the gap between exact and local equilibrium shares halves each time (from 0.0099 to 0.0006 with equal budgets, and from 0.10 to 0.0055 with budgets in ratio 1:3).

\paragraph{More than two communities.} \texttt{check\_K.py} draws random networks (symmetric $C$ with exponential entries on mixed scales, diagonal boosted in 70\% of draws; Dirichlet community shares with concentration in $\{0.5,2,5\}$; $\rho$ uniform on $[0.05,0.98]$ or within $10^{-1.5}$ to $10^{-3}$ of 1), tests concavity under the conditions of \cref{tab:concK}, solves local games by the projected-gradient method of \cref{prop:algo}, and compares with the closed forms of \cref{thm:K}.

\paragraph{Villages.} \texttt{layer1/code} builds the village networks from the public files of \citet{Banerjee_2013} and \citet{Jackson_2012}, estimates parameters, and runs the single-seed and budget simulations; \texttt{check\_villages.py} compares the theory with the budget simulations.

%% file: a1_local.tex
\section{The local game away from ties}\label{app:local}

This appendix collects results about the local game of \cref{sec:local} that use the antisymmetric part $\Ga$ of the crowding matrix, together with the second-order expansion of territories. They are theorems about the local game, a reduced-form multi-market Cournot model, and not about the exact game. Away from ties the local game is not an order-consistent approximation of the exact game. At an interior equilibrium the multiplier gaps are of the order of the budgets, so the correction $\Ga N$ is of second order in the budgets, the same order as the terms the local game drops (\cref{sec:local}). In the one regime where the local game is a valid limit of the exact game (\cref{thm:near}), $\Ga=0$. The exact-game counterparts of the comparisons below are \cref{thm:exact2,cor:identify}.

\subsection{Asymmetric crowding with two communities}

The sign of $\Deff$ in \cref{thm:two} is pinned down by a closed form for the asymmetry of crowding. Let $H=pW^{1/2}CW^{1/2}$, which is symmetric and similar to $M$, with eigenvalues $\lambda_1=\rho>\lambda_2$ and Perron eigenvector $(\cos\theta,\sin\theta)$, $\theta\in[0,\pi/2]$.

\begin{proposition}[The higher-multiplier community crowds the other more]\label{prop:asym}
For any symmetric irreducible $C\ge 0$ with $\rho<1$,
\[
\Gh_{01}-\Gh_{10}=-\frac{\delta}{2}\cdot\frac{\sin 2\theta\,(\lambda_1-\lambda_2)}{\sqrt{w_0w_1}\,(1-\lambda_1\lambda_2)(1-\lambda_1)(1-\lambda_2)} .
\]
Hence $\operatorname{sign}(\Gh_{10}-\Gh_{01})=\operatorname{sign}\delta$, so $\Deff$ has the sign of $\delta$ and $|\Deff|\ge|\delta|$.
\end{proposition}

\begin{proof}[Proof of \cref{prop:asym}]
By \cref{lem:Gsym}, with $D-\beta_1I=\frac\delta2(I+E)$ for $E=\diag(1,-1)$ and the identity part cancelling as before,
$Y_{01}-Y_{10}=\frac\delta2\sum_{m>r\ge0}\bigl(H^mEH^r-H^rEH^m\bigr)_{01}$.
Write $H=\lambda_1e_1e_1^\top+\lambda_2e_2e_2^\top$ with $e_1=(\cos\theta,\sin\theta)$, $e_2=(-\sin\theta,\cos\theta)$; $\theta\in[0,\pi/2]$ because the Perron vector is non-negative. The terms with equal eigenvalue indices cancel, and the cross terms give
\[
\bigl(H^mEH^r-H^rEH^m\bigr)_{01}=(\lambda_1^m\lambda_2^r-\lambda_1^r\lambda_2^m)\,(e_1^\top Ee_2)\,\det[e_1\ e_2]=-(\lambda_1^m\lambda_2^r-\lambda_1^r\lambda_2^m)\sin2\theta .
\]
With $m=r+k$, $\sum_{r\ge0,k\ge1}(\lambda_1\lambda_2)^r(\lambda_1^k-\lambda_2^k)=(\lambda_1-\lambda_2)/[(1-\lambda_1\lambda_2)(1-\lambda_1)(1-\lambda_2)]>0$, valid also when $\lambda_2<0$. Finally $\Gh_{01}-\Gh_{10}=(Y_{01}-Y_{10})/\sqrt{w_0w_1}$. Irreducibility gives $\sin2\theta>0$ and $\lambda_1>\lambda_2$.
\end{proof}

A seed in the higher-multiplier community has a larger cascade, which reaches further into the other community; so it takes more territory from seeds there than they take from it. This widens the effective gap between the communities.

\begin{corollary}[Two communities in the local game, any distance from ties]\label{cor:two}
Let $K=2$, $\rho<1$, condition \eqref{eq:assort} hold with $C$ not constant, and $\beta_0>\beta_1$. In the local game:
\begin{enumerate}[label=(\alph*)]
\item the equilibrium is unique, symmetric with equal budgets, and choices are strategic substitutes;
\item with equal budgets the equilibrium puts weakly more seeds in community 0 than the planner; with any budgets it puts strictly more whenever both are interior, and then the efficiency loss is $\Deff^2/(36\Gamma)\ge\delta^2/(36\Gamma)$;
\item at an interior equilibrium, the party with the smaller budget puts a strictly larger share of its seeds in community 0.
\end{enumerate}
\end{corollary}

\begin{proof}[Proof of \cref{cor:two}]
$\Gamma>0$ by \cref{thm:concave2}; (a) is \cref{thm:two}(i)--(iii); $\Deff\ge\delta>0$ by \cref{prop:asym}; (b) and (c) follow from \cref{thm:two}(v).
\end{proof}

\paragraph{Corner equilibria.} \Cref{cor:two}(b)--(c) compare interior equilibria. With unequal budgets the equilibrium is often at a corner: in our random two-community games, 87\% of equilibria have some party seeding only one community. Both comparisons extend to every equilibrium. The key is a property of the crowding matrix.

\begin{lemma}[Own-community crowding dominates for the high-multiplier community]\label{lem:rowdom}
Let $K=2$, $\rho<1$, condition \eqref{eq:assort} hold with $C$ not constant, and let $h$ be the community with the higher multiplier and $l$ the other. Then $\Gh_{hh}>\Gh_{hl}$: a seed in $h$ loses more territory to an extra unit of seed density in $h$ than in $l$.
\end{lemma}

\begin{proof}[Proof of \cref{lem:rowdom}]
Relabel so that $h=0$, and use the coordinates of the proof of \cref{thm:concave2}. Then $\beta_0-\beta_1=\kappa m_\times/\Delta_M$, so $m_\times>0$. The proof of \cref{lem:pair} never uses $\one^\top z=0$, so by polarisation $2z_1^\top\Gs z_2=\mathfrak B(W^{-1}z_1,W^{-1}z_2)$ for all $z_1,z_2$, where
\[
\mathfrak B(x,y)=\ip{(I-M)^{-1}x}{(I-M)^{-1}y}_\mu-\ip{x}{y}_\mu .
\]
Since $e_0/w_0=\one+w_1d$ and $e_0/w_0-e_1/w_1=d$,
\[
\Gs_{00}-\Gs_{01}=\tfrac12\bigl[\mathfrak B(\one,d)+w_1\mathfrak B(d,d)\bigr].
\]
Here $\mathfrak B(d,d)=2\Gamma\ge0$ by \cref{thm:concave2}. With $\beta=(s_-,m_\times)/\Delta_M$ and $m=(\kappa m_\times,s_+)/\Delta_M$, where $s_-=1-m_-$ and $s_+=1-m_+$, the product formula gives
\[
\mathfrak B(\one,d)=\frac{\kappa m_\times}{\Delta_M^3}\bigl[s_-^2+2s_-s_++\kappa m_\times^2+\iota m_\times s_+-\Delta_M^2\bigr].
\]
Now $m_+=\sum_kw_k(M\one)_k\ge0$ and $m_-\ge0$, so $s_-,s_+\in(0,1]$. We also have $\Delta_M\le s_-s_+$, and $\iota m_\times\ge-(m_+-m_-)=s_+-s_-$ (step (ii) of that proof). So the bracket is at least $s_-^2+2s_-s_+-s_-^2s_+^2+(s_+-s_-)s_+=s_-^2(1-s_+^2)+s_-s_++s_+^2>0$, and $\Gs_{00}>\Gs_{01}$. Finally $\Gh_{00}-\Gh_{01}=(\Gs_{00}-\Gs_{01})+\frac12(\Gh_{10}-\Gh_{01})$, and the last term is nonnegative by \cref{prop:asym}.
\end{proof}

\begin{proposition}[Two communities, every equilibrium of the local game]\label{prop:corners}
Let $K=2$, $\rho<1$, condition \eqref{eq:assort} hold with $C$ not constant, and $\beta_0>\beta_1$. Then, for any budgets and at the (unique) equilibrium of the local game, whether interior or not:
\begin{enumerate}[label=(\alph*)]
\item the equilibrium puts weakly more seeds in community 0 than the planner, $z^E\ge z^P$;
\item if $\sigma_A<\sigma_B$, the smaller party puts a weakly larger share of its seeds in community 0, $x/\sigma_A\ge y/\sigma_B$.
\end{enumerate}
\end{proposition}

\begin{proof}[Proof of \cref{prop:corners}]
By \cref{thm:two}, the marginal values of $A$, $B$ and the planner are proportional to
\begin{gather*}
\phi_A=\Deff+e(2\sigma_A+\sigma_B)-\Gamma(y+2x),\qquad \phi_B=\Deff+e(\sigma_A+2\sigma_B)-\Gamma(x+2y),\\
\phi_P(z)=\Deff+2eT-2\Gamma z,
\end{gather*}
with $e=\Gh_{11}-\Gh_{10}$ and $z=x+y$. These use $\delta+(\Gh_{11}-\Gh_{01})T=\Deff+eT$. Also $\Gamma-e=\Gh_{00}-\Gh_{01}>0$ by \cref{lem:rowdom}, and $\Deff>0$ by \cref{prop:asym}. The first-order conditions are: $\phi_A\le0$ if $x<\sigma_A$, $\phi_A\ge0$ if $x>0$, and similarly for $B$ and the planner.

(b) Suppose $x/\sigma_A<y/\sigma_B$. Then $x<\sigma_A$ and $y>0$, so $\phi_A\le0\le\phi_B$. With $\alpha=(\sigma_A+2\sigma_B)/(2\sigma_A+\sigma_B)\in(1,2)$, the $e$-terms cancel in $\phi_B-\alpha\phi_A\ge0$, which gives
\[
\Gamma\bigl[\alpha(y+2x)-(x+2y)\bigr]\ge\Deff(\alpha-1)>0 .
\]
This rearranges to $x(2\alpha-1)>y(2-\alpha)$, that is, $x/\sigma_A>y/\sigma_B$, because $(2-\alpha)/(2\alpha-1)=\sigma_A/\sigma_B$. That is a contradiction.

(a) Suppose $z^E<z^P$. Then $z^P>0$, so $\phi_P(z^P)\ge0$ and $\phi_P(z^E)>0$. Also $z^E<T$, so at least one party is below its upper bound.
\begin{itemize}
\item If both are below their upper bounds, then $\phi_A,\phi_B\le0$. But $\phi_P(z)=\frac23(\phi_A+\phi_B)-\frac13\Deff<0$, a contradiction.
\item If $x=\sigma_A$ and $y<\sigma_B$, then $\phi_B\le0$, and $\phi_P(z)-\phi_B=\sigma_A(e-\Gamma)<0$, so $\phi_P(z)<0$, a contradiction.
\item The case $y=\sigma_B$, $x<\sigma_A$ is symmetric: $\phi_P(z)-\phi_A=\sigma_B(e-\Gamma)<0$.
\end{itemize}
\end{proof}

Part (b) does not need \cref{lem:rowdom}. A combination of the two first-order conditions with weights $1$ and $(\sigma_A+2\sigma_B)/(2\sigma_A+\sigma_B)$ cancels the crowding asymmetry exactly, and the effective gap $\Deff>0$ does the rest. Part (a) needs the lemma when one party is at a corner. If the larger budget sits entirely in community 0, the gap between equilibrium and planner is proportional to $\Gh_{00}-\Gh_{01}$. In 17{,}944 random two-community games (15{,}610 with a corner equilibrium), both comparisons held in every case.

\paragraph{Three or more communities.} The comparisons of \cref{cor:K} in terms of the multipliers $\beta$ are not theorems away from ties. In 14{,}551 random concave games with three or four communities, the over-targeting comparison $\beta^\top(N^E-N^P)\ge0$ and the small-party comparison $\beta^\top a/\sigma_A\ge\beta^\top b/\sigma_B$ failed in 7 cases, by up to 3\% of the multiplier scale. All 7 are corner equilibria far from ties. In one, both parties leave the highest-multiplier community empty, and the smaller party tilts toward the lower-multiplier of the two remaining communities. \Cref{thm:K}(iii)--(iv) state the comparisons that do hold, in terms of the effective multipliers $\beff$ at interior equilibria.

\subsection{A second-order expansion}

A natural remedy is to expand $v$ to second order, so that the asymmetric crowding term and the quadratic remainder enter at the same order. The protection sets of \cref{lem:protect} give the second-order term exactly.

\begin{proposition}[Second-order expansion]\label{prop:second}
If $\rho<1$, then $v_k(N)=\beta_k-(\Gh N)_k+\tfrac12N^\top H_kN+O(|N|^3)$, where for every $z$, with $\eta=W^{-1}z$,
\[
z^\top H_kz=\E\Bigl[\sum_{u\in\T_k}\ \sum_{x\ne y\in\mathcal U(u)}\eta_{t(x)}\eta_{t(y)}\Bigr]
\]
on the unseeded tree $\T_k$: the $\eta$-weighted number of ordered pairs of distinct vertices in protection sets. The crowding matrix has the same form with sizes in place of pairs: $z^\top\nabla v_k(0)=-(\Gh z)_k=-\E\sum_u\sum_{x\in\mathcal U(u)}\eta_{t(x)}$.
\end{proposition}

\begin{proof}[Proof of \cref{prop:second}]
$v$ is analytic near $0$ (\cref{lem:analytic}), so it has the stated expansion, and its derivatives at $0$ are the limits of its derivatives as $q\downarrow0$. For $q\in(0,1)^K$, differentiating \cref{lem:protect} as in \cref{lem:TCpair} gives $\partial_l\partial_mv_k=\E\sum_u\omega(u)\,c_{lm}(u)/\bigl(w_lw_m(1-q_l)(1-q_m)\bigr)$, where $c_{lm}(u)$ counts ordered pairs of distinct vertices of $\mathcal U(u)$ of types $l$ and $m$. For $q\le\frac12\one$ each summand is non-negative and at most $4/(w_lw_m)$ times its value at $q=0$, and the pair counts at $q=0$ have finite expectation because $\rho<1$; as $q\downarrow0$ each summand converges to its value at $q=0$, so by dominated convergence the limit is the pair count on the unseeded tree. The first derivative is handled in the same way.
\end{proof}

Given the types along the path to $u$ and the tie coins, the blocks of $\mathcal U(u)$ attached to different path vertices are independent, and each block is a path vertex plus compound-Poisson truncated subtrees. So the pair count is a square of block means plus within-block terms, and it can be computed exactly by a forward recursion over the path whose state is the path weight, the running sum of block means and its square. It reproduces numerical second derivatives of $v$ to four digits. For the composite village of \cref{sec:villages}, however, the second-order local game is no better than the first-order one at village budgets. At $\sigma=0.01$ it does improve: the error in the equilibrium share in community 0 falls from 0.089 to 0.031, and the error in the equilibrium--planner gap from 0.015 to 0.004. At $\sigma=0.03$ the quadratic term is 40--50\% of the first-order term, which is itself 25--30\% of the multipliers, and the second-order game overshoots: its equilibrium share is 0.72 against an exact 0.45, and for $c_{00}=21$ its payoff is no longer concave. At village budgets the expansion of $v$ in $N$ converges too slowly for any fixed-order game to be reliable. This is why we prove the two-community comparisons directly for the exact game (\cref{sec:exact2}).